\documentclass[a4paper,12pt,oneside]{article}

\usepackage{amsmath,amssymb,color,mathrsfs,mathtools,graphicx,comment}
\usepackage[top=2cm, bottom=2cm, left=2cm, right=2cm]{geometry}
\usepackage[T1]{fontenc}
\usepackage[colorlinks,linkcolor=black,urlcolor=blue,citecolor=black,linktoc=all]{hyperref}
\usepackage{subcaption}
\usepackage{float}

\usepackage{bbm}
\usepackage{authblk}

\graphicspath{{Fig/}}

\usepackage{tikz}
\usetikzlibrary{decorations.pathreplacing}
\usetikzlibrary{decorations.pathmorphing}
\usetikzlibrary{patterns}
\usetikzlibrary{3d}
\definecolor{forestgreen(web)}{rgb}{0.13, 0.55, 0.13}

\usepackage{cite}

\newcommand{\mathfig}[1]{\raisebox{-0.5\height}{#1}}
\newcommand{\aver}[1]{\left\langle #1 \right\rangle}
\newcommand{\bra}[1]{\langle {#1} |}
\newcommand{\ket}[1]{| {#1} \rangle}

\newcommand{\Abb}{\mathbb{A}}
\newcommand{\Cbb}{\mathbb{C}}

\newcommand{\Rbb}{\mathbb{R}}
\newcommand{\Tbb}{\mathbb{T}}
\newcommand{\Zbb}{\mathbb{Z}}
\newcommand{\eps}{\varepsilon}
\newcommand{\vtheta}{\vartheta}
\newcommand{\F}{\mathcal{F}}

\newcommand{\xb}{\Bar{x}}
\newcommand{\zb}{\Bar{z}}

\newcommand{\Zp}{{\bf Z}}

\newcommand{\dd}{\mathrm{d}}
\newcommand{\Tr}{\mathop{\mathrm{Tr}}}
\renewcommand{\Re}{\mathop{\mathrm{Re}}}
\renewcommand{\Im}{\mathop{\mathrm{Im}}}

\newcommand{\bmat}[2]{\begin{bmatrix} #1 \\ #2 \end{bmatrix}}

\numberwithin{equation}{section}
\begin{document}

\title{Entanglement entropies for the massless compact scalar field at finite temperature in the presence of boundaries\texorpdfstring{\\[1ex]}{: } Part I: identical boundary conditions}

\author{Benoit Estienne, Yacine Ikhlef, Ayla Rossboth}

\affil{Sorbonne Universit\'{e}, CNRS, Laboratoire de Physique Th\'{e}orique et Hautes \'{E}nergies, LPTHE, F-75005 Paris, France}

\maketitle

\begin{abstract}
    We predict the R\'enyi entanglement entropy of an interval adjacent to a boundary of a finite system, at finite temperature, and when Dirichlet or Neumann boundary conditions are enforced on both ends, for a conformal field theory in the Luttinger-liquid universality class. The calculations are performed in the grand-canonical and the canonical ensembles. Limiting regimes of the result recover established formulas. Moreover, exact diagonalization of the Hamiltonian of a spin-$\tfrac{1}{2}$ XXZ chain supports our findings, once subleading alternating terms characteristic of the lattice description are accounted for.
    
\end{abstract}

\newpage

\tableofcontents

\newpage

\section{Introduction}

Entanglement entropy has gained a lot of traction over the last twenty years as a quantitative measure of the entanglement of many-body quantum systems, semi-classical gravity descriptions, and quantum information (see the reviews \cite{Calabrese_2009,Peschel_2009,Casini_2009,Eisert_2010,Rangamani_2017}). 
The drive for a refined understanding of entanglement has led to the study of alternative and more structured entanglement measures, such as symmetry-resolved entanglement \cite{GoldsteinSela2018,CalabreseDubailMurciano2021,Castro-AlvaredoOlla_2025} and entanglement negativity \cite{CalabreseCardyTonni2012,CalabreseCardyTonni2013}. Another direction concerns the non-equilibrium dynamics of entanglement following quantum quenches \cite{CalabreseCardy2005,Calabrese2020}, including more recently the quantum Mpemba effect \cite{MurcianoAresKlichCalabrese2024,AresCalabreseMurciano2025,RylandsKlobasAresCalabreseMurcianoBertini2024}.

Beyond quantifying quantum correlations, entanglement has proven to be a sharp diagnostic of many-body physics. In one-dimensional systems, the scaling of the entanglement entropy with the size of the subsystem detects quantum phase transitions and, at criticality, gives direct access to the central charge of the underlying conformal field theory \cite{Vidal2003,Latorre2004,Pasquale_Calabrese_2004}. In two dimensions, it reveals topological order through a universal subleading contribution to the entropy \cite{PhysRevLett.96.110404,Levin2006}. Entanglement entropy also carries universal signatures that allow critical Dirac fermions to be detected and counted \cite{Metlitski2009,Chen2017,Zhu2018,Crepel2021}. It also serves as a probe of gapless modes localised at the boundaries  of gapped phases \cite{Varjas2013,PhysRevB.101.115136,SciPostPhys.11.1.016,Hackenbroich2021}, and at interfaces between distinct phases  \cite{Crépel2019,Crépel2019_2,Crepel2019_3}.

In one-dimensional critical systems, entanglement entropy can reveal much more than the central charge. A paradigmatic example is a subsystem made of two disjoint intervals on the infinite line: the $n$-th R\'enyi  entropy is then given by four-point functions of twist fields, or equivalently by partition functions on a genus $n-1$ Riemann surface, and therefore depends on the operator content of the CFT beyond $c$ \cite{PhysRevLett.102.170602,Michele_Caraglio_2008,Two_intervals_entanglement_2009,Two_intervals_entanglement_2011,PhysRevB.81.060411,Casini_2009_2,Fagotti_2010,Coser_2014,Hartman:2013mia,Coser_2016,PhysRevLett.127.141605}. For instance the second R\'enyi entropy involves the torus partition function, and encodes the entire spectrum of scaling dimensions \cite{PhysRevLett.102.170602,PhysRevD.82.126010}.  This follows from the older result that the four-point function of $\mathbb{Z}_2$ twist fields is a torus partition function, since the double cover of the sphere branched at four points is a torus \cite{DIXON198713,ZAMOLODCHIKOV1987481,2001Lunin}.

Boundaries affect entanglement entropy in non-trivial ways \cite{Pasquale_Calabrese_2004,Affleck_2009,BERTHIERE2016823,PhysRevB.88.075112,Affleck:1995ge,PhysRevLett.96.100603}, making it a useful probe of boundary physics. For an interval adjacent to the boundary of a critical system, the R\'enyi entropies are given by a one-point function of the twist field and depend, besides $c$, on the Affleck-Ludwig boundary entropy $g$ \cite{PhysRevLett.67.161,Pasquale_Calabrese_2004}, which characterises the boundary condition and decreases along boundary RG flows \cite{PhysRevLett.93.030402,PhysRevA.74.050305,Casini2016}. When the two ends of the system carry different boundary conditions, a non-trivial universal scaling function of the ratio between the interval length and the system size appears, interpolating between the boundary entropies of the two boundary conditions \cite{SciPostPhys.19.5.119}. As in the bulk, more involved bipartitions also probe more universal data. When the interval is detached from the boundary, the entropies are given by a two-point function of twist fields in the presence of a boundary, or equivalently, by partition functions on a sphere with $n$ disks removed. In particular, the second R\'enyi entropy encodes the entire annulus partition function, hence the full boundary spectrum \cite{SciPostPhys.12.4.141}. For $n>2$ few results are available, for free fermions \cite{Fagotti_2011,Rottoli_2023} and for the compact boson \cite{Bastianello2019,Bastianello_2020,Estienne2024}.

Another natural generalisation is to finite temperature. In one-dimensional critical systems, the finite temperature problem depends on the geometry of space. On the infinite line, Euclidean spacetime is a cylinder, and the R\'enyi entropies of a single interval follow from a conformal map to the complex plane, and depend only on the central charge \cite{Pasquale_Calabrese_2004}. On a circle, \emph{i.e.} with periodic boundary conditions, Euclidean spacetime is instead a torus, and the twist-field two-point function is then no longer fixed by conformal invariance alone and depends on the full operator content of the CFT. Here too, few exact results are available. They concern free theories, namely the compact boson \cite{Datta2014,ChenWu2015} and the Dirac fermion \cite{Herzog2013}, with extensions to several intervals for the boson \cite{Liu2016,LIU2017271}. For generic CFTs, mostly perturbative results are available: 
 low-temperature expansions \cite{cardy2014universal,Chen2014}, high-temperature, large-interval limit \cite{Chen2014LargeIL}, and a universal relation between thermal and entanglement entropy in the large-interval limit \cite{Chen:2014ehg}.

In this paper, we combine the two settings above and consider a critical system with boundaries at finite temperature. We study the compact boson on a segment of length $L$ at temperature $T >0$, with the same boundary condition, either Dirichlet or Neumann, at both ends, and a single interval adjacent to one of the boundaries. The Euclidean spacetime is then an annulus, and the R\'enyi entropies are given by the one-point function of the twist field on the annulus. We solve this problem exactly for all integer $n \geq 2$. Our approach builds on the exact computation of the twist-field two-point
function of the compact boson on the torus
\cite{Datta2014,ChenWu2015}, which relies on the higher-genus techniques of
\cite{ATICK1987,DIXON198713}. We extend it to surfaces with boundaries using
the mirror trick, following \cite{Estienne2024}. The case of mixed boundary conditions will be treated in a companion paper \cite{EIR_PartII}.

\paragraph{Structure of the paper.}
In Sec.~\ref{sc:main_result}, we recall the definition of the R\'enyi
entropies and how they relate to twist-field correlation functions and to
CFT partition functions on replicated surfaces.
We then describe our setup, take the scaling limit of the lattice problem,
and summarise our analytical result~\eqref{eq:result_Renyi}. The geometry of
the replicated surfaces, namely their Schottky double, discrete symmetries,
homology and period matrix, is described in Sec.~\ref{sc:Geometry}. The main
result is proved in Sec.~\ref{sc:Computations}, by computing the partition
function of the compact boson on the replicated surfaces. We test our result
in various limiting behaviours (zero temperature, semi-infinite system, and
large interval) in Sec.~\ref{sc:1ptfct}. In Sec.~\ref{sc:Numerical}, we
compare our results with numerical simulations of the bipartite R\'enyi
entropies of the spin-$\tfrac{1}{2}$ XXZ chain at finite temperature, whose
scaling limit is the compact boson. Finally, Sec.~\ref{sc:Conclusion}
summarises our results and discusses future directions.

\section{Position of the problem and main result}
\label{sc:main_result}

\subsection{R\'enyi entropies and twist fields}
\label{sc:Renyi_twist}

Consider a quantum system partitioned into two subregions, $A$ and $B$, so that the corresponding Hilbert space factorizes as $\mathcal{H} = \mathcal{H}_A \otimes \mathcal{H}_B$.
Given a density matrix $\rho$ describing the state of the full system, the state restricted to region $A$ is described by the reduced density matrix $\rho_A=\Tr_B\rho$, obtained by tracing out the degrees of freedom of $B$.  The bipartite von Neumann entanglement entropy is defined as
\begin{equation}
S_A = -\Tr\left(\rho_A\log\rho_A\right),
\end{equation}
where the trace is taken over $\mathcal{H}_A$. For a pure state, in particular at zero temperature, $S_A=S_B$ and $S_A$ is a \textit{bona fide} measure of entanglement \cite{2011706.2011707,Hollands:2017dov}. At finite temperature the state is mixed, $S_A\neq S_B$ in general, and $S_A$ contains both quantum and thermal contributions. The mutual information $I(A;B)=S_A+S_B-S_{A\cup B}$ measures the total correlations, but since it is built from the same entropies, it is enough to study $S_A$.

Evaluating the von Neumann entanglement entropy analytically can be challenging, and it is often more convenient to consider the R\'enyi entanglement entropies, which are defined in terms of the moments of the reduced density matrix:
\begin{equation}\label{eq:def_Renyi}
  S_A^{(n)} = \frac{1}{1-n} \log \, \Tr\left(\rho_A^n\right) \,,
\end{equation}
which recover $S_A$ in the limit $n\to1$. For integer $n$, $\Tr\rho_A^n$ is a partition function on an $n$-sheeted replica manifold, which makes it easier to compute in a field theory. The analytic continuation to $n\to1$ is generally highly nontrivial, although numerical extrapolation has shown promise \cite{PhysRevD.89.025018,DeNobili_2015}. The limit $n\to\infty$ gives the single-copy entanglement, $S_A^{(\infty)}=-\log\lambda_{\max}$, where $\lambda_{\max}$ is the largest eigenvalue of $\rho_A$ \cite{Peschel_2005,PhysRevA.72.042112,PhysRevA.73.060303}. In this paper we focus on integer $n\geq2$, and do not attempt the analytic continuation to $n\to1$.

 The replica trick provides a convenient framework for evaluating the moments $\Tr(\rho_A^n)$ without explicitly constructing the reduced density matrix. In particular,
\begin{equation}\label{eq:replica_trick}
  \Tr \left(\rho_A^n \right) =\frac{\Zp_n}{\Zp_1^n} \,,
\end{equation}
where $\Zp_1$ is the partition function of the original system and $\Zp_n$ is the partition function on an $n$-sheeted replica manifold. This manifold is constructed by cyclically gluing $n$ copies of the original system along the region $A$ \cite{Pasquale_Calabrese_2004,CALLAN199455,HOLZHEY1994443}. Alternatively, one may avoid working directly on the branched replica manifold by considering $n$ independent copies of the original field theory.  As pointed out by \cite{Cardy2008}, the cyclic gluing of the replicas across the entangling region $A$ is then implemented by the insertion of twist fields $\mathcal{S}_n$ at each boundary point of $A$. Such twist fields have 
appeared before in the context of string theory and orbifold CFT  \cite{DIXON198713,ZAMOLODCHIKOV1987481,Bershadsky1987ConformalFT,Knizhnik1987}. Here, we assume that the physical system is one-dimensional, so that the boundary of $A$ consists of a set of points. The corresponding twist field correlation function reproduces the replica partition function, and hence the moments of the reduced density matrix. For instance, if $A$ is the union of disjoint intervals $A=\bigcup_i [x_i,y_i]$, then we have
\begin{equation}\label{eq:Zntwistinsertion_trick}
  \Tr \rho_A^n = \left\langle \prod_i \mathcal{S}_n^\dag(x_i) \mathcal{S}_n(y_i) \right\rangle\,.
\end{equation}
Both the replica-manifold and twist-field formulations provide equivalent descriptions of the R\'enyi entropies, with each formulation offering its own advantages and drawbacks depending on the problem at hand.

\subsection{Setting and scaling limit}\label{sc:scaling}

\paragraph{The setting.}

We consider a one-dimensional quantum lattice model on a segment of length $L$, with the same boundary condition $\alpha$ at both ends, in thermal equilibrium at temperature $T$. We assume that it has a conserved $U(1)$ charge $Q$, preserved by the boundary condition $\alpha$, as for the XXZ chain with open boundaries. The thermal state, and hence its entropy, then depends on the choice of the ensemble.
In the grand-canonical ensemble the chemical potential $\mu$ is fixed, whereas in the canonical ensemble the charge is fixed to $Q=M$:
\begin{equation}
  \rho=\frac{e^{-(H-\mu Q)/T}}{\Zp_1}\quad\text{(grand-canonical)},
  \qquad
  \rho=\frac{e^{-H/T}\,\Pi_M}{\Zp_1}\quad\text{(canonical)},
\end{equation}
where $H$ is the Hamiltonian, $\Pi_M$ projects onto the sector $Q=M$ and $\Zp_1$ is the trace of the numerator. We consider both ensembles.
\medskip

\begin{figure}[H]
    \centering
    \begin{tikzpicture}
        \draw (-3,0) -- (3,0) ;
        \draw [ultra thick, red] (-3,0.04) -- (-1,0.04) ;
        \draw [red] (-2,0.1) node[above]{$A$} ;
        \draw (-2, -0.1) node[below]{$\ell$} ;
        \draw [->] (-1.8,-0.4) -- (-1.1, -0.4) ;
        \draw [->] (-2.2,-0.4) -- (-2.9,-0.4) ;
        \draw [ultra thick] (-3,-0.3) -- (-3,0.3) ;
        \draw (-3,0.3) node[above]{$\alpha$};
        \draw [very thick] (3, -0.3) -- (3, 0.3) ;
        \draw (3,0.3) node[above]{$\alpha$};
        \draw[
            decorate,
            decoration={brace,mirror,amplitude=15pt}
        ]
        (-3,-0.5) -- (3,-0.5);
        \draw (0,-1) node[below]{$L$} ;
    \end{tikzpicture}
    \caption{The physical set up. A one-dimensional critical system is defined on a segment of length~$L$. We consider a massless compact boson of compactification radius $R$ at temperature~$T$. The same boundary condition~$\alpha$, either Dirichlet or Neumann, is imposed at both endpoints of the segment. The subsystem~$A$ considered in this work is an interval of length $\ell$ adjacent to the left boundary, shown in red.}
    \label{fig:PhysSetUp}
\end{figure}
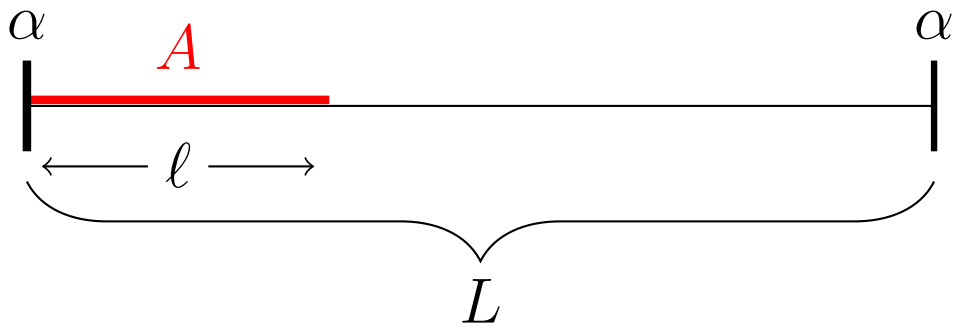

The subsystem $A = [0,\ell]$ extends from the left endpoint of the segment to a distance $\ell<L$ (see Fig.~\ref{fig:PhysSetUp}), and $B = [ \ell ,L ]$ denotes its complement. Since $S_A^{(n)}\neq S_B^{(n)}$ at finite temperature, the choice of the entangling region matters.

\paragraph{Scaling limit.}

We assume that the system is critical, and that its continuum limit is described by the compact boson CFT with conformal boundary conditions. We can therefore use the tools of CFT \cite{BELAVIN1984333} and BCFT \cite{CARDY1984514,CARDY1986200,CARDY1989581,CARDY1991274,Cardy:2004hm}. Since $A$ is adjacent to the left boundary, Eq.~\eqref{eq:Zntwistinsertion_trick} involves a bulk twist operator at position $\ell$, and a boundary twist operator at position $0$:
\begin{equation}
  \Tr\rho_A^n=\left\langle\mathcal S_n(\ell)\,\mathcal S_n^\dagger(0)\right\rangle ,
\end{equation}
where $\mathcal{S}_n$ is the lattice $\mathbb Z_n$ twist operator and the lengths $\ell$ and $L$ are integer multiples of the lattice spacing $a$. In the scaling limit, $\mathcal{S}_n$ gives way to a tower of operators lying in the CFT. In the bulk, the leading contribution is given by the lowest-dimensional $\mathbb Z_n$ twist operator $\sigma_n$. While its scaling dimension $\Delta_n$ is universal, the normalization relating the lattice and continuum operators is not. Accordingly, for the bulk operator $\mathcal{S}_n(\ell)$, one writes \cite{Cardy2008,Estienne2021}
\begin{equation}
\mathcal S_n=C_n\,a^{\Delta_n}\sigma_n+\dots,
\qquad
\Delta_n= 2h_\sigma = \frac{1}{12}\left(n-\frac1n\right).
\end{equation}
Here $C_n$ is a non-universal constant, and the dots stand for less relevant twist-operators that only contribute to finite-size corrections. Since $C_n$ is a purely local quantity, it does not depend on the temperature, the system size or the boundary conditions.

The operator $\mathcal{S}_n^\dag(0)$ has a different scaling behavior because it sits on the boundary: it flows to a boundary twist operator $\psi_{n}^{\dag}$. Since the boundary condition $\alpha^{\otimes n}$ is invariant under cyclic permutations of the replicas, the boundary fields $\psi_n$ and $\psi^{\dag}_n$ are topological: they have vanishing conformal dimension and can be moved freely along a given boundary component, without affecting correlation functions. They cannot be moved to the other boundary component, which is how the correlation function remembers which boundary the entangling region is attached to.    Moreover, nothing is actually inserted where the branch cut meets the boundary: near that point the replicated surface is locally just $n$ half-discs with cyclically permuted labels, with no conical singularity. Hence, in contrast with the bulk twist operator, $\mathcal S_n^\dag(0)$ flows to $\psi_n^\dag$ with unit coefficient, without any non-universal prefactor, and the normalisation of these boundary fields is fixed by the geometry alone, through the identification \eqref{eq:topological_field_normalisation} of their correlation functions with ratios of partition functions. With $\sigma_n$ normalised by its bulk two-point function, this yields the coefficient $g_\alpha^{1-n}$ of the identity in the short-distance expansion \eqref{eq:OPE_sigma}, where $\log g_\alpha$ is the Affleck-Ludwig boundary entropy.

To leading order in the scaling limit $a\to0$, the moments of the reduced density matrix are
\begin{equation}
  \Tr\rho_A^n = C_n\,a^{\Delta_n}
  \aver{\sigma_n(\ell)\,\psi_n^{\dag}(0)}_{\Abb_{L \times T}}^{(\alpha)},
\end{equation}
where $\Abb_{L \times T}$ is the annulus with fundamental domain $[0,L]\times[0,1/T]$, periodic in the imaginary direction, with boundary condition $\alpha$ on both boundary components. Here and below we use units $\hbar=k_B=1$ and set the velocity of the low-energy theory to $v=1$, so that $1/T$ is a length; restoring units amounts to $T\to k_BT/(\hbar v)$.

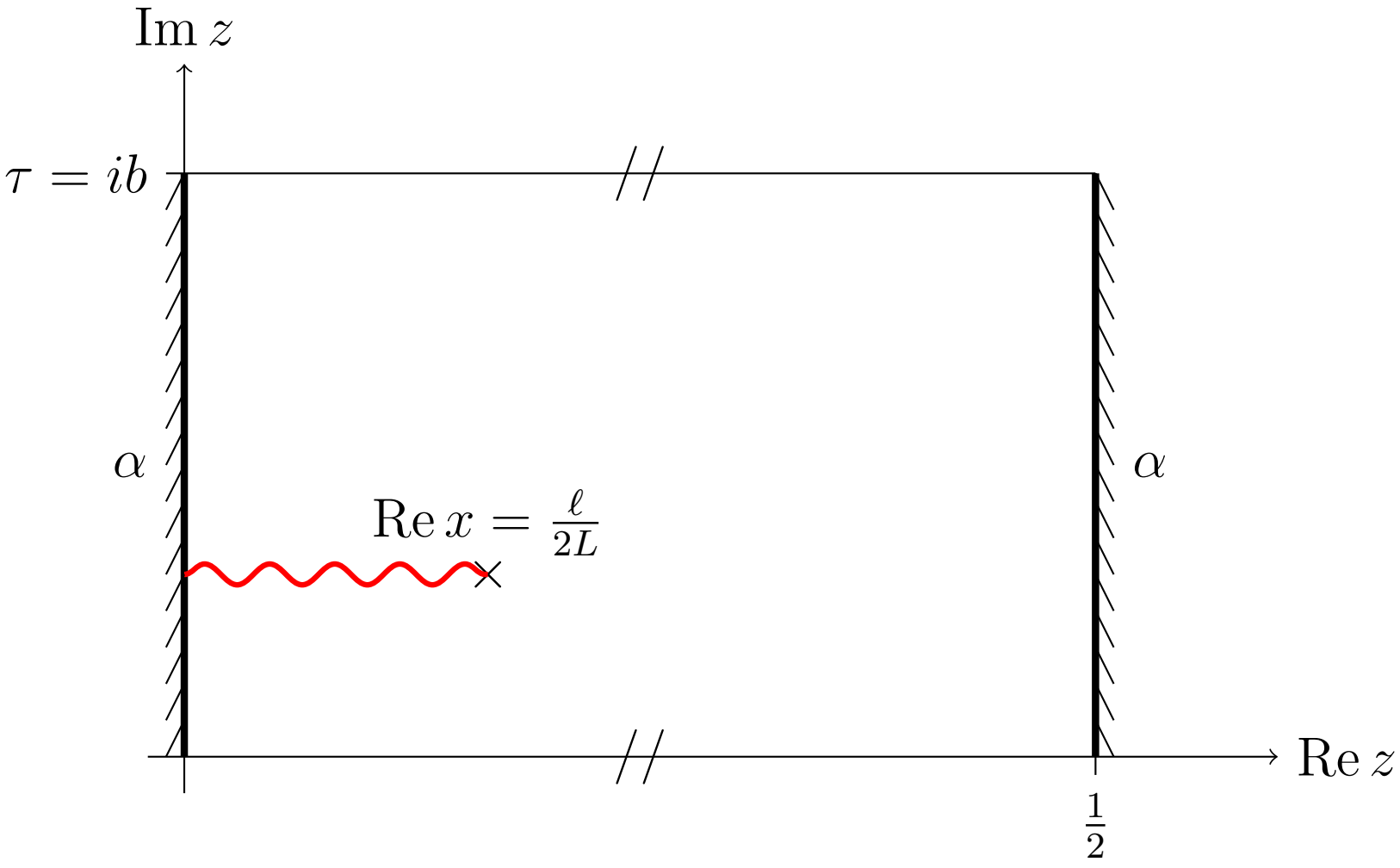
\begin{figure}[h]
  \centering
  \begin{tikzpicture}[scale = 2.8]
    \draw [->] (-0.1,0) -- (3,0) ;
    \draw [->] (0,-0.1) -- (0,1.9) ;
    \draw (3,0) node[right]{$\Re z$};
    \draw (0,1.9) node[above]{$\Im z$};
    \draw (-0.05,1.6) -- (2.5,1.6);
    \draw (2.5,-0.05) -- (2.5,1.6);
    \draw [ultra thick] (0,0) -- (0,1.6);
    \draw [ultra thick] (2.5,0) -- (2.5,1.6);
    \draw (2.5,-0.05) node[below]{$\frac{1}{2}$};
    \draw (0.833,0.5) node {$\times$};
    \draw (0.833,0.5) node[above]{$\Re x = \frac{\ell}{2L}$};
    \draw[
      very thick,
      red,
      decorate,
      decoration={
        snake,
        amplitude=0.8mm,
        segment length=5mm
      }
    ]
    (0.0,0.5) -- (0.833,0.5);
    \draw (-0.05,1.6) node[left]{$\tau = ib$};
    \draw (2.55,0.8) node[right]{$\alpha$};
    \draw (-0.05,0.8) node[left]{$\alpha$};
    \fill[
      pattern=north east lines,
      pattern color=black
    ]
    (-0.05,1.6) rectangle (0,1.6);
    \foreach \y in {0,0.1,...,1.6}
             {
               \draw (-0.05,\y) -- (0,\y+0.1);
               \draw (2.5,\y+0.1) -- (2.55,\y);
             }
             \draw (1.25,0) node {$//$};
             \draw (1.25,1.6) node {$//$};
  \end{tikzpicture}
  \caption{
    The Euclidean geometry for the physical system of Fig.~\ref{fig:PhysSetUp}.
    The imaginary time direction is periodic so that the horizontal sides of the rectangle are identified. The vertical sides of the rectangle are conformal boundaries of the surface, and have both an $\alpha$ BC running along them. The segment $A$ is replaced by a horizontal branch cut, identified by its extremity, $x$ of real part $\ell/2 L$. The $n$ sheets are joined one-by-one through this branch cut. The rectangle has height  $b = 1/(2LT)$ and width $1/2$.}
  \label{fig:TorusRep}
\end{figure}

To remove the explicit dependence on physical units, we rescale by $2L$. The annulus becomes
\begin{equation}
  \Abb=\{z:\ 0\le \Re z\le \tfrac12\}\big/(z\sim z+\tau),
  \qquad
  \tau=ib,\quad b= \frac{1}{2 L T},
\end{equation}
which is a rectangle of width $\tfrac12$ and height $b$ with its horizontal sides identified (Fig.~\ref{fig:TorusRep}). Scale covariance gives 
\begin{equation} \label{eq:Tr_rescaled}
  \Tr\rho_A^n=C_n\left(\frac{a}{2L}\right)^{\Delta_n}
  \aver{\sigma_n(x)\,\psi^{\dag}_n(0)}_{\Abb}^{(\alpha)},
\end{equation}
where, by invariance under Euclidean time translations, $x$ may be any point with
\begin{equation}
\Re x=\frac{\ell}{2L} .
\end{equation}
Our final expressions do not depend on $\Im x$, but solely on $x + \bar{x} = \ell/L$.

\paragraph{Replicated surface.}

By the equivalence between the replica trick and the twist-field insertion, the twist-field correlation function can be represented as a ratio of partition functions:
\begin{equation} \label{eq:link_twist_partition_function}
  \aver{\sigma_n(x)\,\psi^{\dag}_n(0)}_{\Abb}^{(\alpha)}
  =\frac{\Zp^{(\alpha)}[\Abb_n(x)]}{\left(\Zp^{(\alpha)}[\Abb]\right)^n}.
\end{equation}
Here $\Zp^{(\alpha)}$ is the partition function in the appropriate ensemble, and $\Abb_n(x)$ is the replicated surface, i.e. the $n$-sheeted cyclic cover of $\Abb$ branched at $x$, with a branch cut extending from $x$ to the left boundary, as depicted in Fig.~\ref{fig:TorusRep}. Equations~\eqref{eq:link_twist_partition_function} and the relations above
reduce the computation of the R\'enyi entropy to the evaluation of the partition function on the replicated surface $\Abb_n(x)$. The geometry of this surface is the subject of Sec.~\ref{sc:Geometry}, and the partition function is computed in Sec.~\ref{sc:Computations}.

\subsection{Main result}
\label{sc:result}

Our main result is the bipartite R\'enyi entanglement entropy of this critical system for all $n\geq 2$.  The corresponding twist-field correlation function \eqref{eq:link_twist_partition_function} takes the following form:
\begin{equation}\label{eq:result_onept}
  \aver{\sigma_n(x)\,\psi^{\dag}_n(0)}_{\Abb}^{(\alpha)}
  =\left(\frac{\vartheta_1'(0)}{\vartheta_1(x+\xb)}\right)^{\Delta_n}
  \, \mathcal F_n(x|\tau),
\end{equation}
where $\vartheta_1(z)\equiv\theta_1(z|\tau)$ is a Jacobi theta function (see Appendix~\ref{app:elliptic} for the conventions) and $\mathcal F_n$ is a scaling function given below. Inserting this in \eqref{eq:Tr_rescaled}, we find for the R\'enyi entropy :
\begin{equation}  \label{eq:result_Renyi}
  S_A^{(n)}=\frac{1}{12}\,\frac{n+1}{n}\,
  \log\left[\frac{2L}{a}\,\frac{\theta_1(\ell/L\,|\,\tau)}{\theta_1'(0\,|\,\tau)}\right]
  +\frac{1}{1-n}\log\mathcal F_n+\frac{1}{1-n}\log C_n .
\end{equation}
For $\ell\ll L,1/T$, the first term reduces to $\frac1{12}(1+\frac1n)\log(2\ell/a)$, the standard logarithm form for an interval at a boundary \cite{Pasquale_Calabrese_2004}.  The scaling function $\mathcal{F}_n$ depends on the interval length $\ell$ and the  temperature $T$ through the dimensionless variables
\begin{equation}
  x = \frac{\ell}{2L}, \qquad \tau = \frac{i}{2L T} \,,
\end{equation}
and, in the grand-canonical ensemble, on the ratio $\mu/T$. It also depends on the radius $R$ and the boundary condition $\alpha$.

For Dirichlet boundary conditions, the scaling function is
\begin{equation}
  \mathcal{F}_n=
  \begin{cases}
    \displaystyle
    \left(\prod_{k=1}^{n-1} \frac{R}{A_k(x)} \right)^{\frac12} \, \frac{\Theta \left( \left. \frac{1}{2\pi i} \frac{\mu}{T} \mathbf{1} \right| R^2 \Omega \right)}{\theta_3\left(\left. \frac{1}{2\pi i} \frac{\mu}{T} \right| R^2 \tau \right)^n},
    &
    \text{in the grand-canonical ensemble},
    \\[5mm]
    \displaystyle
    \left(\prod_{k=1}^{n-1} \frac{R}{A_k(x)} \right)^{\frac12}
    &
    \text{in the canonical ensemble},
  \end{cases}
\end{equation}
where \(\mathbf1=(1,\ldots,1)^t\) and $\Theta$ is the $n$-dimensional Siegel-theta function  (see Appendix~\ref{app:elliptic}).  In the canonical ensemble, the R\'enyi entropies do not depend on the value of the fixed charge.  The matrix \(\Omega=\Omega(x,\tau)\) is the period matrix of the Schottky
double of the replicated surface (Sec.~\ref{sc:periodmatrix}). It is an \(n\times n\) symmetric matrix
with positive-definite imaginary part,
\begin{equation}
\Omega_{rs}(x,\tau)
=
\frac1n
\sum_{k=0}^{n-1}
\frac{B_k(x,\tau)}{A_k(x,\tau)}
\cos\frac{2\pi k(r-s)}{n},
\end{equation}
where $A_k$ and $B_k$ are the periods of the differentials
\begin{equation}
  \eta_k(z) =
  \frac{\theta_1(z-\zeta_k|\tau)}{\theta_1(z-x|\tau)^{k/n}\,\theta_1(z+\bar x|\tau)^{(n-k)/n}} \,dz ,
  \qquad
  \zeta_k = \frac{kx - (n-k)\bar{x}}{n},
\end{equation}
along the horizontal and vertical cycles of the reference sheet. For $k=0$, $\eta_0=dz$, so that $A_0=1$ and $B_0=\tau$. For $k=1,\dots,n-1$, and taking $x$ real without loss of generality, they can be written as
\begin{equation}
  A_k = \int_{x}^{1-x}\eta_k(z),
  \qquad
  B_k = \int_{1/2}^{1/2+\tau}\eta_k(z).
\end{equation}
The integration contours and other representations of these integrals are given in Appendix~\ref{app:periods}.

For Neumann boundary conditions, the computation of Sec.~\ref{sc:Computations} gives the same expressions with $R$ replaced by $2/R$, and with the chemical potential coupled to the shift charge. The two boundary conditions are treated independently, and this agreement is a non-trivial check of $T$-duality \cite{Blumenhagen,ALVAREZ1996218}.

 \paragraph{Outline of the derivation.}
Following \cite{Estienne2024}, we use the mirror trick to deal with the boundaries. The annulus is replaced by its double, a torus, and the twist field at $x$ is accompanied by an anti-twist at its mirror image $-\bar x$. The replicated surface then becomes a closed surface of genus $n$. This comes at a double cost: the holomorphic and antiholomorphic sectors are no longer independent, and one must restrict to field configurations of definite parity under the reflection (odd for Dirichlet, even for Neumann). Since the boson is a free field, the partition function factorizes into a classical part and a quantum part.

The classical part is a sum over winding sectors. Its evaluation requires the period matrix of the replicated surface, which can be obtained from the cyclic $\mathbb Z_n$ symmetry between the replicas \cite{Datta2014,ChenWu2015}. The sum over windings is then a Siegel theta function. 
The choice of ensemble enters only through this classical part, since the quantum fluctuation determinant does not depend on it. For Dirichlet boundary conditions the conserved charge is the winding number: a chemical potential reweights the winding sectors, while fixing the charge selects a single sector, whose contribution cancels in the normalized ratio. For Neumann boundary conditions the conserved charge is the shift charge, conjugate to the winding. It is implemented by twisting each replica by its own phase (App.~\ref{app:Neumann_ensembles}). After a Poisson resummation, the classical sum becomes a sum over the replica charges, which a chemical potential reweights and a fixed charge reduces to a single term whose dependence on $M$ cancels in the ratio. A Jacobian factor $\sqrt{\det(-4i\Omega/R^2)}$ survives in both ensembles and combines with the quantum part to give the $T$-dual of the Dirichlet result.

The quantum part is the partition function of a non-compact boson on the replicated surface. We obtain its dependence on $x$ from the conformal Ward identity, using the Green function of the field. The $\mathbb Z_n$ symmetry splits the problem into $(n-1)$ independent sectors, each with a twist field of fractional monodromy. The Green function of each sector is constructed following \cite{ATICK1987}, with the vanishing-period condition imposed on the $\mathcal A$-cycles for Dirichlet and on the $\mathcal B$-cycles for Neumann boundary conditions. The last undetermined constant is fixed by the short-distance behavior of the twist field near the boundary, which involves the Affleck--Ludwig boundary entropy. The two boundary conditions are treated independently. As a consistency check, the resulting Dirichlet and Neumann expressions are exchanged by the $T$-duality $R\to 2/R$. We also check the final formula in several limits (Sec.~\ref{sc:1ptfct}).

\paragraph{Numerical benchmark.}

We benchmark the prediction against numerical computations on the spin-$\tfrac12$ XXZ chain, whose low-energy description is the compact boson, at $\gamma=1.0$ and $\gamma=2.5$, i.e. $R\simeq1.17$ and $R\simeq0.64$ (Sec.~\ref{sc:Numerical}). We find good agreement, once the subleading oscillating terms of the lattice twist operator are taken into account.

\section{Geometry of the replicated surface}
\label{sc:Geometry}

\begin{figure}[h!]
    \centering
    \begin{subfigure}[c]{0.45\textwidth}
        \centering
        \begin{tikzpicture}[baseline={(current bounding box.center)}, scale=1.5]
            \draw (-2,0) -- (-0.5,0) ;
            \draw (-2,1) -- (-0.5,1) ;
            
            \draw [very thick, forestgreen(web)] (-0.5,0) arc[
                start angle=-90,
                end angle=90,
                x radius=0.25,
                y radius=0.5
            ];
            \draw [very thick, dashed, forestgreen(web)] (-0.5,1) arc          
            [
                start angle=90,
                end angle=270,
                x radius=0.25,
                y radius=0.5
            ];

            \draw (-1.3,0.5) node[right] {$x$};
            \draw[
                very thick,
                blue,
                decorate,
                decoration={
                    snake,
                    amplitude=0.8mm,
                    segment length=5mm
                    }
            ]
            (-1.3,0.5) -- (-1.8,0.85);
            \draw[
                very thick,
                red,
                decorate,
                decoration={
                    snake,
                    amplitude=0.8mm,
                    segment length=5mm
                    }
            ]
            (-1.3,0.5) -- (-1.8,0.13);
            
            \draw [very thick] (-1.8,0.85) arc          
            [
                start angle=45,
                end angle=315,
                x radius=0.25,
                y radius=0.5
            ];

            \draw [->, very thick, forestgreen(web)] (-0.3,0.5) -- (-0.6,0.5);
            \draw [->, very thick, forestgreen(web)] (-0.5,1.1) -- (-0.8,1.1);
            \draw [->, very thick, forestgreen(web)] (-0.5,-0.1) -- (-0.8,-0.1);

            \draw [->, >=latex, ultra thick] (0.0,0.5) -- (0.5,0.5);

            \draw [very thick] (0.7,0.7) arc[
                start angle = 150,
                end angle = 30,
                radius = 1
            ];

            \draw[
                very thick,
                red,
                decorate,
                decoration={
                    snake,
                    amplitude=0.8mm,
                    segment length=5mm
                    }
            ]
            (0.7,0.7) -- (1.57,0.2);
            \draw[
                very thick,
                blue,
                decorate,
                decoration={
                    snake,
                    amplitude=0.8mm,
                    segment length=5mm
                    }
            ]
            (1.57,0.2) -- (2.43,0.7);

            \draw (1.57,0.2) node[below]{$x$};

            \draw [very thick, forestgreen(web)] (1.57,0.7) circle (0.15);

        \end{tikzpicture}
        \caption{}
        \label{fig:PizzaSlice}
    \end{subfigure}
    \begin{subfigure}[c]{0.45\textwidth}
        \centering
        \begin{tikzpicture}[baseline={(current bounding box.center)}, scale=1.5]
            \draw (0,0.1) node[above] {$x$};            
            \draw [very thick] (0,0) circle (2);
            \draw[
                very thick,
                blue,
                decorate,
                decoration={
                    snake,
                    amplitude=0.8mm,
                    segment length=5mm
                    }
            ]
            (0,0) -- (1.73,1.0);
            \draw[
                very thick,
                red,
                decorate,
                decoration={
                    snake,
                    amplitude=0.8mm,
                    segment length=5mm
                    }
            ]
            (0,0) -- (-1.73,1.0);
            \draw[
                very thick,
                gray,
                decorate,
                decoration={
                    snake,
                    amplitude=0.8mm,
                    segment length=5mm
                    }
            ]
            (0,0) -- (0,-2.0);

            \draw [very thick, forestgreen(web)] (0.0,1.1) circle (0.3);
            \draw [very thick] (0.95,-0.55) circle (0.3);
            \draw [very thick] (-0.95,-0.55) circle (0.3);
        \end{tikzpicture}
        \caption{}
        \label{fig:PizzaWhole}
    \end{subfigure}
    \caption{Each sheet of the covering surface $\Abb_n(x)$ is represented in Fig.~\ref{fig:PizzaSlice}. The branch cut of the cylinder is opened, and the right boundary pushed leftward so as to produce a "slice" of vertex $x$. In Fig.~\ref{fig:PizzaWhole}, the slices are stitched along the edges to form a disk of center $x$ and with $n$ ($=3$ in the pictured example) inner boundaries. Fields get a phase upon crossing a branch cut, corresponding to a deck transformation.}
    \label{fig:FlattenedSurface}
\end{figure}
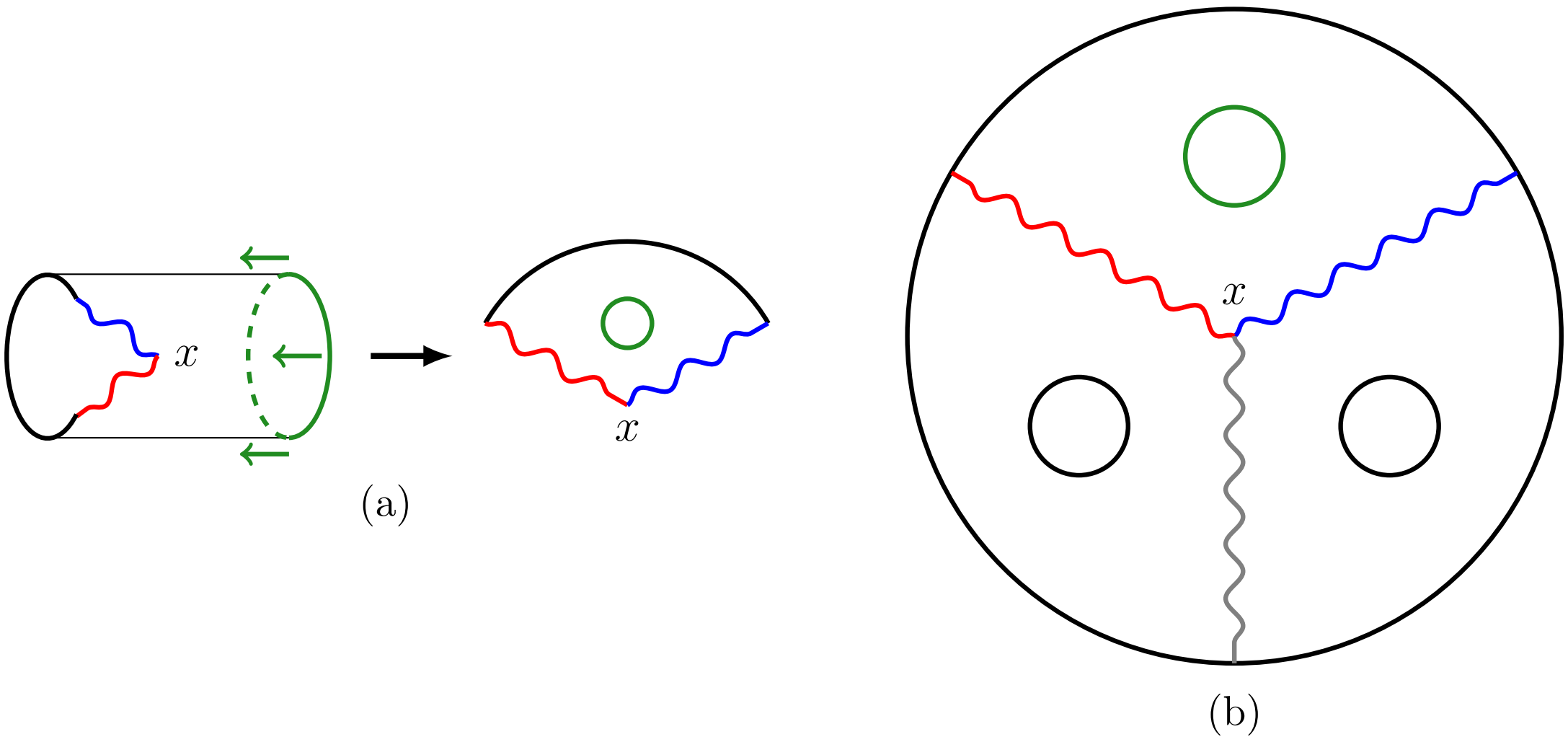

In this section we examine the structure of the surface $\mathbb{A}_n(x)$ in greater detail. The replicated geometry consists of $n+1$ boundary components: each sheet of the covering contributes one right boundary component, while the left boundaries of all sheets are connected to form a single extended boundary. The resulting surface can be represented in the complex plane by placing the branch point $x$ at the center of the construction. In this representation, it takes the form of a disc centered at $x$, with $n$ branch cuts extending from $x$ to the outer boundary. These cuts divide the disc into $n$ equivalent sectors, each containing an additional inner boundary component corresponding to the right boundary of the associated sheet in the original annular covering: see Fig.~\ref{fig:FlattenedSurface}.

\subsection{Mirror trick and Schottky double}

A common tactic for tackling problems dealing with a boundary is to make use of a mirror trick \cite{1102992820,SCHWEIGERT_2001,fuchs2001conformalboundaryconditions3d}. The basic idea is to replace a surface with boundary by a closed surface on which holomorphic and anti-holomorphic degrees of freedom are related by a reflection symmetry. This allows one to reformulate boundary problems in terms of purely holomorphic data.

Given a Riemann surface  $\mathcal{M}$ with boundary  $\partial \mathcal{M}$, one constructs its double, denoted $\mathscr{D}(\mathcal{M})$, by gluing $\mathcal{M}$ to a mirror copy of itself along its boundary. The double is then equipped with an anti-holomorphic involution
\[
  \iota : \mathscr{D}(\mathcal{M}) \to \mathscr{D}(\mathcal{M})
\]
whose fixed points are precisely the boundary points. The original surface $\mathcal{M}$ is then recovered as the quotient 
\[
\mathcal{M} =  \mathscr{D}(\mathcal{M})/\iota.
\]
In the case of the annulus
\[
\Abb =
\bigl\{ z \in \mathbb{C} \,\big|\, 0 \le \operatorname{Re}(z) \le \tfrac{1}{2} \bigr\}
\big/ \tau \mathbb{Z} .
\]
where $\tau$ is pure imaginary, the double is the torus 
\begin{equation}
  \mathscr{D}(\Abb) = \mathbb{T} = \mathbb{C}/(\mathbb{Z} + \tau \mathbb{Z})
\end{equation}
equipped with the anti-holomorphic involution
\begin{equation} \label{eq:iota}
  \iota(z) = - \bar{z} \,.
\end{equation}
The fixed locus of $\iota$ consists of the two circles
$\operatorname{Re}(z)=0$ and $\operatorname{Re}(z)=\tfrac12$, which correspond to the boundary components of the annulus.

This construction can be applied to the branched cover
$\mathbb A_n(x)$ of the annulus, where $x\in\mathbb A$ denotes the position of a twist-field
generating a cyclic branching of order $n$. Under the involution
$\iota$, the branch point is mapped to
\[
\iota(x)=-\bar x.
\]
Since the double is formed by gluing the annulus to its mirror image, the
covering map extends across the boundary only if the branch point is
accompanied by its mirror image carrying the conjugate monodromy. In terms of the CFT, this means that the twist insertion $\sigma_n(x)$ is mirrored as $\sigma_n^\dagger(-\Bar{x})$. The double
of $\mathbb A_n(x)$ is therefore the cyclic $n$-sheeted cover of the
torus
\[
\mathscr D(\mathbb A_n(x))
=
\mathbb T_n(x,-\bar x),
\]
branched over the pair of points
\[
\{x,-\bar x\}.
\]

\bigskip

 The double \(\mathscr D(\mathbb A_n(x))\) possesses a rich symmetry structure. We label the $n$ sheets by $j\in\mathbb Z_n=\{0,\dots,n-1\}$,  and call $j=0$ the reference sheet. The deck transformation $f$ acts by cyclic permutations of the sheets
  \[
j \longmapsto j+1 \pmod n
\] 
and generates a holomorphic \(\mathbb Z_n\)-action. This action commutes with the anti-holomorphic mirror reflection (\emph{a.k.a.}  Schottky involution)
$\iota$ \eqref{eq:iota},
which exchanges the original copy of the branched annulus $\mathbb A_n(x)$ with its mirror.  The annulus also admits the reflection about the horizontal line passing through the branch point \(x\) 
\[
r(z)=(x-\bar x)+\bar z.
\]
This reflection has \(n\) distinct lifts to the branched cover,
denoted \(r_p\), with \(p=0,\ldots,n-1\). They send $z$ to $(x-\bar x)+\bar z$, but on a different sheet.  On the sheets labels they act as 
\[
j\longmapsto p-j \pmod n.
\]
They are related by cyclic permutation : 
\[
r_{p+1} = f \circ r_p.
\]
Upon doubling, each reflection $r_p$ extends to an antiholomorphic involution of \(\mathscr D(\mathbb A_n(x))\)  fixing both branch points $x$ and $-\Bar{x}$. Unlike $\iota$, these reflections do not commute with the cyclic deck transformation; instead,
\[
r_p \circ f \circ r_p = f^{-1}
\]
since each $r_p$ reverses the ordering of the sheets.  Together with the cyclic permutations of the sheets, these reflections form the dihedral group $D_{2n}$, as illustrated in Fig.~\ref{fig:FlattenedSurface}.

\begin{figure}[h!]
    \centering
    \begin{subfigure}{0.49\textwidth}
        \centering
        \includegraphics[width=\linewidth]{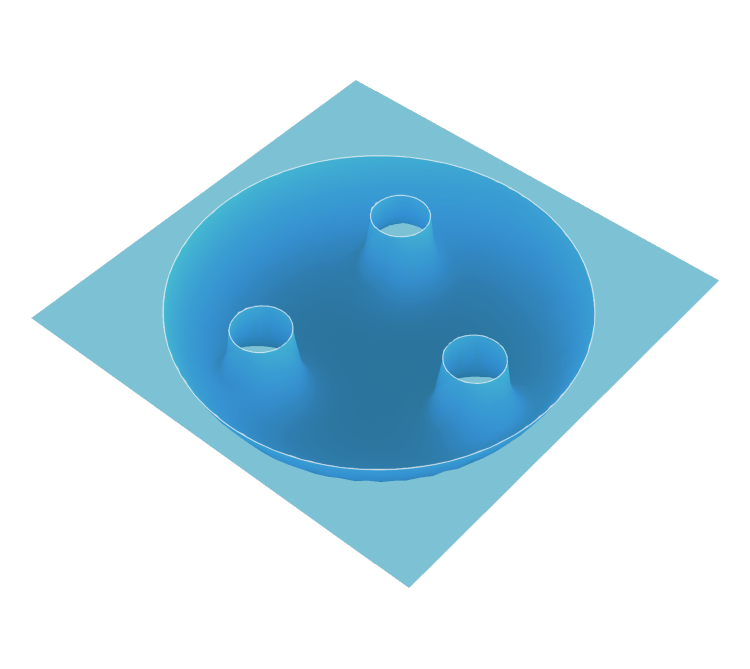}
    \end{subfigure}
    \begin{subfigure}{0.49\textwidth}
        \centering
        \includegraphics[width=\linewidth]{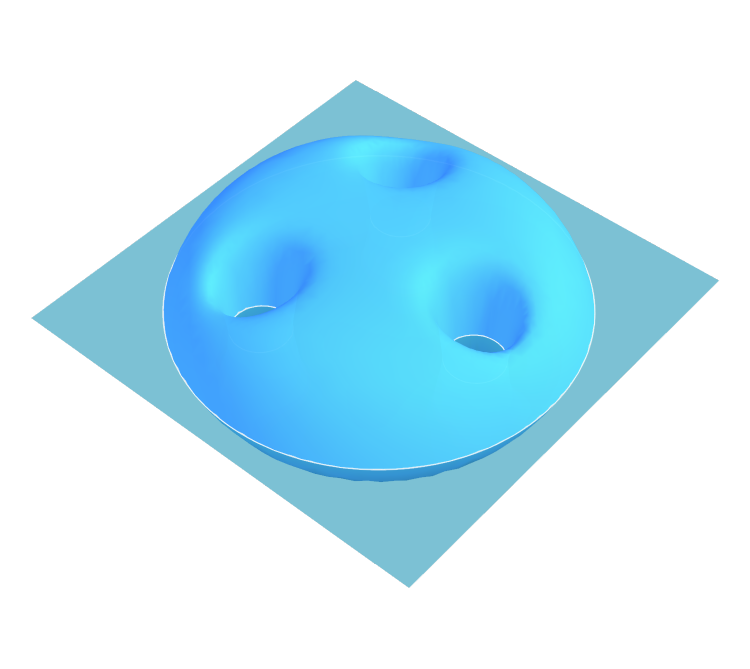}
    \end{subfigure}
    \caption{A representation of the mirror procedure. The flattened representation of $\mathbb{A}_n(x)$ as seen in Fig.(\ref{fig:PizzaWhole}) is put against a mirror, with only its boundary touching it. The branch points touching boundaries are stretched inward. The surface is doubled, and is clearly of genus $g = n$ (in this case $n=3$).}
    \label{fig:MirrorTransfo}
\end{figure}

\subsection{Cycles on the double surface}

\begin{figure}[h!]
    \centering
    \begin{tikzpicture}[scale = 2]
        \draw [->] (-3,0) -- (3,0) ;
        \draw (3,0) node[right]{$\Re z$};
        \draw [->] (0,-0.3) -- (0,3) ;
        \draw (0,3) node[above]{$\Im z$};

        \draw (2.5,-0.1) -- (2.5,2.3) node[midway] {$\diagup$};
        \draw (2.5,-0.1) node[below]{$\frac{1}{2}$};
        \draw (-2.5,-0.1) -- (-2.5,2.3) node[midway] {$\diagup$};
        \draw (-2.5,-0.1) node[below]{$-\frac{1}{2}$};

        \draw (-2.5,2.3) -- (2.5, 2.3) ;
        \draw (-0.1,2.3) node {$/$};
        \draw (0.1,2.3) node {$/$};
        \draw (-0.1,0) node {$/$};
        \draw (0.1,0) node {$/$};

        \draw (0,2.4) node[above right]{$\tau = i b$};

        \fill[opacity = 0.2] (0,0) -- (0,2.3) -- (-2.5,2.3) -- (-2.5,0) -- cycle;

        \draw[
            decorate,
            decoration={
                snake,
                amplitude=0.8mm,
                segment length=5mm
            }
        ]
        (-0.833,1) -- (0.833,1);

        \draw (0.833,1) node {$\times$};
        \draw (0.833,1) node[above] {$x$};

        \draw (-0.833,1) node {$\times$};
        \draw (-0.833,1) node[above] {-$\Bar{x}$};

        \draw [very thick, forestgreen(web)] (0,0.2) -- (2.5,0.2) node[midway, above]{$\mathcal{A}_i^+$} node[midway] {$\boldsymbol{>}$};

        \draw [very thick, blue] (-2.5,0.1) -- (0,0.1) node[midway, above]{$\mathcal{A}_i$} node[midway] {$\boldsymbol{>}$};
        \draw [very thick, blue] (0,0.1) -- (2.5,0.1);

        \draw [very thick, red] (2.4,0) -- (2.4,2.3) node[midway, left]{$\mathcal{B}_j$} node[midway] {$\boldsymbol{\wedge}$};
        
    \end{tikzpicture}
    \caption{Each sheet of $\mathscr{D}(\mathbb{A}_n(x))$ is represented as a torus with a branch line going through it in the middle. The mirrored component is shaded. The cycle $\mathcal{A}_i^+$ is the horizontal cycle lying within $\mathbb{A}_n(x)$. Its extension to the double is written $\mathcal{A}_i$. $\mathcal{B}_j$ runs along $\Re z = 1/2$, which is equivalent, by periodicity, to $\Re z = - 1/2$.}
    \label{fig:Cycles}
\end{figure}
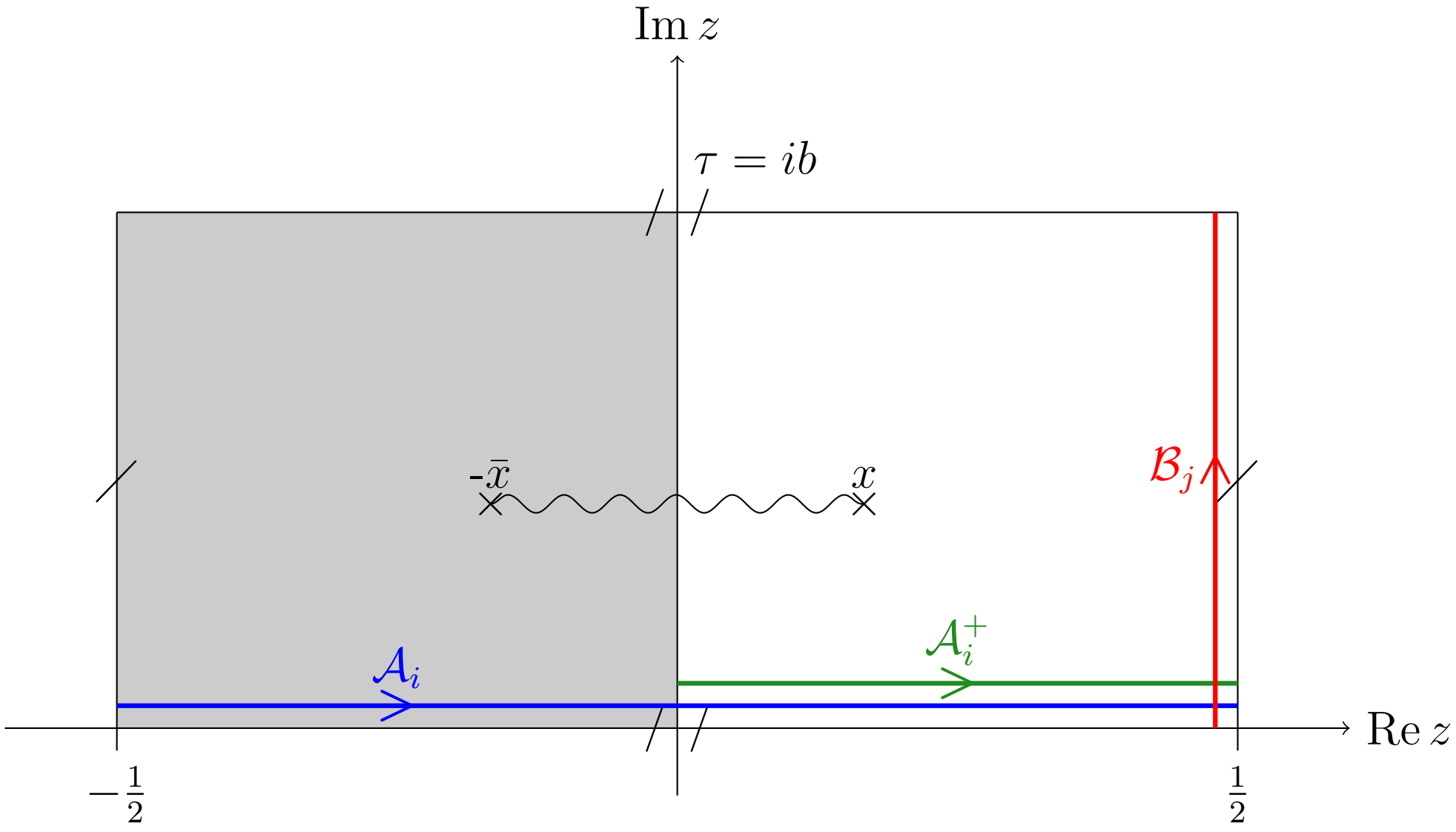

For later calculations it will be convenient to choose a basis of \(H_1(\mathscr D(\mathbb A_n(x)),\mathbb Z)\), that is the homology of \(\mathscr D(\mathbb A_n(x))\). Concretely, this means selecting a minimal collection of independent closed cycles on the surface. The genus of this surface is $n$ as follows directly from the Riemann-Hurwitz formula. A particularly natural homology basis is obtained by lifting the standard cycles of the base torus to the $n$ sheets of the covering.  This yields a canonical set of $2n$ cycles adapted to the cyclic structure of the branched cover: see Fig.~\ref{fig:Cycles}. To be more specific, let $\mathcal A_0$ and $\mathcal B_0$ denote the canonical homology cycles on the sheet $j=0$ of $\mathscr D(\mathbb A_n(x))$, which we shall call the reference sheet. We choose
$\mathcal A_0$ to be the horizontal cycle and $\mathcal B_0$ the vertical cycle, oriented as in Fig.~\ref{fig:Cycles}. Their intersection number is
\[
\#(\mathcal A_0,\mathcal B_0)=1.
\]
We also denote by $\mathcal A_0^+$ the restriction of $\mathcal A_0$ to the physical annulus.

Let \(f\) be the generator of the cyclic deck transformation group, sending each sheet to the next. The remaining cycles are defined by
\[
\mathcal A_{j}=f(\mathcal A_{j-1}),
\qquad
\mathcal B_{j}=f(\mathcal B_{j-1}),
\qquad
\mathcal A_{j}^{+}=f(\mathcal A_{j-1}^{+}),
\qquad
j=1,\ldots,n-1.
\]
In this way we obtain a basis
\[
\{\mathcal A_j,\mathcal B_j\}_{j=0}^{n-1}
\]
of \(H_1(\mathscr D(\mathbb A_n(x)),\mathbb Z)\), satisfying
\[
\#(\mathcal A_i,\mathcal B_j)=\delta_{ij},
\qquad
\#(\mathcal A_i,\mathcal A_j)
=
\#(\mathcal B_i,\mathcal B_j)
=0.
\]

The antiholomorphic involution \(\iota\) acts diagonally on this basis. Since \(\iota\) is realized as a sheetwise reflection, it reverses the orientation of the \(\mathcal A\)-cycles while preserving that of the \(\mathcal B\)-cycles:
\[
\iota(\mathcal A_j)=-\mathcal A_j,
\qquad
\iota(\mathcal B_j)=\mathcal B_j.
\]
As we shall see in Sec.~\ref{sc:periodmatrix}, this symmetry implies that the period matrix of
\(\mathscr D(\mathbb A_n(x))\) is purely imaginary.

\subsection{Period matrix}\label{sc:periodmatrix}

Since $\mathscr{D}(\mathbb A_n(x))$ is a compact Riemann surface with genus $n$, the space of holomorphic \(1\)-forms on $\mathscr D(\mathbb A_n(x))$ is $n$-dimensional. The group $\mathbb{Z}_n$ of cyclic permutations acts linearly on this space, and it is natural to choose a basis of holomorphic differentials which diagonalizes this action. One can construct holomorphic differentials \(\eta_k\), for \(k=0,\ldots,n-1\), satisfying
\[
f^*\eta_k= e^{-2\pi ik/n}\,\eta_k.   
\]
A convenient explicit choice is \cite{ATICK1987}
\begin{equation}
  \eta_{k} = \frac{\vartheta_1\left( z - \zeta_k \right)}{\vartheta_1(z-x)^{k/n} \vartheta_1(z+\xb)^{(n-k)/n}} \, dz \,,
  \qquad \zeta_k = \frac{kx-(n-k)\xb}{n} \,.
\end{equation}
where $\eta_0=dz$ is the invariant form pulled back from the torus.
These differentials are uniquely characterized (up to normalization) by their
monodromy under the deck transformation and by the requirement that they be
holomorphic on the branched cover. The branch points at \(x\) and
\(-\xb\) are encoded in the fractional powers appearing above.

The period matrix of $\mathscr D (\mathbb A_n(x))$  is obtained by integrating these differentials over the
canonical homology basis $\{\mathcal A_i,\mathcal B_i\}_{i=0}^{n-1}$. It has been computed in  \cite{Datta2014,ChenWu2015}. We briefly review this computation below. We introduce the matrices of \(A\)- and \(B\)-periods
\[
A_{jk}
=
\oint_{\mathcal A_j}\eta_k,
\qquad
B_{jk}
=
\oint_{\mathcal B_j}\eta_k .
\]
The \(\mathbb Z_n\)-symmetry considerably simplifies the computation of these
periods. Since $\mathcal A_{j+1}=f(\mathcal A_j)$, $\mathcal B_{j+1}=f(\mathcal B_j)$ and $f^*\eta_k=e^{-2\pi ik/n}\eta_k$, these matrices are fixed by their first row $A_k\equiv A_{0k}$, $B_k\equiv B_{0k}$:
\[
A_{jk}=e^{-2\pi ijk/n}A_k,
\qquad
B_{jk}=e^{-2\pi ijk/n}B_k .
\]
A standard result in the theory of Riemann surfaces states that the matrix $A$ is invertible (in this setup this amounts to $A_k \neq 0$ for all $k$), so there is a basis of holomorphic differentials $\{\omega_j\}$ satisfying
\[
\oint_{\mathcal A_i}\omega_j=\delta_{ij}.
\]
Explicitly,
\begin{equation} \label{eq_normalized_holomorphic_diff}
  \omega_j=\sum_k (A^{-1})_{kj}\,\eta_k=\frac{1}{n}\sum_{k=0}^{n-1} e^{\frac{2\pi i jk}{n}}\,\frac{\eta_k}{A_k}\,.
\end{equation}
That is, the $\omega_j$ are the discrete Fourier transform of the eigenforms $\eta_k/A_k$, 
and the deck transformation permutes them, $f^*\omega_j=\omega_{j-1}$. The period matrix of \(\mathscr D(\mathbb A_n(x))\) is then defined as the
matrix of \(B\)-periods of the normalized basis:
\[
\Omega_{rs}=\oint_{\mathcal B_r}\omega_s=(BA^{-1})_{rs}
=\frac1n\sum_{k=0}^{n-1}e^{\frac{2\pi ik(s-r)}{n}}\,\frac{B_k}{A_k}\,.
\]
In particular, as a consequence of the $\mathbb Z_n$-symmetry, $\Omega$ is a circulant matrix.
\medskip

A further simplification follows from the holomorphic involution
\[
R = \iota \circ r_0 = r_0 \circ \iota
\]
where we choose $r_0$ as the reflection that preserves the zeroth sheet. On that sheet:
\[
R(z) = (x-\xb) - z.
\]
 It acts on holomorphic $1$-forms as 
\[
R^* \eta_k =  - \eta_{n-k} 
\]
while it acts on paths as $R(\mathcal{A}_j) = - \mathcal{A}_{n-j}$ and $ R(\mathcal{B}_j) = - \mathcal{B}_{n-j}$. 
It follows that 
\[
A_{k} =    A_{n-k}, \qquad B_{k} =  B_{n-k},
\]
and therefore 
\[
 \Omega_{rs} = \frac{1}{n} \sum_{k=0}^{n-1}  \frac{B_{k}}{A_{k}}  \cos \left( \frac{2\pi  k (s-r)}{n} \right)
\]
Finally the existence of the mirror reflection $\iota$ implies that the period matrix is purely imaginary. Indeed 
\[
\iota^* \eta_k =  - \overline{\eta}_{n-k}
\]
implies that 
\[
A_{k} =  \overline{A}_{n-k}, \qquad B_{k} = - \overline{B}_{n-k},
\]
It follows that $A_{k}\in \mathbb{R}$ and $B_{k}\in i\mathbb{R}$, so that
\[
\Omega=-\overline{\Omega}.
\]
Thus the period matrix is purely imaginary, as a consequence of the action of the Schottky involution $\iota$ on the
canonical homology basis and the resulting reality properties of the period integrals. The period integrals $A_k$ and $B_k$ are discussed in more detail in Appendix~\ref{app:periods}.

\section{Computation of partition functions}
\label{sc:Computations}

The geometric construction described above applies to any conformal field theory. We now specialize to the compact massless boson of compactification radius $R$, whose Euclidean action is
\begin{equation}\label{eq:def_action}
    S[\phi]
    =
    \frac{1}{8\pi}
    \int_{\mathbb A}
    g^{\mu\nu}\partial_\mu\phi\,\partial_\nu\phi
    \sqrt{|g|}\,\dd^2x,
    \qquad
    \phi\equiv\phi+2\pi R.
\end{equation}
The general framework for evaluating partition functions on higher-genus Riemann surfaces was developed in Refs.~\cite{ATICK1987,DIXON198713} for closed surfaces. It was subsequently applied to the computation of R\'enyi entropies for two disjoint intervals on the sphere \cite{Two_intervals_entanglement_2009,Two_intervals_entanglement_2011}, for a single interval on the torus \cite{Datta2014,ChenWu2015}, and more recently extended to surfaces with boundaries in Ref.~\cite{Estienne2024}.

Field configurations decompose into topological sectors labelled by their winding numbers. In each sector there is a unique classical solution (up to additive constants), namely a harmonic $S^1$-valued map satisfying the prescribed winding numbers and boundary conditions.  The field can therefore be written as:
\[
\phi = \phi_0+ \phi_{\mathrm{cl}} + \phi_{\mathrm{qu}} \,,
\]
where $\phi_0$ is the constant zero mode, $\phi_{\mathrm{cl}}$ is a classical solution in a given winding sector, and $\phi_{\mathrm{qu}}$ is the fluctuation field with its zero mode removed. With this decomposition, the action splits into a classical contribution and a quadratic fluctuation term, while the constant zero mode drops out of the action. Consequently, the partition function factorizes as
\begin{equation}
\Zp^{(\alpha)}=  \Zp_{\mathrm{cl}}^{(\alpha)}\, \Zp_{\mathrm{qu}}^{(\alpha)},
\end{equation}
where
\begin{equation}
  \Zp_{\rm cl}^{(\alpha)}= \sum_{\rm windings}e^{-S[\phi_{\rm cl}]}
\end{equation}
denotes the discrete sum over winding sectors, and 
\begin{equation}
  \Zp_{\rm qu}^{(\alpha)} =  \int\mathcal D\phi_{\rm qu}\,e^{-S[\phi_{\rm qu}]}.
\end{equation}
is the Gaussian integral over the quantum fluctuations around the classical solution.  

The treatment of the constant zero mode depends on the boundary conditions.
For Dirichlet boundary conditions it is absent, whereas for Neumann boundary
conditions it survives as an unconstrained constant mode and contributes a
factor equal to the target-space volume, $2\pi R$. This zero-mode factor is
understood to be included in the corresponding partition function.

The factorization of the partition function allows the classical and quantum contributions to be evaluated independently. The remainder of this section is devoted to their computation.

\subsection{Conserved charges and ensembles}

In the absence of boundaries, the compact boson admits two independent global $U(1)$ symmetries. The first is the shift symmetry $\phi\longrightarrow\phi+\alpha$, 
with Noether current
\begin{equation}
    j^\mu=\frac{R}{4\pi}\partial^\mu\phi .
\end{equation}
and charge 
\begin{equation}
 Q =  \int  j^{\,0}\,\dd x  = R\int \Pi (x)\,\dd x
\end{equation}
where $\Pi(x) = \frac{1}{4\pi} \partial_t \phi(x)$ is the canonical momentum.  The second is the topological (winding) symmetry, associated with the identically conserved current
\begin{equation}
    \tilde j^{\,\mu}
    =
    \frac{1}{2\pi R}\varepsilon^{\mu\nu}\partial_\nu\phi ,
\end{equation}
whose charge
\begin{equation}
    \tilde Q
    =
    \int \tilde j^{\,0}\,\dd x
    =
    \frac{1}{2\pi R}\int \partial_x\phi\,\dd x
\end{equation}
measures the winding number of the compact field along space. The normalizations are chosen such that both charges are integer-valued. The presence of boundaries generally breaks one of these symmetries. Neumann boundary conditions preserve only the shift symmetry, whereas Dirichlet boundary conditions preserve the topological symmetry. These two symmetries, together with their corresponding boundary conditions, are exchanged under $T$-duality.
\medskip

The grand-canonical partition function associated with a conserved charge $Q$ is
\begin{equation}
\label{eq_generic_grand_canonical}
    \Zp(T,\mu)
    =
    \Tr\,e^{-(H-\mu Q)/T} .
\end{equation}
The canonical ensemble is obtained by fixing the charge to a definite value
$Q=M$ rather than summing over charge sectors weighted by a chemical potential.

For the topological charge, the conserved charge is simply the winding number of the compact boson. Introducing a chemical potential therefore amounts to assigning a weight to each winding sector. In the Euclidean path integral, this is implemented by coupling the chemical potential directly to the topological current,
\begin{equation}
    S = S_0  -   \frac{\mu}{2\pi R}    \int \partial_x\phi\,\dd^2x
\end{equation}
with $S_0$ the action of the free massless boson \eqref{eq:def_action}.
Since this coupling depends only on the harmonic part of the field, it modifies only the classical winding sum, while the Gaussian fluctuation determinant is unchanged:
\begin{equation*}
\Zp_{\mathrm{cl}}^{(\alpha)} \longrightarrow \Zp_{\mathrm{cl}}^{(\alpha)}(\mu), \qquad \Zp_{\mathrm{qu}}^{(\alpha)}\ \text{unchanged}.
\end{equation*}

The shift charge is more subtle because it involves the canonical momentum rather than a topological invariant. Its Euclidean implementation requires coupling the boson to a background gauge field, which produces a quadratic term in the chemical potential. On the replica geometry, fixing the charge independently on each sheet furthermore requires a distinct background field on every replica. Nevertheless, as in the topological case, the background gauge field couples only to the harmonic part of the boson, so only the classical contribution is modified, while the quantum fluctuation determinant remains unchanged. Since the construction is somewhat involved, we defer it to Appendix~\ref{app:Neumann_ensembles}, where we derive the generating function with arbitrary replica-dependent twists, from which both the grand-canonical and canonical partition functions follow immediately.

\subsection{Classical contribution}

Classical solutions \(\phi_{\mathrm{cl}}\) on \(\mathbb A_n(x)\) are harmonic \(S^1\)-valued functions satisfying either Dirichlet or Neumann boundary conditions. They decompose into topological sectors labeled by their winding numbers:
\[
\begin{cases}
\displaystyle
\int_{\mathcal A_j^+} \dd \phi_{\mathrm{cl}}
\in 2\pi R\,\mathbb Z,
& \text{Dirichlet},\\[2mm]
\displaystyle
\oint_{\mathcal B_j} \dd \phi_{\mathrm{cl}}
\in 2\pi R\,\mathbb Z,
& \text{Neumann}.
\end{cases}
\]
To compute the classical contribution
\(
\Zp_{\mathrm{cl}}^{(\alpha)}[\mathbb A_n(x)],
\)
it is convenient to pass to the double 
$\Tbb_n(x,-\xb)$. Any classical solution \(\phi_{\mathrm{cl}}\) on \(\mathbb A_n(x)\) extends uniquely to a harmonic function on the double. We denote the extension by the same symbol \(\phi_{\mathrm{cl}}\). It is uniquely determined by
\[
\phi_{\mathrm{cl}}(\iota(z))
=
\varepsilon\,\phi_{\mathrm{cl}}(z),
\]
with \(\varepsilon=-1\) for Dirichlet and \(\varepsilon=+1\) for Neumann boundary conditions. On the double, the winding conditions become
\[
\begin{cases}
\displaystyle
\oint_{\mathcal A_j} \dd \phi_{\mathrm{cl}}
\in 4\pi R\,\mathbb Z,
\qquad
\oint_{\mathcal B_j} \dd \phi_{\mathrm{cl}}=0,
& \text{Dirichlet},\\[3mm]
\displaystyle
\oint_{\mathcal A_j} \dd \phi_{\mathrm{cl}}=0,
\qquad
\oint_{\mathcal B_j} \dd \phi_{\mathrm{cl}}
\in 2\pi R\,\mathbb Z,
& \text{Neumann},
\end{cases}
\]
where the vanishing windings are consequences of the parity of $\phi_{\mathrm{cl}}$ under reflection.
\medskip

Conversely, any harmonic function on the double satisfying the above period conditions automatically has the required parity under the involution \(\iota\). Indeed, the action of \(\iota\) on the homology cycles preserves the prescribed periods, and harmonic \(1\)-forms are uniquely determined by their periods. Therefore
\[
\phi_{\mathrm{cl}}\circ\iota
=
\varepsilon\,\phi_{\mathrm{cl}},
\]
and \(\phi_{\mathrm{cl}}\) descends uniquely to a classical solution on \(\mathbb A_n(x)\) with the appropriate boundary conditions.

The classical action on the cover of the annulus is simply given by half that of the double, since the Lagrangian density is invariant under the mirror reflection 
\begin{equation}
  S_{\mathbb A_n}[\phi_{\mathrm{cl}}] = \frac{1}{2}S_{\mathscr D[\mathbb A_n]}[\phi_{cl}] \,.
\end{equation}
On the closed double surface, the classical action can be evaluated directly in terms of the winding numbers and the period matrix  \cite{alvarez1986theta}. This computation is reviewed in Appendix~\ref{app_classical_action}. The result is 
\begin{itemize}
\item for Dirichlet B.C. with windings $\oint_{\mathcal A_j^+} \dd \phi_{\mathrm{cl}} =  2\pi R\, m_j$, the classical action is 
\[ 
 S_{\mathbb A_n}[\phi_{\mathrm{cl}}]  = - i \pi R^2\, \mathbf{m}^t \cdot\Omega \cdot\mathbf{m} \,,
\]
\item for Neumann B.C. with windings $\oint_{\mathcal B_j} \dd \phi_{\mathrm{cl}}
= 2\pi R\, m_j$, 
\[ 
S_{\mathbb A_n}[\phi_{\mathrm{cl}}]  =  i \frac{\pi R^2}{4} \, \mathbf{m}^t \cdot \Omega^{-1} \cdot \mathbf{m} \,,
\]
\end{itemize}
where $\mathbf{m}=(m_0,m_1,\dots,m_{n-1})$.
Summing over  windings $\mathbf{m} \in \mathbb{Z}^n$ yields the classical part of the partition functions in the grand-canonical ensemble, at vanishing chemical potential : 
\begin{equation} \label{eq:classical_partition_function}
  \boxed{
    \begin{cases}
      \displaystyle
      \Zp_{\mathrm{cl}}^{(D)}[\mathbb A_n(x)] = \sum_{\mathbf{m} \in \mathbb{Z}^n} e^{i\pi R^2  \mathbf{m}^t  \Omega  \mathbf{m}}
      =  \Theta(R^2 \Omega) \,,
      \\[2mm]
      \displaystyle
      \Zp_{\mathrm{cl}}^{(N)}[\mathbb A_n(x)] = \sum_{\mathbf{m} \in \mathbb{Z}^n} e^{-i\frac{\pi R^2}{4}  \mathbf{m}^t  \Omega^{-1}  \mathbf{m}}
      = \Theta \left(-\frac{R^2}{4} \Omega^{-1} \right) \,,
  \end{cases}}
\end{equation}
where we use the Siegel $\Theta$ function defined in Appendix~\ref{app:elliptic}.  

\subsubsection{Grand-canonical ensemble}

Introducing a chemical potential is particularly simple in the Dirichlet case, since the conserved charge coincides with the winding number. Each winding sector is therefore weighted by a factor $e^{\frac{\mu}{T} m_j}$ on each sheet : 
\begin{equation}
  \label{eq:classical_partition_function_chemical_potential}
  \Zp_{\mathrm{cl}}^{(D)}[\mathbb A_n(x)] = \sum_{\mathbf{m} \in \mathbb{Z}^n} e^{i\pi R^2  \mathbf{m}^t  \Omega  \mathbf{m}} e^{ \frac{\mu}{T} \sum_i m_i } =  \Theta 
  \bmat{0}{\frac{1}{2\pi i} \frac{\mu}{T}  \mathbf{1}}
  \left( R^2 \Omega \right)
  =\Theta\left(\left.\frac{1}{2\pi i} \frac{\mu}{T}  \mathbf{1} \right| R^2 \Omega \right) \,,
\end{equation}
with $\mathbf{1} = (1,\dots,1)^T$ the $n$-dimensional vector filled with 1's.  The Neumann case is discussed in Appendix~\ref{app:Neumann_ensembles}, and the result is 
\begin{equation}
  \boxed{
    \begin{cases}
      \displaystyle
      \Zp_{\mathrm{cl}}^{(D)}(\mu)=  \Theta 
      \bmat{0}{\frac{1}{2\pi i}  \frac{\mu}{T}\mathbf{1} }
      \left( R^2 \Omega \right)
      =\Theta\left(\left.\frac{1}{2\pi i} \frac{\mu}{T} \mathbf{1} \right| R^2 \Omega \right) \,,
      \\[2mm]
      \displaystyle
      \Zp_{\mathrm{cl}}^{(N)}(\mu) = \Theta 
      \bmat{\frac{1}{2\pi i}  \frac{\mu}{T}\mathbf{1} }{0}
      \left(  -\frac{R^2}{4} \Omega^{-1} \right)
      =\sqrt{\det\left(-\frac{4i\Omega}{R^2}\right)} \,
        \Theta \left(\left. \frac{1}{2\pi i}  \frac{\mu}{T}\mathbf{1}  \right| \frac{4}{R^2} \Omega \right) \,.
  \end{cases}}
\end{equation}

\subsubsection{Canonical ensemble}

In the Dirichlet case, fixing the conserved charge amounts to fixing the winding number on every replica,
\begin{equation}
  \mathbf{m} = (M,\cdots,M) .
\end{equation}
The Neumann case is more subtle, and is treated in Appendix~\ref{app:Neumann_ensembles}. The end results read:
\begin{equation}
  \boxed{
    \begin{cases}
      \displaystyle
      \Zp_{\mathrm{cl}}^{(D)}(M) =  e^{i\pi nR^2M^2\tau}\,,
      \\[2mm]
      \displaystyle
      \Zp_{\mathrm{cl}}^{(N)}(M) = \sqrt{\det\left(\frac{-4i\Omega}{R^2}\right)} \exp\left( i\frac{4\pi}{R^2}M^2  n \tau \right)\,.
  \end{cases}}
\end{equation}

\subsection{Quantum contribution}
\label{app_quantum_contribution}

The quantum contribution $\Zp^{(\alpha)}_{\mathrm{qu}}(x)$ is formally the
partition function of a non-compact boson (with the zero mode removed) on
the branched cover $\mathbb A_n(x)$. Its dependence on the modulus $x$ is
determined by the one-point function of the stress tensor,
\[
\langle T(z)\rangle_{\mathbb A_n(x)}^{(\alpha)}.
\]
For the bosonic field $\phi = \phi_{\mathrm{qu}}$, this is obtained from the Green function as
\begin{equation*}
\langle T(z)\rangle_{\mathbb A_n(x)}^{(\alpha)}
=
\frac12
\lim_{w\to z}
\left[
\langle J(z)J(w)\rangle_{\mathbb A_n(x)}^{(\alpha)}
-\frac{1}{(z-w)^2}
\right]
\end{equation*}
where $J(z) = i \partial_z \phi(z)$ is the chiral current.  
The key geometric object is therefore the bidifferential
\[
   B^{(\alpha)}(z,w)=\langle J(z)J(w)\rangle^{(\alpha)}_{\mathbb A_n(x)}\,dz\otimes dw \, .
   \]
Using the reflection principle, $B^{(\alpha)}$ admits an analytic continuation to the double of $\mathbb A_n(x)$. The field has definite parity under the mirror reflection, $\phi\circ\iota=\varepsilon\,\phi$ with $\varepsilon=-1$ for Dirichlet and $\varepsilon=+1$ for Neumann, so for $z$ on the mirror copy
\begin{equation}
\label{eq_Green_mirror}
 B^{(\alpha)}(z,w)=-\varepsilon\,\big\langle\bar J(-\bar z)\,J(w)\big\rangle^{(\alpha)}_{\mathbb A_n(x)}\,dz\otimes dw ,\qquad \bar J=i\bar\partial\phi ,
\end{equation}
  and similarly in the variable $w$. On the fixed locus of $\iota$ the boundary condition gives $J=-\varepsilon \bar{J}$
   ($\phi$ is constant along a Dirichlet boundary and has vanishing normal derivative on a Neumann one), so the two definitions agree there and $B^{(\alpha)}$ extends holomorphically across the boundary. The resulting object is a symmetric $1\boxtimes1$ form on the double with the canonical singularity
\begin{equation}
\label{eq_Green_pole}
B^{(\alpha)}(z,w)
\sim
\frac{dz\otimes dw}{(z-w)^2}
+\mathrm{analytic}, \qquad (z \to w) \,.
\end{equation}
Furthermore the field $\phi_{\mathrm{qu}}$ satisfies : 
\begin{equation}
\begin{cases}
\displaystyle
\oint_{\mathcal A_j^+} \dd \phi_{\mathrm{qu}} =0
& \text{Dirichlet},\\[2mm]
\displaystyle
\oint_{\mathcal B_j} \dd \phi_{\mathrm{qu}}  =0 
& \text{Neumann}.
\end{cases}
\end{equation}
Applying this to the Green's function, and using the mirror relation \eqref{eq_Green_mirror}, these conditions translate
into the period normalization of the bidifferential (see App. \ref{app_analytic_continuation_Green}):
\begin{equation}
\label{eq_Green_periods}
\begin{cases}
\displaystyle
\oint_{z \in \mathcal A_j}B^{(D)}(z,w)=0 \, ,& \\
\displaystyle
\oint_{z\in \mathcal B_j}B^{(N)}(z,w)=0 \,.  &
\end{cases}
\end{equation}
It is a standard result that a symmetric bidifferential is uniquely determined by its singularity \eqref{eq_Green_pole} together with either of the normalizations \eqref{eq_Green_periods}
\cite{bergman2005kernel}. In particular, the Dirichlet bidifferential $B^{(D)}$ is the fundamental differential of the second kind, also known as the Bergman kernel, and admits the representation \cite{eynard2018lectures}
\begin{equation}
  B^{(D)}(z,w) = \partial_z \partial_w \log \Theta[\boldsymbol{\delta}]({\bf u}(z) - {\bf u}(w)| \Omega) 
\end{equation}
where $\Theta[\boldsymbol{\delta}]$ denotes the Siegel theta function with characteristic as defined in \eqref{eq:SiegelTheta_char_def}, $\boldsymbol{\delta}$ is an odd half-integer characteristic, and ${\bf u}$ is the Abel map,
\begin{equation}
  {\bf u}(z) = \left( \int_{z_0}^z \omega_0, \dots , \int_{z_0}^z \omega_{n-1} \right)  \quad \textrm{mod} \quad \mathbb{Z}^n + \Omega \mathbb{Z}^n\,.
\end{equation}
where $\{\omega_j\}$ is the basis of holomorphic differentials normalized by
\(
\oint_{\mathcal A_i}\omega_j=\delta_{ij}.
\)
Here, $z_0$ is an arbitrary base point whose dependence cancels in the difference ${\bf u}(z)-{\bf u}(w)$. Moreover, $B^{(D)}$ satisfies
\begin{equation}
\oint_{z\in\mathcal B_j} B^{(D)}(z,w)
=
2\pi i\,\omega_j(w).
\end{equation}
Consequently, the Neumann bidifferential is obtained as
\begin{equation}
B^{(N)}(z,w)
=
B^{(D)}(z,w)
-
2\pi i
\sum_{i,j}
(\Omega^{-1})_{ij}\,
\omega_i(z)\otimes\omega_j(w).
\end{equation}
In practice, however, it is convenient to exploit the $\mathbb Z_n$
symmetry of the cover to compute the Green functions. Let $\phi_j$ denote the field on the $j$-th sheet and define
the Fourier modes
\begin{equation}
\tilde{\phi}_k
=
\frac{1}{\sqrt n}
\sum_{j}
e^{-2\pi i k j/n}\phi_j,
\qquad
k=0,\dots,n -1 .
\end{equation}
These modes diagonalize the cyclic permutation symmetry and transform as
\[
\tilde{\phi}_k\longrightarrow
e^{2\pi i k/n}\tilde{\phi}_k
\]
around the branch point. For a real boson, $\tilde{\phi}_k$ and $\tilde{\phi}_{-k}$ are related by
complex conjugation. It is therefore convenient to introduce a complex
boson $\Phi=\phi_1+i\phi_2$, whose Fourier modes are independent;
the real-boson partition function is then recovered by taking the square root of the complex boson result. After complexification  the discrete Fourier modes $\Phi^{(k)}$ decouple from one another, and the branched-cover problem then decomposes into independent
twisted sectors:
\begin{equation}
\left(\Zp_{\mathrm{qu}}^{(\alpha)}[\mathbb A_n(x)]\right)^2
\propto
\prod_{k=1}^{n-1}
\Big\langle \mathcal T_{k/n}(x)\Big\rangle_{\mathbb A}^{(\alpha)},
\end{equation}
where the proportionality factor is independent of $x$. Here
$\mathcal T_{k/n}$ denotes the $\mathbb Z_n$ orbifold twist field, in the
terminology of \cite{ATICK1987}, implementing the monodromy
\[
\Phi\longmapsto e^{2\pi i k/n}\Phi.
\]
The $k=0$ sector is untwisted and therefore contributes only an
$x$-independent factor. In  App.~\ref{app:quantum} it is shown that 
\begin{equation}
  \partial_x \log \langle\mathcal T_{k/n}(x)\rangle_{\mathbb A}^{(\alpha)} =  - \partial_x    \log \left[ C_k(x)  \left( \vartheta_1(x+\bar{x})^{\frac{k(n-k)}{n^2} } \right)  \right]
 \end{equation}
where 
\begin{equation}
  \begin{cases}
    \displaystyle
    C_k(x)= A_k(x),
    &\text{Dirichlet},\\[2mm]
    \displaystyle
    C_k(x)=B_k(x),
    &\text{Neumann}.
  \end{cases}
\end{equation}
This means 
\begin{equation}\label{eq:derlogZ}
  \partial_x \log \Zp_{\mathrm{qu}}^{(\alpha)}[\mathbb A_n(x)]
  = \Delta_n \partial_x \log \left( \frac{\vartheta_1^\prime(0)}{\vartheta_1(x + \Bar{x})} \right) + \partial_x \log \mathcal{E}_n^{(\alpha)}(x|\tau)
\end{equation}
with $\mathcal{E}_n^{(\alpha)}$ expressed as
\begin{equation}\label{eq:Enalpha}
  \mathcal{E}_n^{(D)}(x|\tau)
  = \frac{1}{\sqrt{\prod_{k=1}^{n-1} A_k(x)}}, \qquad \mathcal{E}_n^{(N)}(x|\tau) = \frac{1}{\sqrt{\prod_{k=1}^{n-1} B_k(x)}}
\end{equation}
and
\begin{equation}
    \Delta_n = \frac{1}{12} \left( n - \frac{1}{n} \right) 
\end{equation}
and we end up with
\begin{equation}
\boxed{\Zp_{\mathrm{qu}}^{(\alpha)}[\mathbb A_n(x)]  \propto  \mathcal{E}_n^{(\alpha)}(x|\tau)\, \left( \frac{\vartheta_1^\prime(0)}{\vartheta_1(x + \Bar{x})} \right)^{\Delta_n }  }
\end{equation}
up to an overall prefactor that does not depend on $x$.

\subsection{Normalization and final result}

The ratio of partition functions \eqref{eq:link_twist_partition_function} is now readily obtained
\begin{equation}\label{eq:logZ}
\frac{\Zp^{(\alpha)}[\mathbb A_n(x)] }{\left(\Zp^{(\alpha)}[\mathbb A] \right)^n }  = \langle \sigma_n(x)  \psi^{\dag}_n(0) \rangle^{(\alpha)}_{\mathbb{A}} =  C_n^{(\alpha)}(R,\tau)  \, \mathcal{E}_n^{(\alpha)}(x|\tau)\, \frac{\Zp_{\mathrm{cl}}^{(\alpha)}[\mathbb A_n(x)]}{\left( \Zp_{\mathrm{cl}}^{(\alpha)}[\mathbb A] \right)^n} \,  \left( \frac{\vartheta_1^\prime(0)}{\vartheta_1(x + \Bar{x})} \right)^{\Delta_n }  
\end{equation}
up to a prefactor $C_n^{(\alpha)}(R,\tau)$ that does not depend on $x$. It is determined from the short-distance behavior
\begin{equation}\label{eq:OPE_sigma}
\sigma_n(x)\times \psi^{\dag}_n(0) \sim \frac{g^{1-n}_{\alpha}}{(x+\bar{x})^{\Delta_n}}  \mathbbm{1}, \qquad (x \to 0)
\end{equation}
where $g_\alpha$ is related to the Affleck-Ludwig boundary entropy \cite{PhysRevLett.67.161}. In this case, they are known to be
\begin{equation}\label{eq:g}
\begin{cases}
\displaystyle
g_D = 1/\sqrt{R},
&\text{Dirichlet},\\[2mm]
\displaystyle
g_N = \sqrt{R/2},
&\text{Neumann}.
\end{cases}
\end{equation}
In the $x\to 0$ limit, $\eta_{k} \to dz$, so that $A_k(x) \to 1$ and $B_{k}(x) \to \tau$. This implies 
\begin{equation}
\Omega_{rs}  \to \tau \delta_{rs}, \qquad (x \to 0).
\end{equation}
In this limit the replicated surface degenerates into $n$ disconnected annuli, and the Siegel theta function factorizes
\begin{equation}\label{eq:Thetalimitfactor}
\Zp_{\mathrm{cl}}^{(\alpha)}[\mathbb A_n(x)] \to \left( \Zp_{\mathrm{cl}}^{(\alpha)}[\mathbb A] \right)^n 
\end{equation}
in both grand-canonical and canonical ensembles. Matching with the operator product expansion therefore fixes
\begin{equation}\label{eq:knalpha}
    C_n^{(D)}(R,\tau) = R^{\frac{n-1}{2}} , \qquad C_n^{(N)}(R,\tau) = (2 \tau/R)^{\frac{n-1}{2}}.
\end{equation}
At this stage the $T$-duality of the compact boson becomes manifest : the Neumann and Dirichlet partition functions are indeed related by the standard duality transformation
\[
R \longleftrightarrow \frac{2}{R}.
\]
For Dirichlet boundary conditions, the normalized partition function in the grand-canonical ensemble is
\begin{equation}\label{eq:result_GC}
  \boxed{ 
    \frac{\Zp^{(D)}[\mathbb A_n(x)]}{\left(\Zp^{(D)}[\mathbb A] \right)^n }
    =
    \left(\prod_{k=1}^{n-1}\frac{R}{A_k(x)}\right)^{1/2}
    \, \frac{\Theta\left(\left.\frac{1}{2\pi i}  \frac{\mu}{T}\mathbf{1} \right|R^2\,\Omega(x,\tau)\right)}
       {\theta_3\left(\left.\frac{1}{2\pi i}  \frac{\mu}{T} \right|R^2\,\tau\right)^n}
    \, \left( \frac{\vartheta_1^\prime(0)}
         {\vartheta_1(x + \xb)} \right)^{\frac{1}{12} \left( n - \frac{1}{n}\right)}
  }
\end{equation}
In the canonical ensemble, after normalization by the single-sheet partition function, the dependence on the fixed charge $M$ cancels identically, yielding
\begin{equation}\label{eq:result_C}
  \boxed{ 
    \frac{\Zp^{(D)}[\mathbb A_n(x)] }{\left(\Zp^{(D)}[\mathbb A] \right)^n }
    = 
    \left(\prod_{k=1}^{n-1}\frac{R}{A_k(x)}\right)^{1/2}
    \left( \frac{\vartheta_1^\prime(0)}
         {\vartheta_1(x + \xb)} \right)^{\frac{1}{12} \left( n - \frac{1}{n}\right)} 
}
\end{equation}
The corresponding expressions for Neumann boundary conditions are identical, with $R$ replaced by $2/R$.

\section{Limiting regimes}
\label{sc:1ptfct}

Having obtained the finite-temperature finite-size result, we now test it in three limits in which its behavior can be determined independently : the zero-temperature limit, the semi-infinite limit, and the limit in which the interval approaches the size of the system, $\ell\to L$. The first two limits connect our finite-temperature finite-size result to the familiar zero-temperature and semi-infinite geometries, respectively. The third provides a useful global check, since when the interval fills the system the twist correlation function is constrained by the geometry and should reproduce the corresponding thermal partition function. We analyze these limits in turn.

\subsection{Zero temperature}

The low temperature limit corresponds to $\tau \to + i \infty$, that is
\begin{equation}
  b=\frac{1}{2L T}\longrightarrow + \infty.
\end{equation}
This case is obtained as the low-temperature limit for a fixed length system. A first simplification is that
\begin{equation}
  \frac{\vtheta_1(x+\xb)}{\vtheta'_1(0)} \to \frac{\sin[\pi(x+\xb)]}{\pi} \,.
\end{equation}
The integrals $A_k$ and $B_k$ become very simple in this regime, as shown in Appendix~\ref{app:zero_temperature_asymptotic}:
\begin{equation}
  A_k \to  1, \qquad  B_k \sim \tau, \qquad (\tau \to + i \infty )
\end{equation}
Asymptotically, the period matrix $\Omega$ takes the form
\begin{equation}
  \Omega = \tau \mathbbm{1}+\widetilde\Omega
\end{equation}
where $\widetilde\Omega$ has a finite limit and annihilates the zero-mode :  $\widetilde\Omega\,\mathbf 1=0$.  Using $\tau=i/(2LT)$, the Siegel theta function reads 
\begin{equation}
  \Theta\left(\left.\tfrac{1}{2\pi i}\tfrac{\mu}{T}\mathbf 1\right|R^2\Omega\right)
  =\sum_{\mathbf m\in\Zbb^n} e^{-\frac1T\sum_j E(m_j)}\, e^{i\pi R^2\,\mathbf m^t\widetilde\Omega\,\mathbf m},
  \qquad E(m)=\frac{\pi R^2}{2L}\,m^2-\mu m .
\end{equation}
This has a simple interpretation in the open-string channel. With Dirichlet conditions on both boundaries, the doubling trick identifies $\bar J$ with $J$ at the boundary, so that there is a single chiral current $J=i\partial\phi$, whose zero mode measures the winding charge, $a_0=\frac{1}{2\pi}\int_0^L\partial_x\phi\,\dd x=R\,\tilde Q$. The strip Hamiltonian is $H=\frac{\pi}{L}\big(L_0-\frac{1}{24}\big)$ with $L_0=\frac{a_0^2}{2}+N$, $N$ being the oscillator level, so that the lowest state of the sector $\tilde Q=m$ has energy $\frac{\pi}{L}h_m-\frac{\pi}{24L}$, where $h_m=\frac{R^2m^2}{2}$ is the dimension of the boundary-condition-changing operator shifting the Dirichlet value by $2\pi Rm$. This is the first term of $E(m)$, while $-\mu m=-\mu\,a_0/R$ is the coupling to the charge.
\medskip

As $T\to0$ the sum is dominated by $\mathbf m=m_* \mathbf 1$, where $m_*$ is the integer closest to $\mu L/(\pi R^2)$, i.e. the winding charge of the ground state. Since $\widetilde\Omega\,\mathbf 1=0$, this term coincides with the leading term of $\theta_3\left(\left.\tfrac{1}{2\pi i}\tfrac{\mu}{T}\right|R^2\tau\right)^n$, so that their ratio tends to one, as in Eq.~\eqref{eq:Thetalimitfactor}:
\begin{equation}
  \Theta
  \left(\left. \frac{1}{2\pi i}  \frac{\mu}{T}\mathbf{1} \right| R^2\, \Omega (x,\tau) \right)
  \sim \left[\theta_3
    \left(\left. \frac{1}{2\pi i}  \frac{\mu}{T}\right| R^2\, \tau \right) \right]^n 
\end{equation}
The only exception is $\mu L/(\pi R^2)\in\Zbb+\tfrac12$, where the charge sectors $m_*$ and $m_*+1$ are degenerate. The zero-temperature limit of the grand-canonical state is then not a pure state but an equal mixture of the two ground states, and we do not consider this case here. For all other values of $\mu$, the limit $T\to0$ selects the ground state of $H-\mu Q$, with charge $m_*$, and the result does not depend on $\mu$. In particular, the usual zero-temperature case, the ground state of $H$, corresponds to $\mu=0$ and $m_*=0$. The canonical ensemble is unaffected, since it fixes the charge. The Neumann case follows by $R\to2/R$.

As a result, the canonical and grand-canonical expressions have the same asymptotic form in the low-temperature limit : 
\begin{alignat}{1}
    & \aver{\sigma_n(x) \psi^{\dag}_n(0)}_{\Abb}^{(D)} = \frac{\Zp^{(D)}[\mathbb A_n(x)] }{\left(\Zp^{(D)}[\mathbb A] \right)^n } \to
    R^{\frac{n-1}{2}} 
    \, \left(\frac{\sin\pi(x+\xb)}{\pi}\right)^{-\frac{1}{12}(n-\frac 1n)} \,, \\
    & \aver{\sigma_n(x) \psi^{\dag}_n(0)}_{\Abb}^{(N)} = \frac{\Zp^{(N)}[\mathbb A_n(x)] }{\left(\Zp^{(N)}[\mathbb A] \right)^n } \to
    (2/R)^{\frac{n-1}{2}} 
    \, \left(\frac{\sin\pi(x+\xb)}{\pi}\right)^{-\frac{1}{12}(n-\frac 1n)} \,,
\end{alignat}
and thus we recover the expressions for $\aver{\sigma_n(x) \psi^{\dag}_n(0)}^{(\alpha)}$ on the infinite strip of width $1/2$, associated to the R\'enyi entropy at zero temperature \cite{Calabrese_2009}.

\subsection{Semi-infinite system}

We now consider the semi-infinite system obtained by sending $L\to\infty$ while keeping the interval length $\ell$ fixed. The temperature $T$ is also held fixed, so that
\begin{equation}
  b=\frac{1}{2L T}\longrightarrow 0^+.
\end{equation}
The twist insertion on $\mathbb A$ is located at
\begin{equation}
  x=v\,b,\qquad v= \ell \, T,
\end{equation}
where $v$ remains finite in the limit. To describe the corresponding physical geometry, it is necessary to rescale the metric so that the spatial direction retains its original length. We therefore work on the annulus $\mathbb{A}_{L\times T}$, whose fundamental domain is
\begin{equation}
  [0,L]\times[0,1/T].
\end{equation}
With this rescaling, the physical interval length $\ell=v/T$ remains fixed as $L\to\infty$. This simply rescales the twist-correlation function as 
\begin{equation}
\aver{\sigma_n(\ell)\,\psi_n^\dag(0)}_{\mathbb{A}_{L\times T}}^{(\alpha)} = (2L)^{-\Delta_n}\,\aver{\sigma_n(x)\,\psi_n^\dag(0)}_{\Abb}^{(\alpha)} \,.
\end{equation}
In the $\tau \to i0^+$ regime one has 
\begin{equation}
  \vtheta_1(x+\xb)
  = \frac{-ie^{-i\pi (x+\bar{x})^2/\tau}}{\sqrt{-i\tau}} \theta_1(-(x+\bar{x})/\tau|-1/\tau)
  \sim \frac{2}{\sqrt{-i\tau}} e^{- i \frac{\pi}{4 \tau}} \sinh \pi  (v + \bar{v}) 
\end{equation}
while
\begin{equation}
  \vtheta'_1(0) = 2\pi \, \eta^3(\tau)
  = \frac{2\pi \, \eta(-1/\tau)^3}{(-i\tau)^{3/2}}
  \sim \frac{2\pi}{(-i\tau)^{3/2}} e^{- \frac{\pi i }{4 \tau}}
\end{equation}
Therefore 
\begin{equation}
  \frac{\vtheta_1(x+\xb)}{\vtheta_1'(0)} \sim    \frac{  \sinh  2\pi \ell \, T}{2\pi L \, T}
  \end{equation}
The period matrix also becomes asymptotically diagonal (see Appendix~\ref{app:semi_infinite_asymptotic}):
\begin{equation}
  \Omega_{rs} \sim \tau \delta_{rs},
\end{equation}
since $A_k \to 1$ and $B_k \sim \tau$. Like in the zero-temperature limit, the Siegel theta function factorizes, and the canonical and grand-canonical expressions have the same asymptotic form. We obtain
\begin{alignat}{1}
    & \lim_{L\to\infty} \aver{\sigma_n(\ell) \psi^{\dag}_n(0)}_{\mathbb{A}_{L\times T}}^{(D)} = 
    R^{\frac{n-1}{2}} 
    \, \left(  \frac{\sinh 2\pi \ell \, T }{\pi T}   \right)^{-\frac{1}{12}(n-\frac 1n)} \,, \\
    &\lim_{L\to\infty}  \aver{\sigma_n(\ell) \psi^{\dag}_n(0)}_{\mathbb{A}_{L\times T}}^{(N)} = 
    (2/R)^{\frac{n-1}{2}} 
    \, \left(  \frac{\sinh 2\pi \ell \, T }{\pi T}   \right)^{-\frac{1}{12}(n-\frac 1n)} \,.
\end{alignat}
Thus we recover the standard finite-temperature result for an interval touching the boundary in a semi-infinite system \cite{Calabrese_2009}.

\subsection{Large subsystem ($\ell \to L$)}

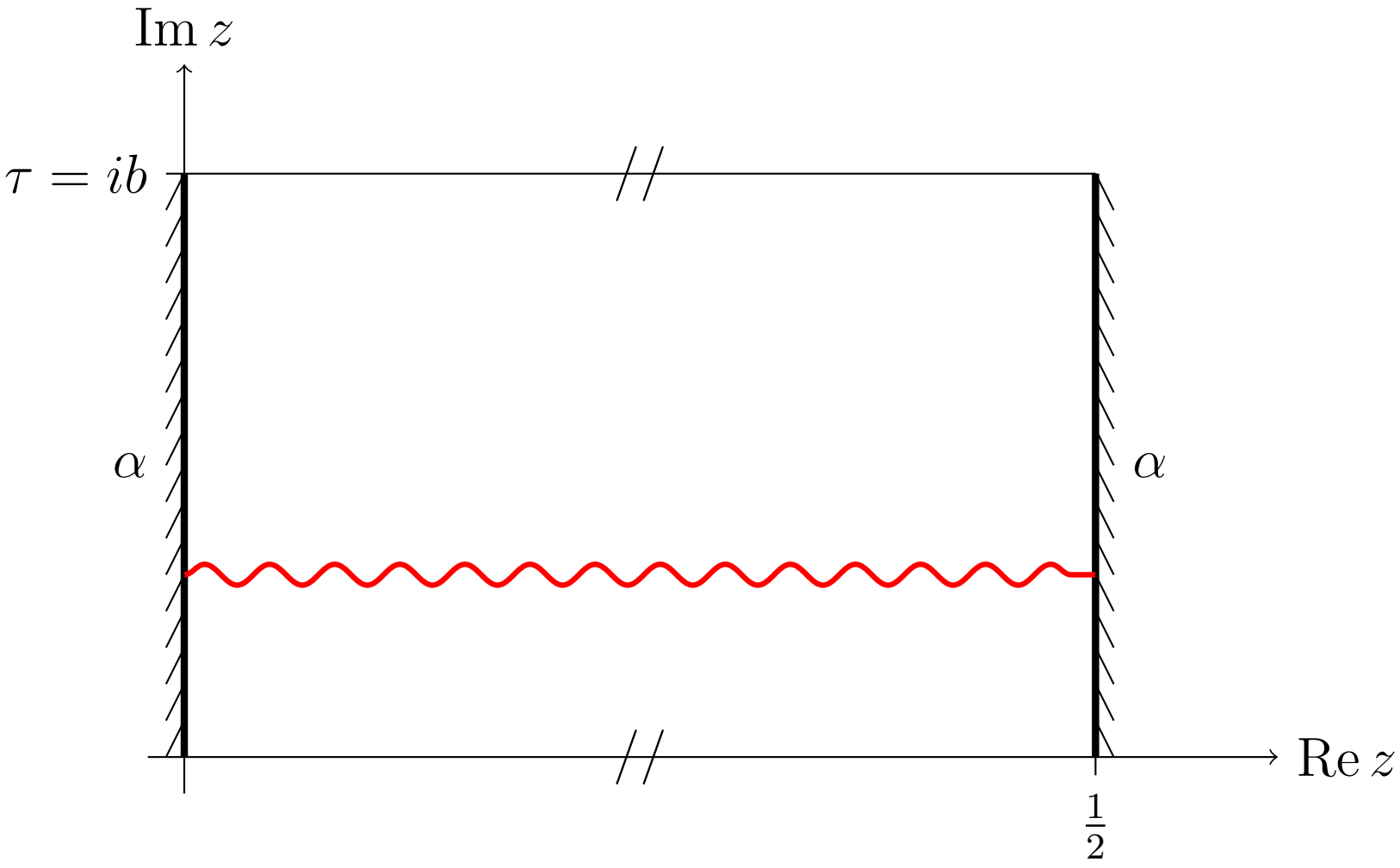
\begin{figure}[h]
    \centering
    \begin{tikzpicture}[scale = 2.8]
        \draw [->] (-0.1,0) -- (3,0) ;
        \draw [->] (0,-0.1) -- (0,1.9) ;
        \draw (3,0) node[right]{$\Re z$};
        \draw (0,1.9) node[above]{$\Im z$};
        \draw (-0.05,1.6) -- (2.5,1.6);
        \draw (2.5,-0.05) -- (2.5,1.6);
        \draw [ultra thick] (0,0) -- (0,1.6);
        \draw [ultra thick] (2.5,0) -- (2.5,1.6);
        \draw (2.5,-0.05) node[below]{$\frac{1}{2}$};
        \draw[
            very thick,
            red,
            decorate,
            decoration={
                snake,
                amplitude=0.8mm,
                segment length=5mm
            }
        ]
        (0.0,0.5) -- (2.5,0.5);
        \draw (-0.05,1.6) node[left]{$\tau = ib$};
        \draw (2.55,0.8) node[right]{$\alpha$};
        \draw (-0.05,0.8) node[left]{$\alpha$};
        \fill[
            pattern=north east lines,
            pattern color=black
        ]
        (-0.05,1.6) rectangle (0,1.6);
        \foreach \y in {0,0.1,...,1.6}
        {
            \draw (-0.05,\y) -- (0,\y+0.1);
            \draw (2.5,\y+0.1) -- (2.55,\y);
        }
        \draw (1.25,0) node {$//$};
        \draw (1.25,1.6) node {$//$};
    \end{tikzpicture}
    \caption{The $\ell\to L$ limit of the replicated surface. The branch cut reaches the two boundaries of the annulus, cyclically joining the $n$ replica sheets. The resulting surface is equivalent to an annulus with height multiplied by $n$.}
    \label{fig:limit_ell=L}
\end{figure}

In the limit $\ell \to L$, the interval $A$ covers the entire system. At finite temperature, this limit is non-trivial: the branch cut extends between the two boundaries of the annulus, and the replica sheets are joined along the entire spatial direction. In contrast to the $\ell \to 0$ limit, the resulting replicated surface becomes a single annulus whose height is multiplied by $n$, rather than  $n$ disconnected copies, as illustrated in Fig.~\ref{fig:limit_ell=L}. 

The limit $\ell \to L$ corresponds to
\begin{equation}
  x=\frac{\ell}{2L}\longrightarrow \frac{1}{2} \,,
\end{equation}
and the twist field $\sigma_n$ approaches the right boundary. The behavior of the correlation function is encoded in the bulk to boundary OPE
\begin{equation}
  \sigma_n(x) \sim   \frac{g_{\alpha}^{1-n} }{ \left(1- (x+\xb) \right)^{2h_\sigma}}\ \psi_n(1/2) \,,
\end{equation}
Therefore the following asymptotic of the ratio of partition functions must hold : 
\begin{equation}
 \langle\sigma_n(x)  \psi^{\dag}_n(0) \rangle_{\mathbb{A}}^{(\alpha)}  \sim  \frac{g_{\alpha}^{1-n} }{ \left(1- (x+\xb) \right)^{2h_\sigma}} \langle \psi_n(1/2) \psi^{\dag}_n(0) \rangle_{\mathbb{A}}^{(\alpha)}
\end{equation}
The two-point function of the boundary operators has a simple interpretation in the replicated geometry discussed above and illustrated in Fig.~\ref{fig:limit_ell=L}. When the branch cut reaches the boundary, the $n$ replicas are cyclically joined to form a single annulus of height $nb$. Hence
\begin{equation}
\label{eq:topological_field_normalisation}
\langle \psi_n(1/2)\psi^{\dag}_n(0)\rangle_{\mathbb A}^{(\alpha)}
=
\frac{\Zp^{(\alpha)}[\mathbb A(nb)]}
{\left(\Zp^{(\alpha)}[\mathbb A(b)]\right)^n},
\end{equation}
where $\mathbb A(b)$ denotes the annulus of width $1/2$ and height $b$,
and $\Zp^{(\alpha)}$ is the corresponding partition function with
boundary condition $\alpha$. Equivalently, after normalizing the density matrix,
\begin{equation}
\frac{\Zp^{(\alpha)}[\mathbb A(nb)]}
{\left(\Zp^{(\alpha)}[\mathbb A(b)]\right)^n}
=
\operatorname{Tr}\rho^n,
\end{equation}
where $\rho$ is the density matrix of the full system, in either the
canonical or grand-canonical ensemble.  Hence we recover the thermal R\'enyi entropy $S^{(n)}_{\rm th}=\frac1{1-n}\log\Tr\rho^n$ of the full system, in the spirit of the thermal-entanglement relation of \cite{Chen:2014ehg}.

It is sufficient to consider Dirichlet boundary conditions, since the Neumann result follows by $T$-duality. For Dirichlet boundary conditions, the ratio takes the form
\begin{equation} \label{eq_ratio_full_system}
  \frac{\Zp^{(D)}[\mathbb A (nb) ] }{\left(\Zp^{(D)}[\mathbb A (b)] \right)^n}
  = \begin{cases}
    \displaystyle \frac{\eta(\tau)^n}{\eta(n\tau)} ,
    & \textrm{in the canonical ensemble},
    \\[3mm]
    \displaystyle
    \frac{\eta(\tau)^n}{\eta(n\tau)}
    \frac{\theta_3\bmat{0}{\frac{n}{2\pi i} \frac{\mu}{T}}\left( n R^2 \tau \right) }
         {\left(\theta_3 \bmat{0}{\frac{1}{2\pi i}\frac{\mu}{T}}
           \left( R^2 \tau \right) \right)^n } ,
         &  \textrm{in the grand-canonical ensemble}.
  \end{cases}
\end{equation}
where $\tau  = i b$.
\bigskip

We now check that the general formulas \eqref{eq:result_GC} and \eqref{eq:result_C} reproduce the above expected behavior in the limit $x \to 1/2$. The asymptotic behavior of the periods, derived in \cite{ChenWu2015} and reproduced in Appendix~\ref{app:x_1/2_asymptotic}, is
\begin{alignat}{1}
  A_k  & \sim \frac{\pi}{\sin \frac{\pi k}{n}} \, \frac{\vartheta_1(k/n)}{ \vartheta_1'(0)} =   \frac{\vartheta_1(k/n)}{2\eta^3(\tau) \sin \frac{\pi k}{n}} \\
 B_k  &\sim -2i \sin \left(\frac{\pi k}{n}\right)  \,  \frac{ \vartheta_1(k/n) }{\vartheta'_1(0)} \log \left[1 - (x+\xb) \right]
\end{alignat}

\subsubsection{Canonical ensemble}

For the canonical ensemble, 
\begin{equation}
           \frac{\Zp^{(D)}[\mathbb A_n(x)] }{\left(\Zp^{(D)}[\mathbb A] \right)^n }   = \frac{R^{\frac{n-1}{2}}}{\left(\prod_{k=1}^{n-1} A_k(x) \right)^{\frac{1}{2}}} \left( \frac{\vartheta_1^\prime(0)}{\vartheta_1( x + \Bar{x})} \right)^{\frac{1}{12} \left( n - \frac{1}{n}\right)
}
\end{equation}
In the limit $x \to 1/2$, the term 
\begin{equation}
  \left( \frac{\vartheta_1^\prime(0)}{\vartheta_1( x + \Bar{x})} \right)^{\frac{1}{12} \left( n - \frac{1}{n}\right)} \sim \frac{1}{ \left(1- (x+\xb) \right)^{2h_\sigma}} 
\end{equation}
captures the expected divergence, and the only non-trivial quantity to evaluate is the product of the periods $A_k$.
Plugging in the behavior of $A_k$  when $x \to 1/2$, we obtain
\begin{equation*}
  \prod_{k=1}^{n-1} A_k \sim \frac{1}{n \eta(\tau)^{3(n-1)}} \prod_{k=1}^{n-1} \vartheta_1\left(  \frac{k}{n}  \right) 
\end{equation*}
since $\prod_{k=1}^{n-1} 2  \sin \frac{\pi k }{n}  = n $.  
The Jacobi theta function satisfies the product identity (see appendix \ref{app:elliptic}) : 
\begin{equation*}
  \prod_{k=1}^{n-1} \vartheta_1\left(  \frac{k}{n}  \right)
  =  n  \eta(\tau)^{n-3} \eta(n\tau)^2 
\end{equation*}
from which we get 
\begin{equation*}
  \prod_{k=1}^{n-1}  A_k^{-1/2} \sim  \frac{\eta( \tau)^n}{\eta(n\tau)}
\end{equation*}
and therefore we have the correct behavior
\begin{equation}
  \boxed{    \frac{\Zp^{(D)}[\mathbb A_n(x)] }{\left(\Zp^{(D)}[\mathbb A] \right)^n }   \sim \frac{g_{D}^{1-n} }{ \left(1- (x+\xb) \right)^{2h_\sigma}}   \frac{\eta( \tau)^n}{\eta(n\tau)}, \qquad \left( \textrm{Re}(x) \to \frac{1}{2} \right).}
\end{equation}
This precisely reproduces the expected bulk-to-boundary OPE: the divergent factor is the universal OPE singularity, while the finite factor is the partition-function ratio \eqref{eq_ratio_full_system}.
 
\subsubsection{Grand-canonical ensemble}

In that case 
\begin{equation}
  \frac{\Zp^{(D)}[\mathbb A_n(x)] }{\left(\Zp^{(D)}[\mathbb A] \right)^n }  = \frac{R^{\frac{n-1}{2}}}{\left(\prod_{k=1}^{n-1} A_k(x) \right)^{\frac{1}{2}}} \frac{\Theta   \begin{bmatrix}
      0 \\
      \frac{1}{2\pi i} \frac{\mu}{T}\mathbf{1} 
    \end{bmatrix} \left( R^2 \Omega (x,\tau) \right)}{\left(\theta_3   \begin{bmatrix}
      0 \\
      \frac{1}{2\pi i} \frac{\mu}{T}
    \end{bmatrix} \left( R^2 \tau \right) \right)^n} \left( \frac{\vartheta_1^\prime(0)}{\vartheta_1( x + \Bar{x})} \right)^{\frac{1}{12} \left( n - \frac{1}{n}\right)} 
\end{equation}
and we have to control the asymptotic behavior of the Siegel theta function. 
For the non-zero Fourier modes, $k=1,\ldots,n-1$, the corresponding eigenvalues of the period matrix behave as
\begin{equation*}
  \lambda_k = \frac{B_k}{A_k} \sim - i \frac{2 \sin^{2} \frac{\pi k}{n}}{\pi} \log(1 - (x+ \bar{x}))
\end{equation*}
These eigenvalues diverge as $x+\bar{x}\to1$, while the zero Fourier mode remains finite:
\begin{equation}
  \lambda_0 = \tau.
\end{equation}
The corresponding eigenvector is the constant vector
\begin{equation}
  \mathbf{1}=(1,\ldots,1).
\end{equation}
The period matrix therefore has the asymptotic form
\begin{equation*}
\Omega_{ab} \sim  \frac{\tau}{n}   - i   \Delta_{ab}  \frac{\log (1- (x+\bar{x}))}{\pi} + C_{ab} \,,
\end{equation*} 
where $C_{ab}$ is a symmetric matrix with the zero-mode in its kernel, while $\Delta$ is 
\begin{equation*}
  \Delta_{ab}=   \delta_{ab}  - \frac{1}{2} ( \delta_{a,b +  1}+  \delta_{a,b -  1})
\end{equation*}
The matrix $\Delta$ is positive semidefinite, with eigenvalues
\begin{equation}
  2\sin^2\left(\frac{\pi k}{n}\right),
  \qquad k=0,\ldots,n-1,
\end{equation}
and a unique zero mode corresponding to the constant vector
\begin{equation}
  \mathbf 1=(1,\ldots,1).
\end{equation}
Hence, for $\mathbf m\in\mathbb Z^n$,
\begin{equation}
  \mathbf m^t \Delta \, \mathbf m\geq0,
\end{equation}
with equality if and only if $\mathbf m$ is constant. The Siegel theta function then takes the asymptotic form
\begin{equation}
  \Theta \begin{bmatrix}
    0 \\
    \frac{1}{2\pi i} \frac{\mu}{T} \mathbf{1} 
  \end{bmatrix} (R^2\Omega)
  \sim
  \sum_{\mathbf{m}\in\mathbb{Z}^n}
  e^{i\pi R^2\tau(\sum_a m_a)^2/n}
  \left(1-(x+\bar{x})\right)^{R^2\mathbf{m}^{t}\Delta\mathbf{m}}
  e^{i\pi R^2\mathbf{m}^{t}C\mathbf{m}}  e^{\frac{\mu}{T} \mathbf{m}^{t} \cdot \mathbf 1}.
\end{equation}
As $x+\bar{x}\to1$, all terms with
$\mathbf{m}^{T}\Delta\mathbf{m}>0$ are suppressed. The leading contribution therefore comes entirely from the zero mode,
\[
\mathbf{m}=(p,\ldots,p),
\qquad p\in\mathbb{Z}.
\]
For these vectors, the quadratic form involving $C$ vanishes, thus
\begin{equation}
  \Theta  \begin{bmatrix}
    0 \\
    \frac{1}{2\pi i} \frac{\mu}{T}\mathbf{1} 
  \end{bmatrix} (R^2\Omega)
  \sim
  \sum_{p\in\mathbb{Z}}
  e^{i\pi R^2\tau n p^2}  e^{n \frac{ \mu}{T} p}
  =
  \theta_3 \begin{bmatrix}
    0 \\
    \frac{n}{2\pi i} \frac{\mu}{T}
  \end{bmatrix}(nR^2\tau).
\end{equation}
and the expected behavior \eqref{eq_ratio_full_system} is indeed reproduced : 
\begin{equation}
  \boxed{     \frac{\Zp^{(D)}[\mathbb A_n(x)] }{\left(\Zp^{(D)}[\mathbb A] \right)^n }   \sim \frac{g_{D}^{1-n} }{ \left(1- (x+\xb) \right)^{2h_\sigma}}   \frac{\eta(\tau)^n}{\eta(n\tau)}  \frac{\theta_3   \begin{bmatrix}
        0 \\
        \frac{n }{2\pi i} \frac{\mu}{T}
      \end{bmatrix} \left( n R^2 \tau \right) }{\left(\theta_3   \begin{bmatrix}
        0 \\
        \frac{1}{2\pi i} \frac{\mu}{T}
      \end{bmatrix} \left( R^2 \tau \right) \right)^n }, \qquad \left( \textrm{Re}(x) \to \frac{1}{2} \right).}
\end{equation}

\section{Numerical study}\label{sc:Numerical}

For the XXZ spin chain, viewed through its mapping to the six-vertex model and the corresponding height representation, the magnetization is encoded in the height difference across the system. In the continuum limit, the magnetization therefore corresponds to the topological charge, normalised as 
\[
\Tilde{Q}=\frac{1}{2\pi R}\int \partial_x\phi\,dx,
\]
rather than to the Noether charge associated with the shift symmetry of the bosonic field. Open boundary conditions for the spin chain map to Dirichlet boundary conditions for the height field, under which the topological charge is conserved.

\paragraph{The six-vertex model.}
We consider the six-vertex model with configurations
\begin{equation}
  \begin{array}{cccccc}
    \includegraphics[angle=0,origin=c]{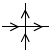}
    & \includegraphics[angle=180,origin=c]{6Va.pdf}
    & \includegraphics[angle=270,origin=c]{6Va.pdf}
    & \includegraphics[angle=90,origin=c]{6Va.pdf}
    & \includegraphics{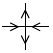}
    & \includegraphics[angle=90,origin=c]{6Vc.pdf} \\
    a & a & b & b & c & c
  \end{array}
\end{equation}
We parameterise the Boltzmann weights by $\gamma$ and $u$, with $0<u<\gamma<\pi$:
\begin{equation}
  a = \sin(\gamma-u) \,,
  \qquad b = \sin u \,,
  \qquad c = \sin \gamma \,.
\end{equation}
The arrows of the 6V model scale to the level lines of a compact scalar field, with radius
\begin{equation}
  R = \sqrt{2(\pi-\gamma)/\pi} \,.
\end{equation}
Each vertex is embedded in a rhombus with opening angle $\theta=\pi u/\gamma$.
The anisotropic limit $u\to 0$ corresponds to the XXZ spin chain. The quantum Hamiltonian with open boundary conditions reads
\begin{equation} \label{eq:H_XXZ}
  H_{XXZ} = \sum_{j=1}^{N-1} \left(
    s_j^x s_{j+1}^x + s_j^y s_{j+1}^y + \Delta s_j^z s_{j+1}^z
    \right) \,,
\end{equation}
where $s_j^{x,y,z}$ stands for the Pauli matrix acting on site $j$, and $\Delta=\cos\gamma$.
For periodic boundary conditions, the sum in \eqref{eq:H_XXZ} runs on $j=1\dots N$, with the convention $s_{N+1}^{x,y,z}=s_1^{x,y,z}$.

\subsection{Periodic boundary conditions}

\begin{figure} 
  \centering
  \includegraphics[scale=0.6]{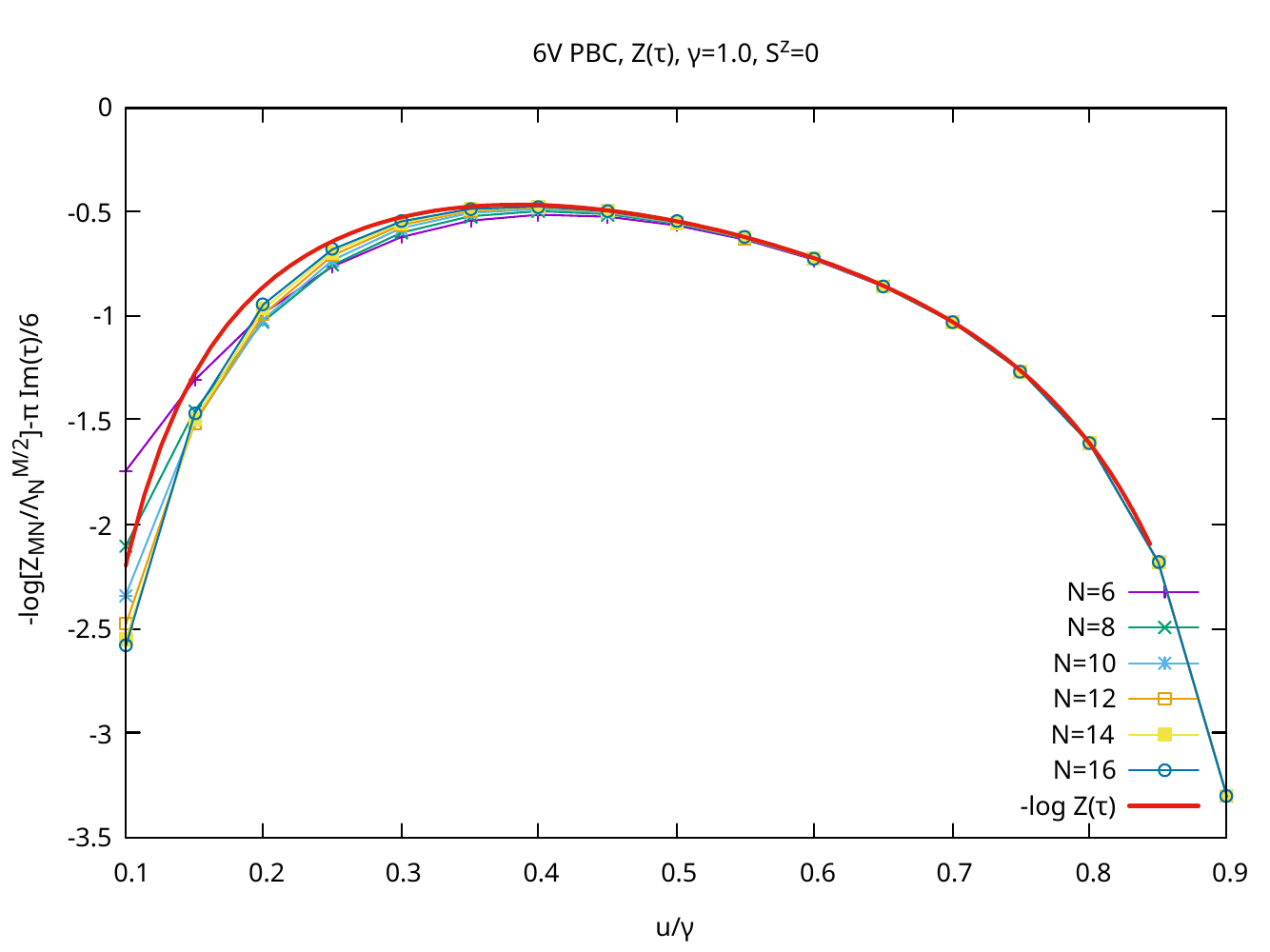}
  \caption{Rescaled thermal partition function with periodic boundary conditions, in the magnetisation sector $S^z=0$.}
  \label{fig:Z0.PBC}
\end{figure}

\paragraph{Thermal partition function.}
Let $T_N(u)$ be the two-row transfer matrix on $N$ spins in the diagonal direction, with periodic boundary conditions. For instance, for $N=8$ we have
\begin{equation}
  T_N(u)  = \quad \mathfig{\includegraphics[scale=0.4]{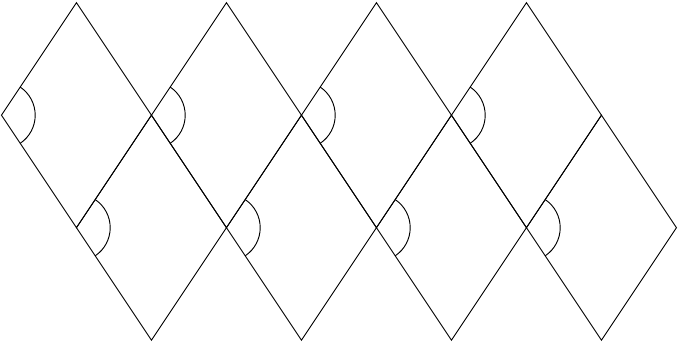}} 
\end{equation}
The aspect ratio of $T_N$ is $\frac{N}{2}\, \mathrm{cotan} \frac{\pi u}{2\gamma}$.
Hence, for large $N$, the Perron-Frobenius eigenvalue of $T_N(u)$ satisfies
\begin{equation}
  -\log \Lambda_N(u) = N f_{\rm bulk}(u) - \frac{\pi c}{3N} \tan \frac{\pi u}{2\gamma} + o(1/N) \,,
\end{equation}
where $f_{\rm bulk}(u)$ is the free energy density per vertex, and $c=1$ is the central charge.
Consider the torus partition function restricted to the sector with total magnetisation $S^z=0$:
\begin{equation}
  Z_{M\!N}(u) = {\Tr}_{S^z=0} \left[T_N(u)^{M/2} \right] \,.
\end{equation}
It scales as
\begin{equation} \label{eq:tau(M,N)}
  -\log Z_{M\!N}(u) \simeq \frac{M N}{2} f_{\rm bulk}(u) -\log Z(\tau) \,,
  \qquad \tau = \frac{iM}{N} \tan \frac{\pi u}{2\gamma} \,,
\end{equation}
where $Z(\tau)$ is the partition function of the scalar field on the torus of parameter $\tau$, which reads
\begin{equation}
  Z(\tau) = \frac{\theta_3(2\tau/R^2)}{|\eta(\tau)|^2} \,.
\end{equation}
Comparing with $\tau=i/(LT)$ for a periodic system of length $L=Na$, the factor $\tan\frac{\pi u}{2\gamma}$ converts the number $M$ of rows into a Euclidean time extent $1/T = M a\tan\frac{\pi u}{2\gamma}$, and thus plays the role of the velocity $v$.
Thus, if we let $M,N \to \infty$ with fixed $N/M$ and $u$, we expect
\begin{equation}
  -\log \frac{Z_{M\!N}(u)}{\Lambda_N(u)^{M/2}}  \to -\log Z(\tau)+ \frac{\pi \Im\,\tau}{6} \,.
\end{equation}
Fig.~\ref{fig:Z0.PBC} shows the ratio $Z_{M\!N}(u)/\Lambda_N(u)^{M/2}$ as a function of $u$. In practical numerical calculations, we have taken $M=N$.

\paragraph{Moments of $\rho_A$ at zero temperature.}
The chain is partitioned in two intervals
$$A=[1,N_A] \qquad \text{and} \qquad  B=[N_A+1,N] \,.$$
The physical size of the full system is $L=aN$, whereas that of the interval $A$ reads $\ell=aN_A$.
The twist operator for the 6V model decomposes as
\begin{equation} \label{eq:lattice.twist}
  \mathcal{S}(p,q) = C a^{2h_\sigma} \, \sigma(z,\zb) + (-1)^{p+q} \, C' \, a^{2h_{\sigma_\eps}}\sigma_\eps(z,\zb) + \dots
\end{equation}
where $a$ is the lattice step, $p,q$ are integer lattice coordinates, and $z=2a(p \cos\frac{\theta}{2}+iq \sin \frac{\theta}{2}), \zb=2a(p \cos\frac{\theta}{2}-iq \sin \frac{\theta}{2})$ are the corresponding complex coordinates. The constants $C$ and $C'$ are non-universal. The~$\dots$ represent subleading primary or descendant operators in the CFT. The energy operator $\eps$ has conformal dimension $h_\eps = h_{10}=1/(2R^2)$, and the composite twist operator $\sigma_\eps$ has dimension $h_{\sigma_\eps}=h_\sigma+h_\eps/n$.

\begin{figure}
  \centering
  \includegraphics[scale=0.35]{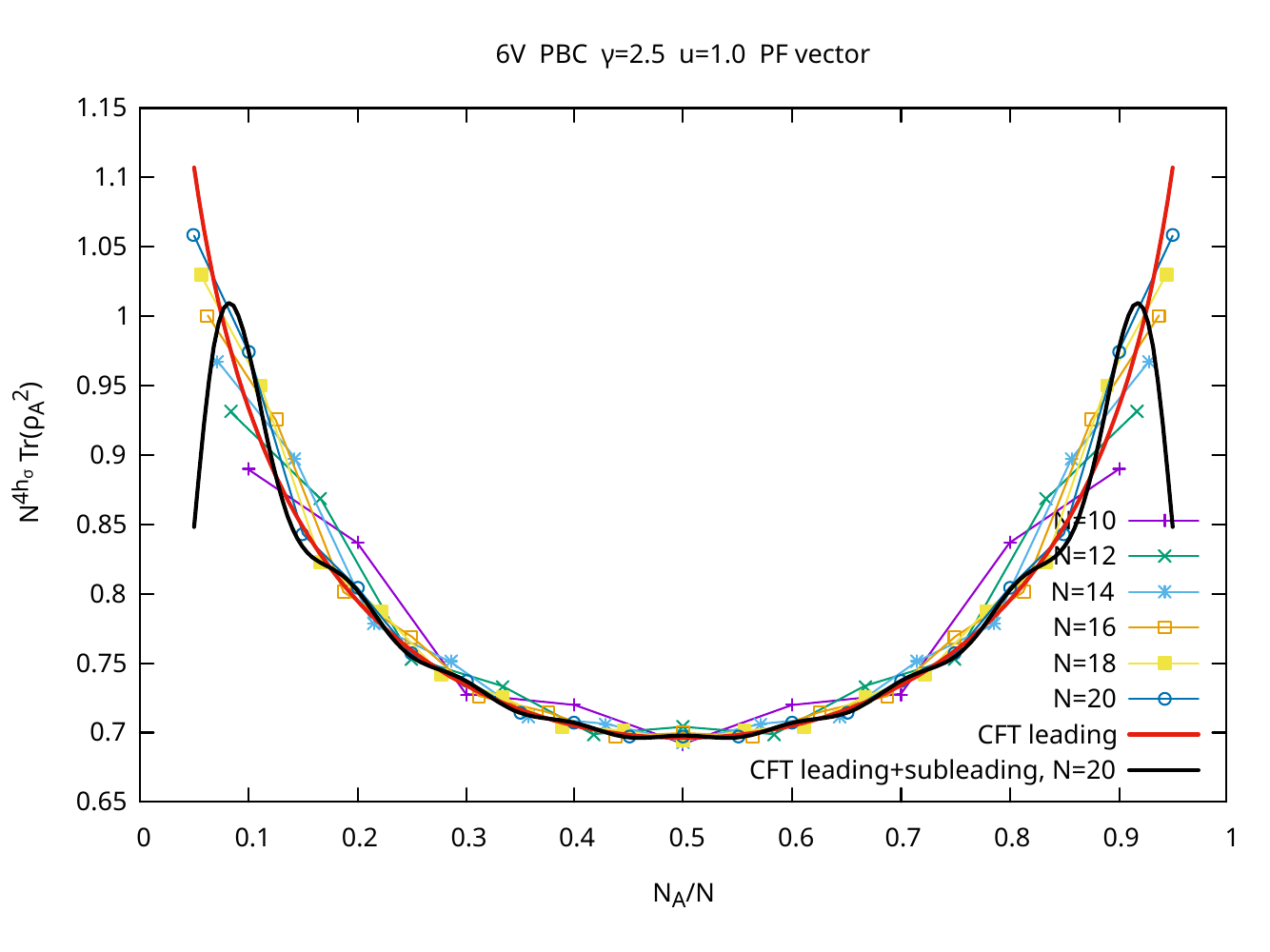}
  \includegraphics[scale=0.35]{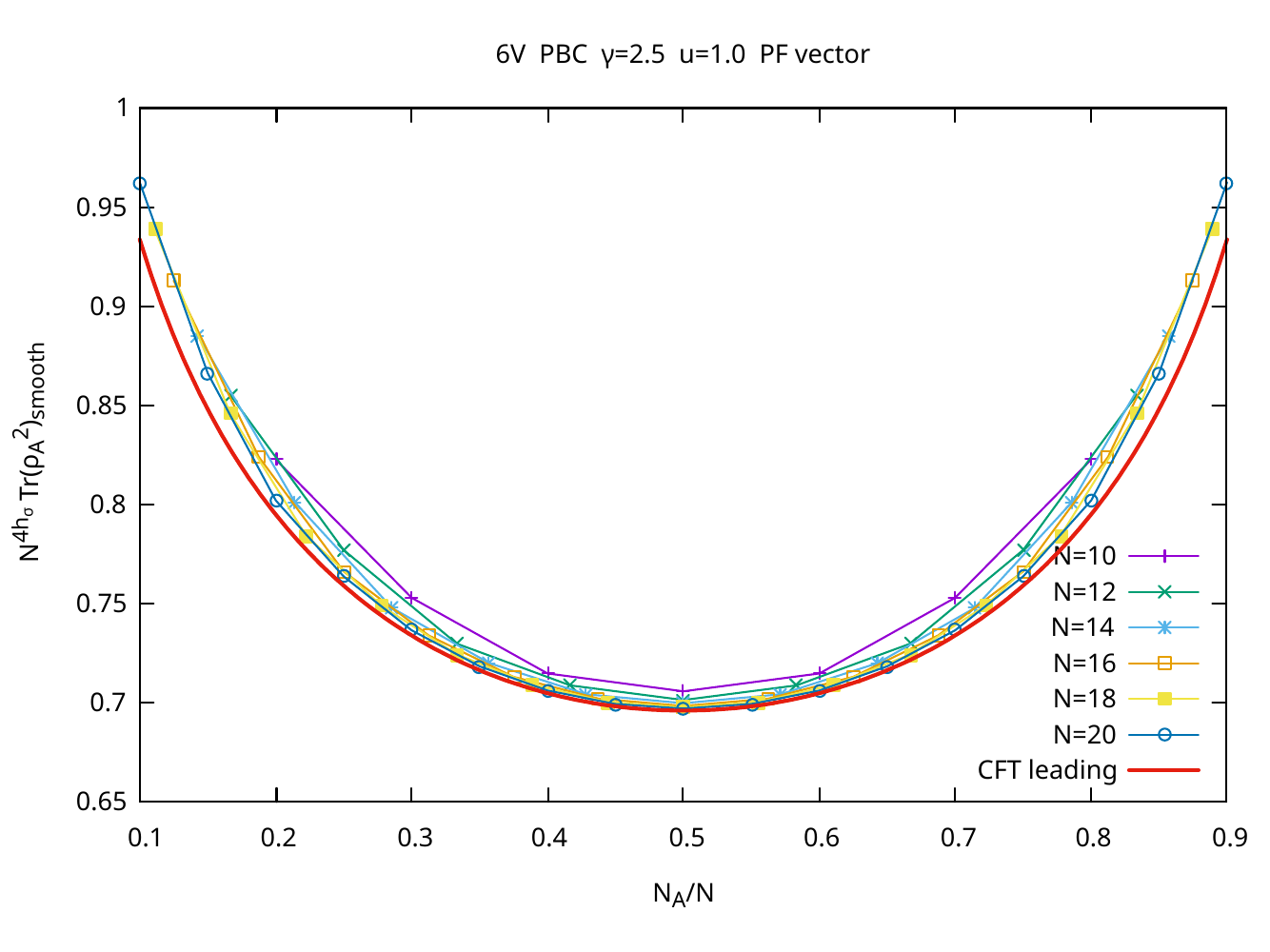}
  \caption{(a) The second moment $\Tr\rho_A^2$ in the ground state with periodic boundary conditions, at $\gamma=2.5$. The fit with \eqref{eq:fss.cyl} at system size $N=20$ sites yields the constants $C=0.722954$ and $C'= 0.347896$. (b) The non-oscillating component of $\Tr\rho_A^2$, obtained by applying the smoothing~\eqref{eq:smooth}.}
  \label{fig:s-pbc-pf}
\end{figure}

\begin{figure}
  \centering
  \includegraphics[scale=0.35]{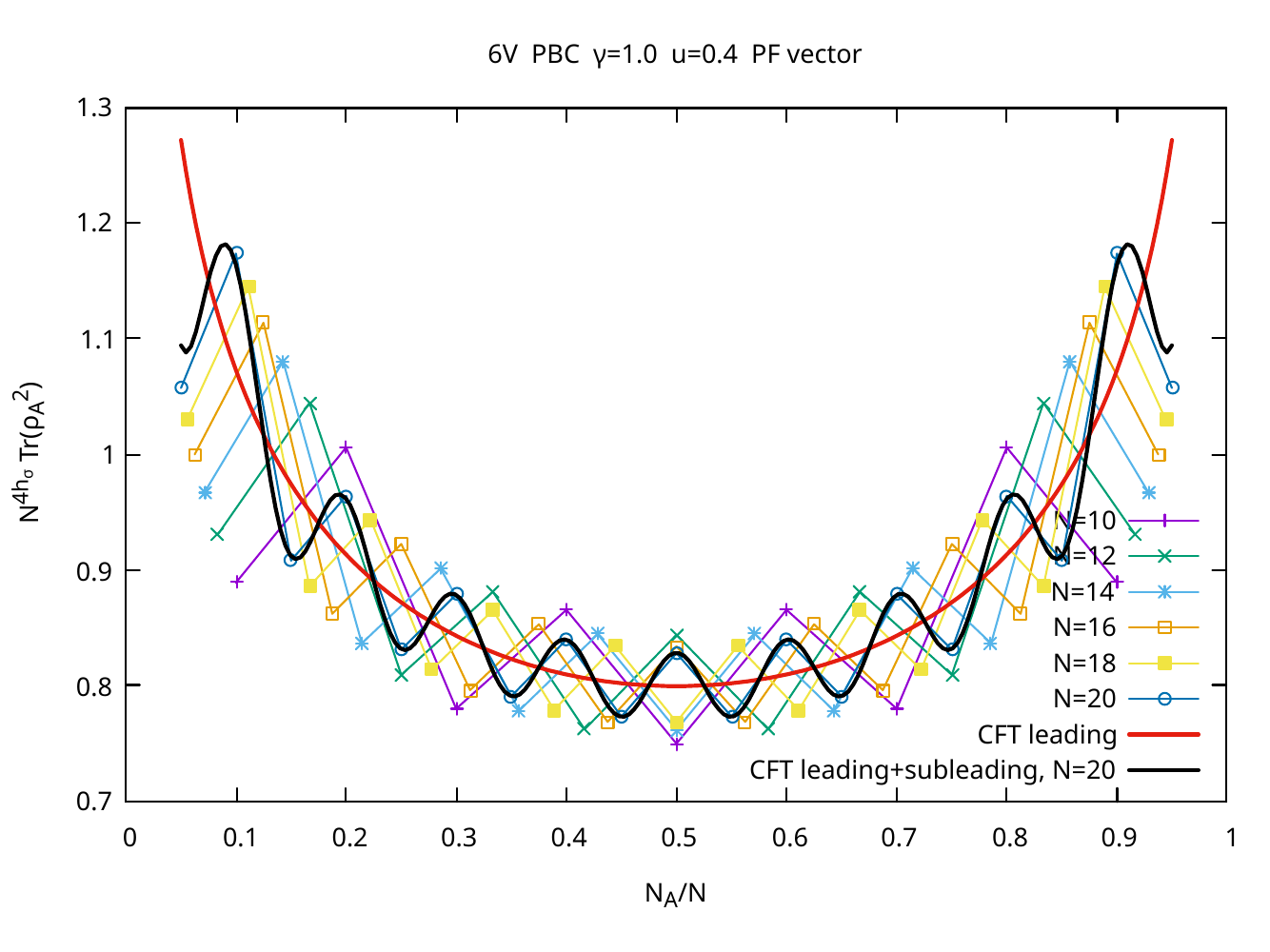}
  \includegraphics[scale=0.35]{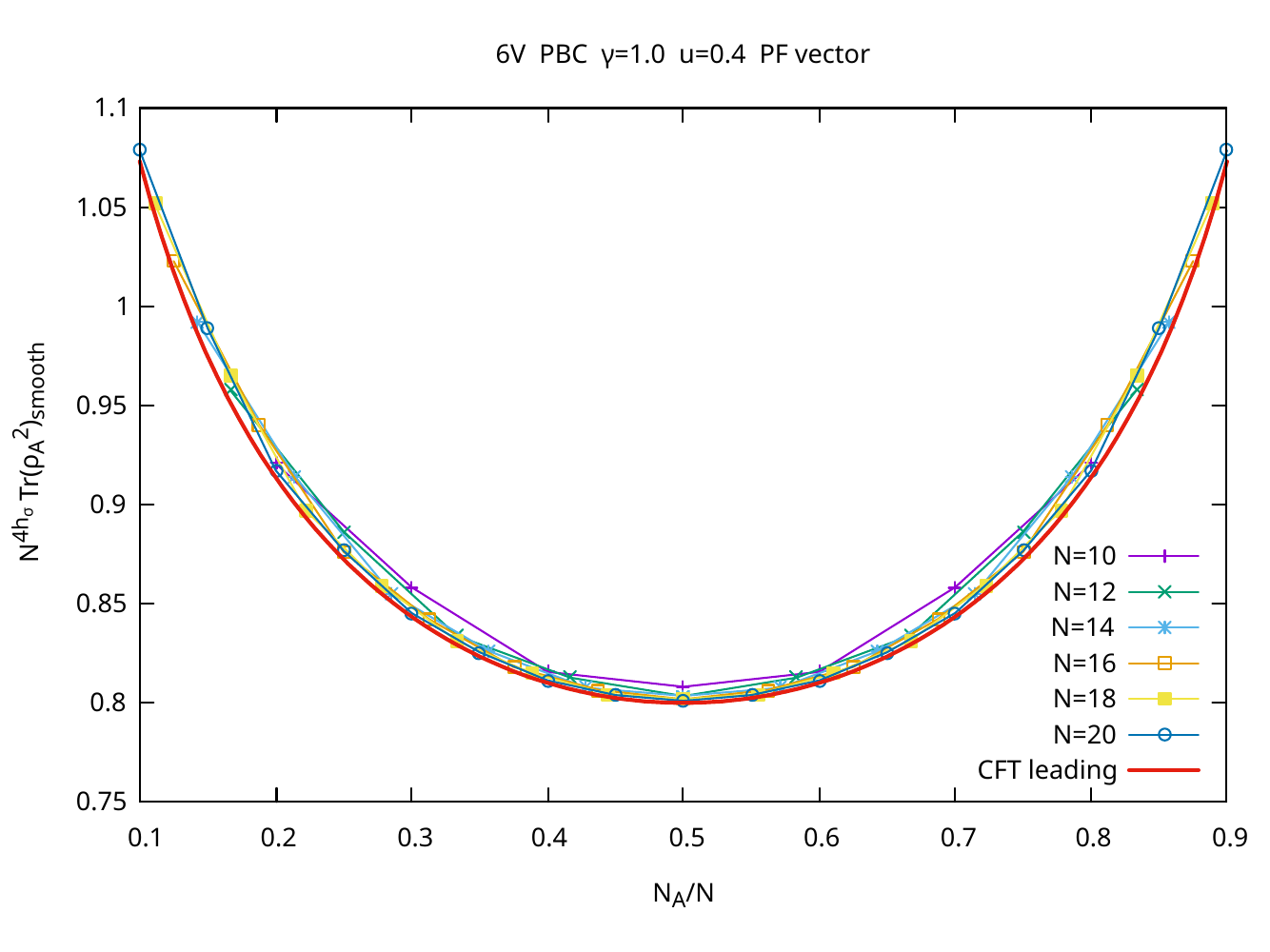}
  \caption{(a) The second moment $\Tr\rho_A^2$ in the ground state with periodic boundary conditions, at $\gamma=1.0$. The fit with \eqref{eq:fss.cyl} at system size $N=20$ sites yields the constants $C=0.775038$ and $C'=0.289159$. (b) The non-oscillating component of $\Tr\rho_A^2$, obtained by applying the smoothing~\eqref{eq:smooth}.}
  \label{fig:s-pbc-pf2}
\end{figure}

Consider the limit $M \to \infty$. The 6V model then lives on the infinite cylinder, and the density matrix becomes $\rho=\ket{\psi_N}\bra{\psi_N}$, where $\ket{\psi_N}$ is the Perron-Frobenius vector of $T_N(u)$. 
In the CFT, the two-point function of the twist operator $\sigma$ on the infinite cylinder of unit circumference is easily computed, since $\sigma$ is a primary operator:
\begin{equation} \label{eq:Z(x).cyl}
  \aver{\sigma^\dag(0,0) \sigma(z,\zb)}_{\rm cyl}
  = \left|\frac{1}{\pi} \sin (\pi z) \right|^{-4h_\sigma} \,.
\end{equation}
After rescaling by a factor $L=Na$, this yields the leading behaviour
\begin{equation}
  \Tr \rho_A^n
  \sim C^2 \left[\frac{N}{\pi} \sin \frac{\pi N_A}{N} \right]^{-4h_\sigma} \,.
\end{equation}
The subleading corrections are governed by the operator $\sigma_\eps$ appearing in \eqref{eq:lattice.twist}. The contributions $\aver{\sigma^\dag\sigma_\eps}$ and $\aver{\sigma_\eps^\dag\sigma}$ vanish, because $\sigma$ and $\sigma_\eps$ are primary operators with different dimensions. The contribution $\aver{\sigma_\eps^\dag\sigma_\eps}$ has the same form as \eqref{eq:Z(x).cyl}, with $h_\sigma$ replaced by $h_{\sigma_\eps}$.
We thus obtain
\begin{equation} \label{eq:fss.cyl}
  \Tr \rho_A^n
  = C^2 \left[\frac{N}{\pi} \sin \frac{\pi N_A}{N} \right]^{-4h_\sigma}
  + (-1)^{N_A} (C')^2 \left[\frac{N}{\pi} \sin \frac{\pi N_A}{N} \right]^{-4h_{\sigma_\eps}}+\dots
\end{equation}
We can fit this expression with the numerical determination of the LHS, to find a numerical estimation of $C$ and $C'$.
The subleading term can be eliminated by a convolution:
\begin{equation} \label{eq:smooth}
  f_{\rm smooth}(N_A) = \frac{1}{4}\big(
  f(N_A-1) + 2f(N_A) + f(N_A+1)
  \big) \,.
\end{equation}
Fig.~\ref{fig:s-pbc-pf}--\ref{fig:s-pbc-pf2} show plots of $\Tr \rho_A^n$ for $n=2$, before and after this smoothing procedure.

\paragraph{Moments of $\rho_A$ at finite temperature.}

\begin{figure}
  \centering
  \includegraphics[scale=0.6]{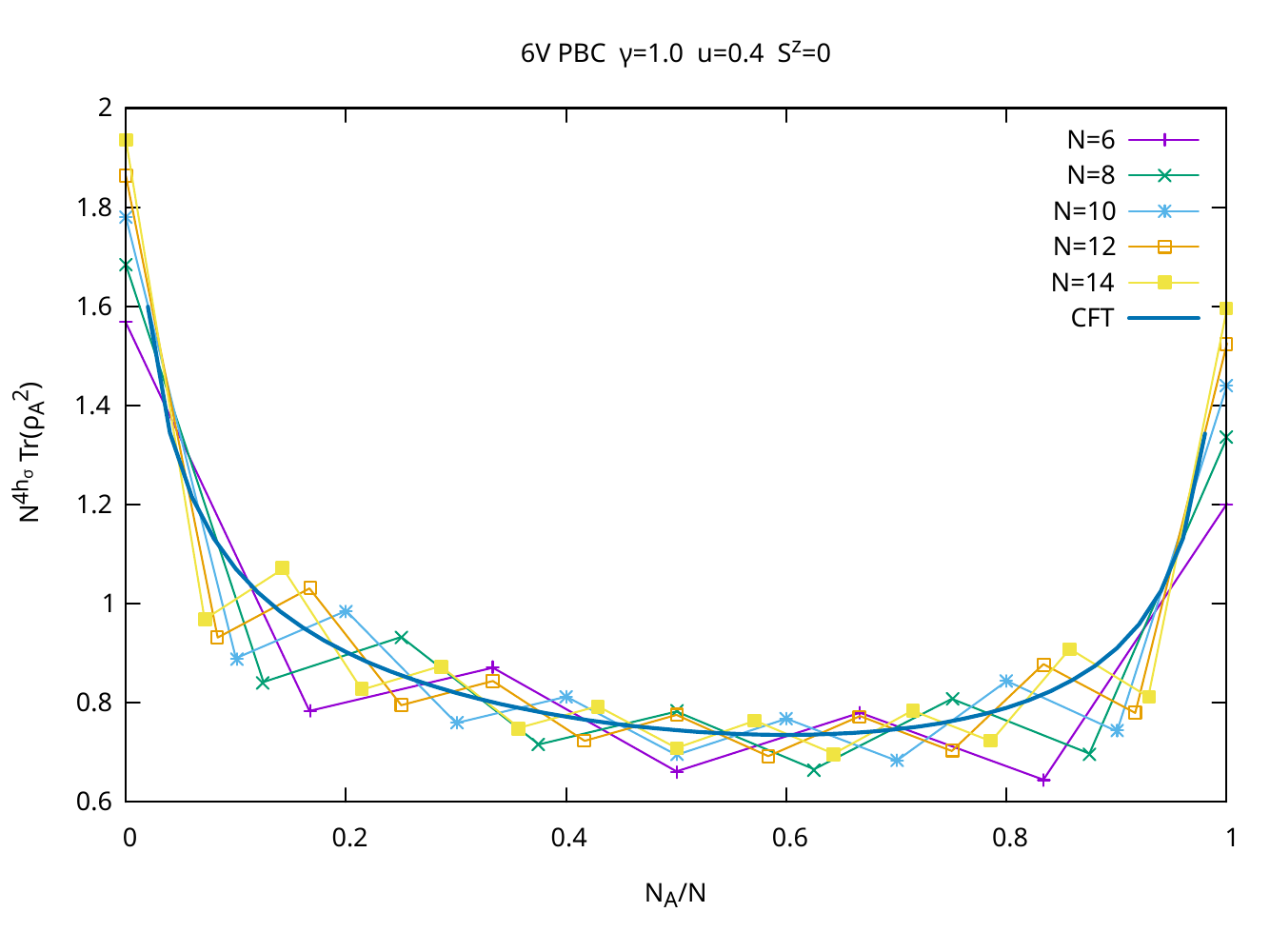}
  \caption{The second moment $\Tr\rho_A^2$ at finite temperature, with periodic boundary conditions, in the magnetisation sector $S^z=0$, at $\gamma=1.0$. The value $C=0.775038$ from Fig.~\ref{fig:s-pbc-pf2} is used to normalise the CFT prediction~\eqref{eq:Tr(rhoA).torus}.
  }
  \label{fig:s-pbc-temp}
\end{figure}

The thermal density matrix is, in the scaling limit
\begin{equation}
  \rho=\frac{T_N(u)^{M/2}}{Z_{M\!N}(u)} \to \frac{\exp(i\tau H)}{Z(\tau)} \,,
\end{equation}
where $H$ is the Hamiltonian of the scalar field on a periodic system of unit size, and $\tau$ is given by \eqref{eq:tau(M,N)}.
For the compact boson on the torus
$$\Tbb=\Cbb/(\Zbb+\tau\Zbb)$$
if $\tau$ is pure imaginary and $x$ is real, one has \cite{Datta2014}
\begin{equation}
  \aver{\sigma^\dag(-x)\sigma(x)}_{\Tbb}
  = \left|\frac{\vtheta_1(2x)}{2\pi\eta^3}\right|^{-4h_\sigma}
  \, \frac{\Theta(2\Omega/R^2)}{\theta_3(2\tau/R^2)^n \, \prod_{k=1}^{n-1} A_k(x)}
\end{equation}
in the canonical ensemble (i.e. in any sector of fixed magnetisation).
After rescaling by a factor $L=Na$, this yields the leading behaviour
\begin{equation} \label{eq:Tr(rhoA).torus}
  \Tr \rho_A^n \sim C^2\,
   \left|\frac{N\, \vtheta_1(2x)}{2\pi\eta^3}\right|^{-4h_\sigma}
   \, \frac{\Theta(2\Omega/R^2)}{\theta_3(2\tau/R^2)^n \, \prod_{k=1}^{n-1} A_k(x)}
   \,, \qquad x=\frac{N_A}{2N} \,.
\end{equation}
Fig.~\ref{fig:s-pbc-temp} shows a plot of $\Tr \rho_A^n$ in the sector $S^z=0$, compared to the CFT prediction~\eqref{eq:Tr(rhoA).torus}.

\begin{figure}
  \centering
  \includegraphics[scale=0.35]{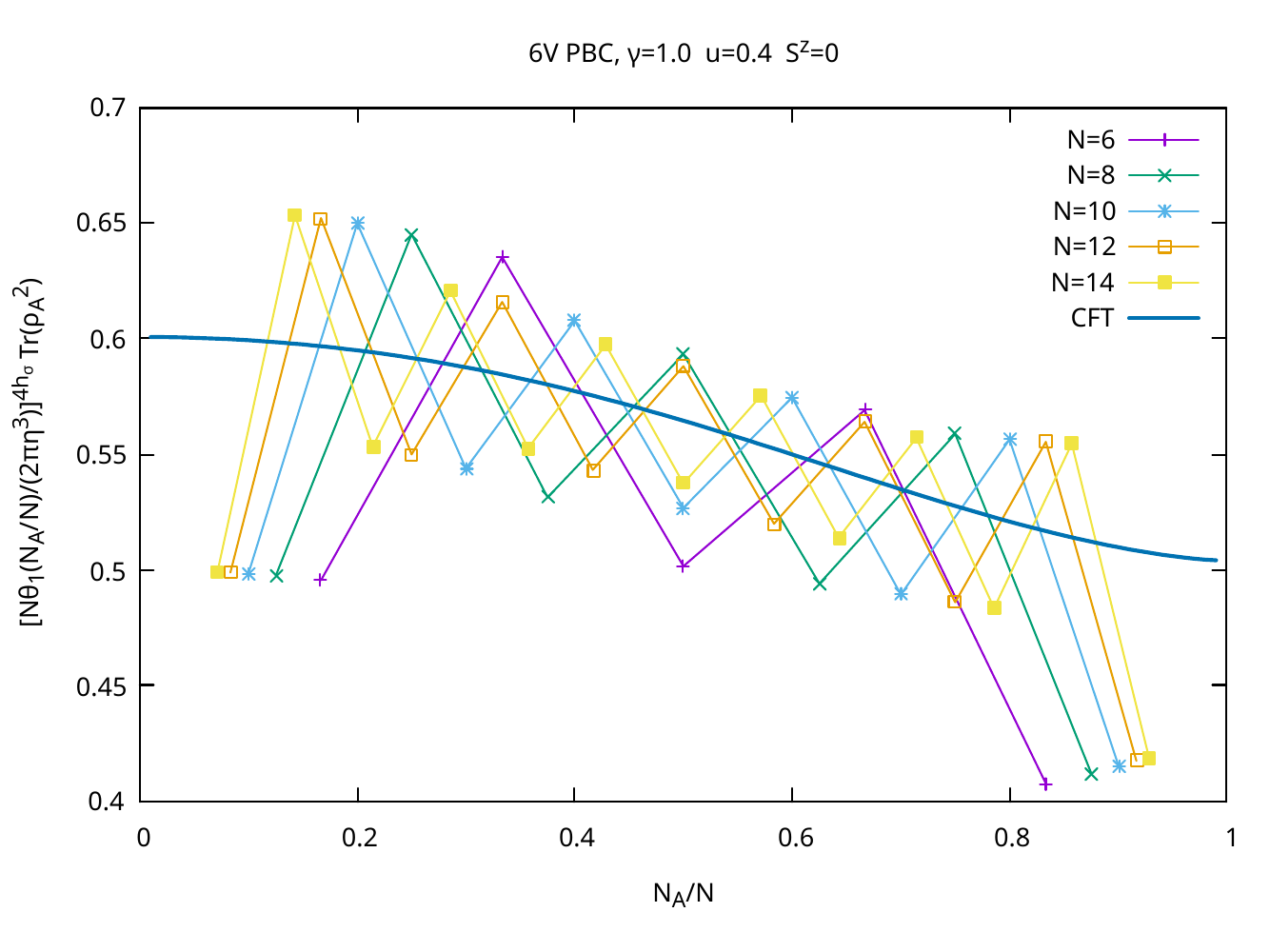}
  \includegraphics[scale=0.35]{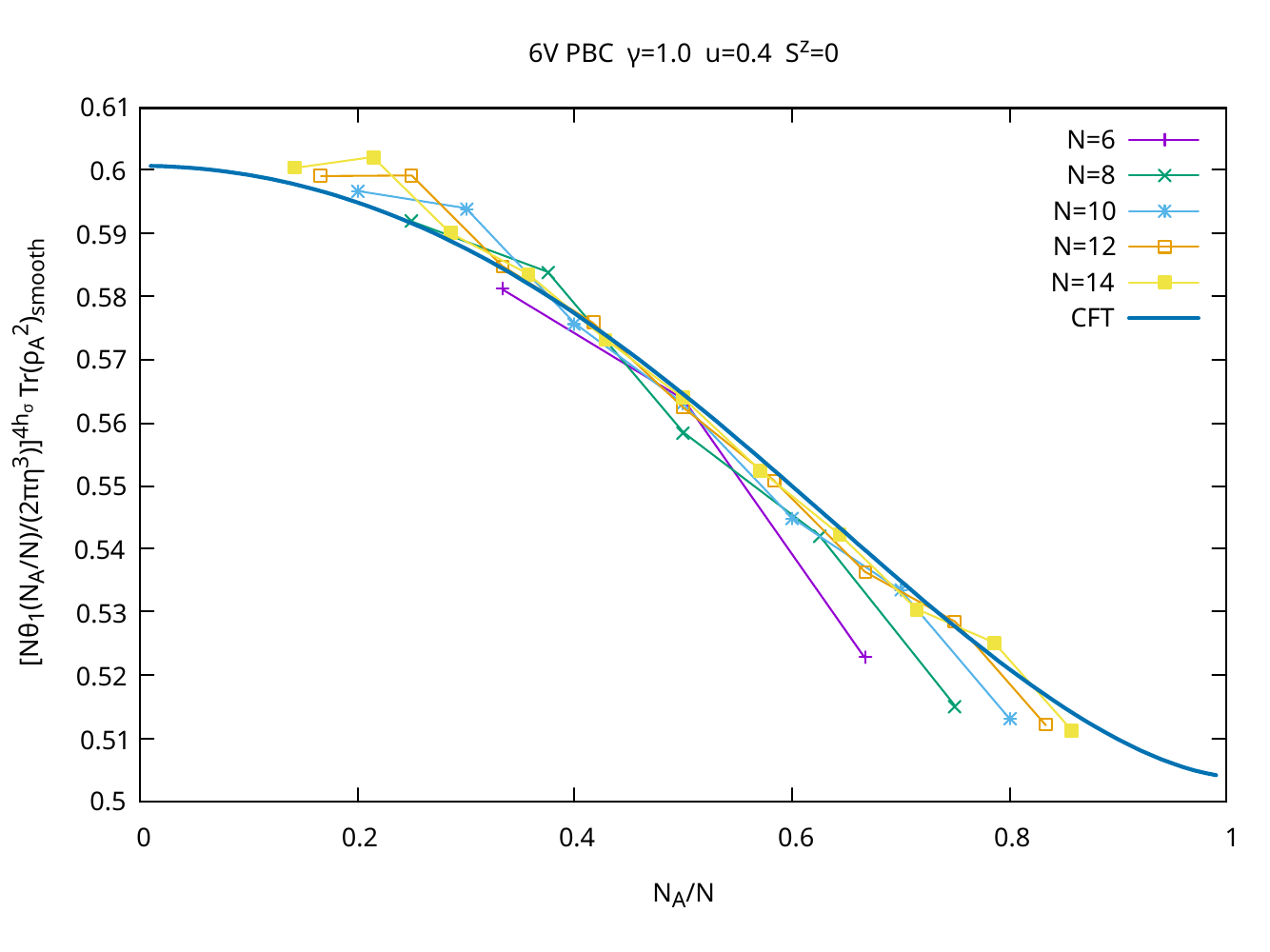}
  \caption{The scaling function for the second moment $\Tr\rho_A^2$ at finite temperature, with periodic boundary conditions, in the magnetisation sector $S^z=0$ at $\gamma=1.0$. The value $C=0.775038$ from Fig.~\ref{fig:s-pbc-pf2} is used to normalise the CFT prediction.
  }
  \label{fig:s-pbc-temp-scal}
\end{figure}

The finite-size corrections are again governed by the operator $\sigma_\eps$ appearing in \eqref{eq:lattice.twist}. A priori, the contributions $\aver{\sigma^\dag\sigma_\eps}$ and $\aver{\sigma_\eps^\dag\sigma}$ could be non-vanishing on the torus. However, in the XXZ realisation, they get a $(-1)$ factor under a translation of one site, and hence they cannot contribute to $\Tr(\rho_A^n)$. We are thus left with the subleading correction associated to $\aver{\sigma^\dag_\eps\sigma_\eps}$. To our knowledge, the complete form of this torus two-point function is unknown. From conformal invariance, one can write it as
\begin{equation} 
  \aver{\sigma_\eps^\dag(-x)\sigma_\eps(x)}_{\Tbb}
  = \left|\frac{\vtheta_1(2x)}{2\pi\eta^3}\right|^{-4h_{\sigma_\eps}}
  \, G_n(\tau,x)
\end{equation}
where $G_n$ is a smooth function of $x\in[0,\tfrac12]$, with limiting values
\begin{equation}
  G_n(\tau,0)=1 \,, \qquad G_n(\tau,\tfrac12) = \frac{\Zp(n\tau)}{\Zp(\tau)^n} \,.
\end{equation}
This gives the leading correction to \eqref{eq:Tr(rhoA).torus}:
\begin{alignat}{1}
  \Tr \rho_A^n &= C^2\,
   \left|\frac{N\, \vtheta_1(2x)}{2\pi\eta^3}\right|^{-4h_\sigma}
   \frac{\Theta(2\Omega/R^2)}{\theta_3(2\tau/R^2)^n \, \prod_{k=1}^{n-1} A_k(x)} \nonumber \\
  &\qquad + (-1)^{N_A}(C')^2\left|\frac{N\, \vtheta_1(2x)}{2\pi\eta^3}\right|^{-4h_{\sigma_\eps}}
   G_n(\tau,x) + \dots  \label{eq:fss.torus}
\end{alignat}
with $x=N_A/(2N)$.
In Fig.~\ref{fig:s-pbc-temp-scal}  we show the rescaled function
$$\left[\frac{N \vtheta_1(N_A/N)}{2\pi \eta^3} \right]^{4h_\sigma} \Tr(\rho_A^n)$$
and compare it with \eqref{eq:Tr(rhoA).torus}.

\subsection{Open boundary conditions}

Suppose that $\tau$ belongs to the positive imaginary axis.
Consider the annulus
$$\Abb = \left([0,\tfrac12] +i\Rbb \right)/(\tau\Zbb)$$
with a twisted left boundary, and an untwisted right boundary,
both with Dirichlet conditions.
We start from a physical system of length $L$, at temperature $T$, and an interval $A=[0,\ell]$, and we rescale by a factor $2L$, which yields the parameters
\begin{equation}
  \tau=\frac{i}{2L\,T} \,, \qquad x = \frac{\ell}{2L} \,.
\end{equation}

\begin{figure}
  \centering
  \includegraphics[scale=0.6]{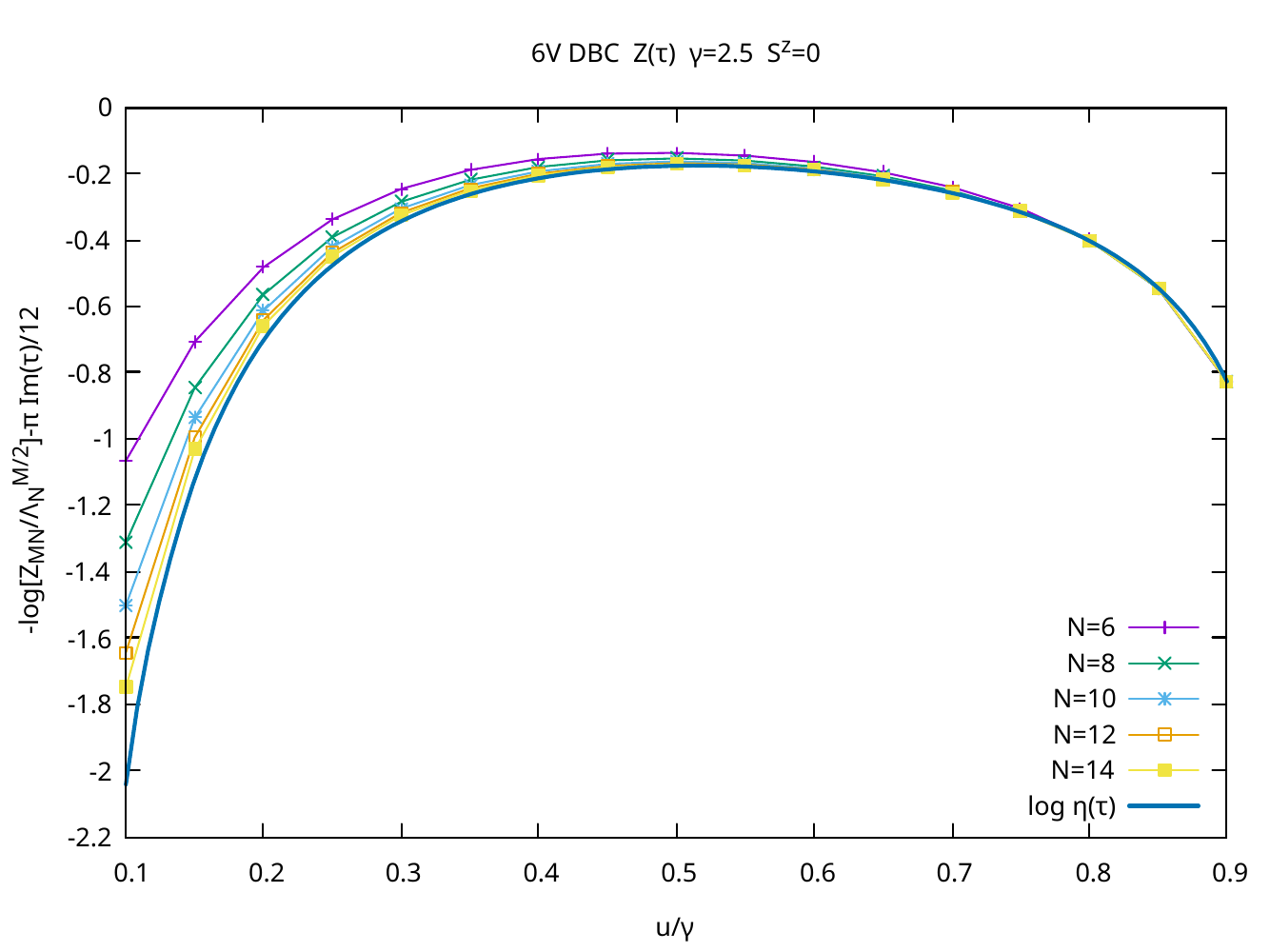}
  \caption{Rescaled thermal partition function, with open boundary conditions, in the magnetisation sector $S^z=0$.}
  \label{fig:Z0.DBC}
\end{figure}

\paragraph{Thermal partition function.}
Let $T_N(u)$ be the two-row transfer matrix on $N$ spins, with Dirichlet BC.
The partition function is $Z_{M\!N}(u)=\Tr \left[ T_N(u)^{M/2}\right]$.
The modular parameter is
\begin{equation}
  \tau = \frac{iM}{2N} \tan\frac{\pi u}{2\gamma} \,.
\end{equation}
We have
\begin{alignat}{1}
  &-\log Z_{M\!N}(u) = \frac{MN}{2}f_{\rm bulk}(u) + \frac{M}{2}f_{\rm bd}(u) - \log Z(\tau) \,, \\
  &-\log \Lambda_N(u) = Nf_{\rm bulk}(u) + f_{\rm bd}(u) - \frac{\pi}{12N} \tan\frac{\pi u}{2\gamma} \,, 
  \end{alignat}
where $Z(\tau)$ is the partition function of the scalar field on the annulus~$\Abb$.
Hence
\begin{equation}
  -\log \frac{Z_{M\!N}(u)}{\Lambda_N(u)^{M/2}} = -\log Z(\tau) + \frac{\pi}{12} \Im\tau \,.
\end{equation}
The partition function restricted to the sector with charge $m=0$ reads $Z(\tau)=1/\eta(\tau)$. Fig.~\ref{fig:Z0.DBC} shows a plot comparing $Z_{M\!N}$ with $Z(\tau)$.

\begin{figure}
  \centering
  \includegraphics[scale=0.35]{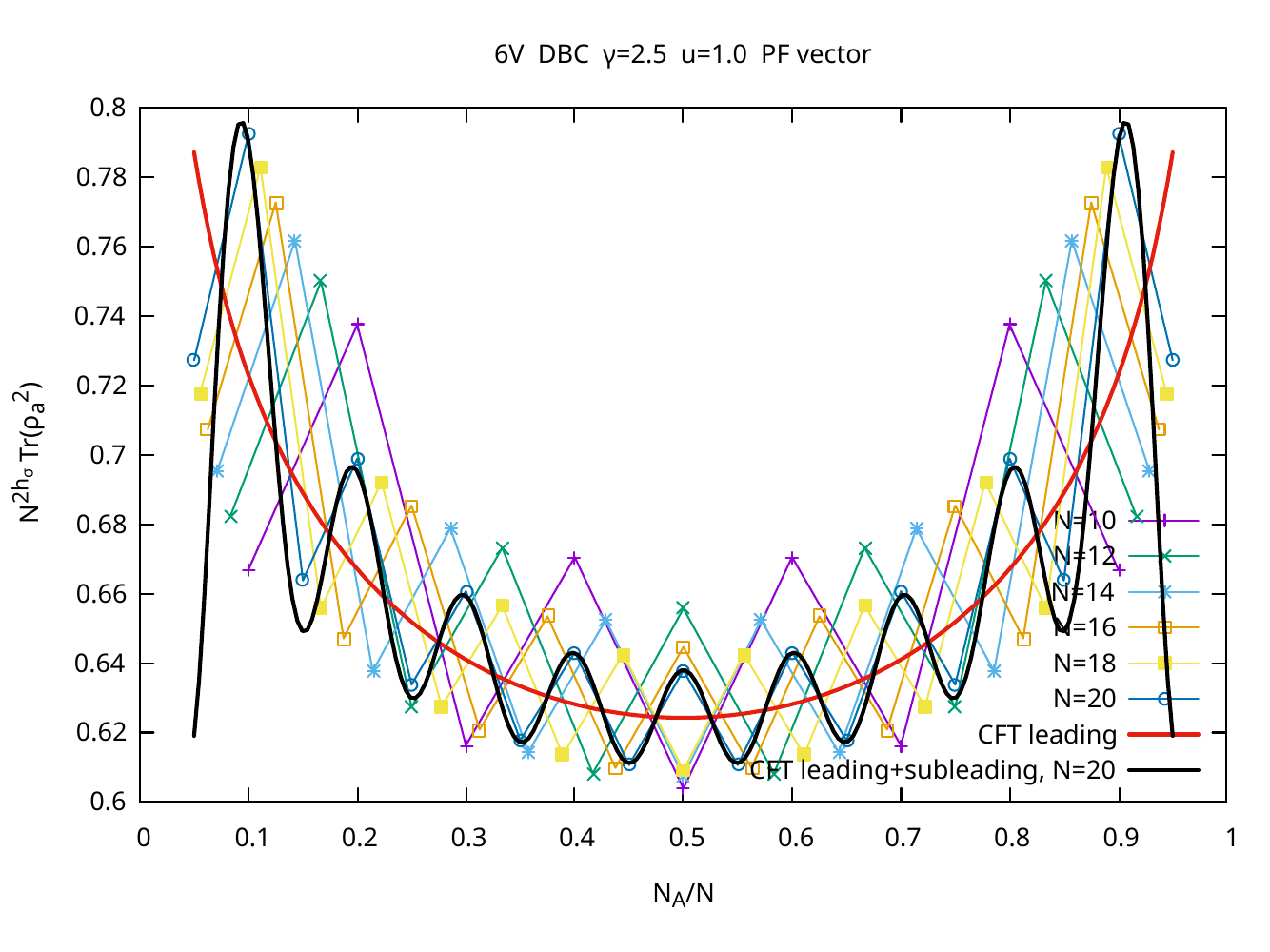}
  \includegraphics[scale=0.35]{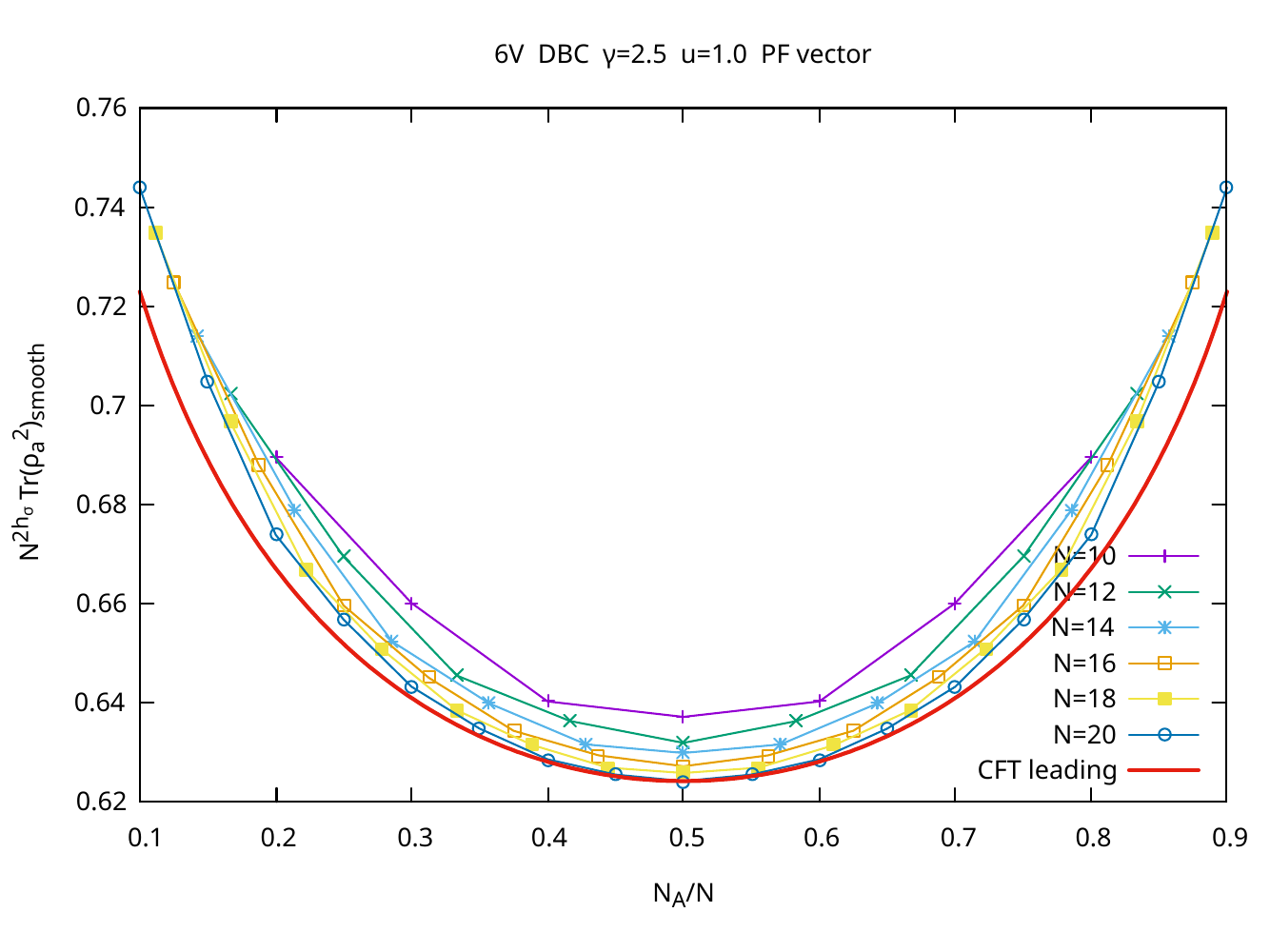}
  \caption{The second moment $\Tr\rho_A^2$ in the ground state with open boundary conditions, at $\gamma=2.5$. The fit with \eqref{eq:fss.strip} yields $C=0.73785$, which is consistent with the results of Fig.~\ref{fig:s-pbc-pf}.}
  \label{fig:s-dbc-pf}
\end{figure}

\paragraph{Moments of $\rho_A$ at zero temperature.}
In the CFT, the one-point function of the twist operator on the infinite strip of width $1/2$ and with Dirichlet boundary conditions reads
\begin{equation}
  \aver{\sigma(z,\zb)}_{\rm strip} = A_\sigma \, \left[
  \frac{1}{\pi} \sin \pi(z+\zb)
  \right]^{-2h_\sigma} \,,
  \qquad A_\sigma=R^{\frac{n-1}{2}} \,.
\end{equation}
For the subleading twist operator $\sigma_\eps$, one has a similar expression, with $h_\sigma$ replaced by $h_{\sigma_\eps}$, and $A_\sigma$ replaced by $A_{\sigma_\eps}=R^{\frac{n-1}{2}} A_\eps^{(D)}$, where $A_\eps^{(D)}=\aver{\eps(0)}$ on the unit disc with Dirichlet BC in the compact boson CFT.
Note that, unlike $C$ and $C'$, the factors $A_\sigma$ and $A_{\sigma_\eps}$ are universal constants calculated in the compact boson CFT.
Arguing like in the case of periodic boundary conditions, we rescale by a factor $2L=2Na$, and we obtain
\begin{equation} \label{eq:fss.strip}
  \Tr \rho_A^n
  = C\, A_\sigma \left[
  \frac{2N}{\pi} \sin \frac{\pi N_A}{N}
  \right]^{-2h_\sigma}
  + (-1)^{N_A}C'\, A_{\sigma_\eps} \left[
  \frac{2N}{\pi} \sin \frac{\pi N_A}{N}
  \right]^{-2h_{\sigma_\eps}} + \dots
\end{equation}
The numerical results for $\Tr \rho_A^n$ are plotted in Fig.~\ref{fig:s-dbc-pf}.

\begin{figure}
  \centering
  \includegraphics[scale=0.35]{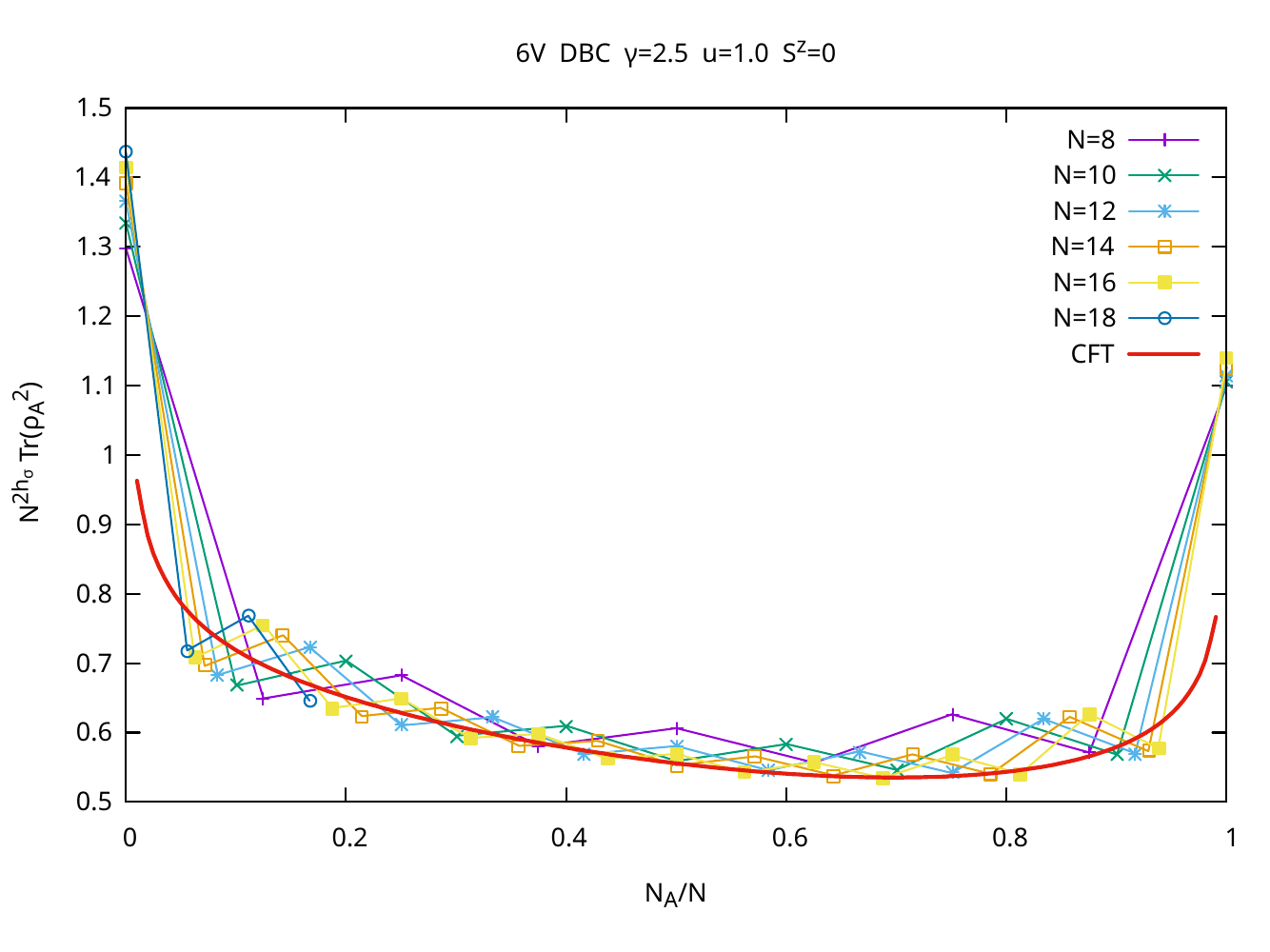}
  \includegraphics[scale=0.35]{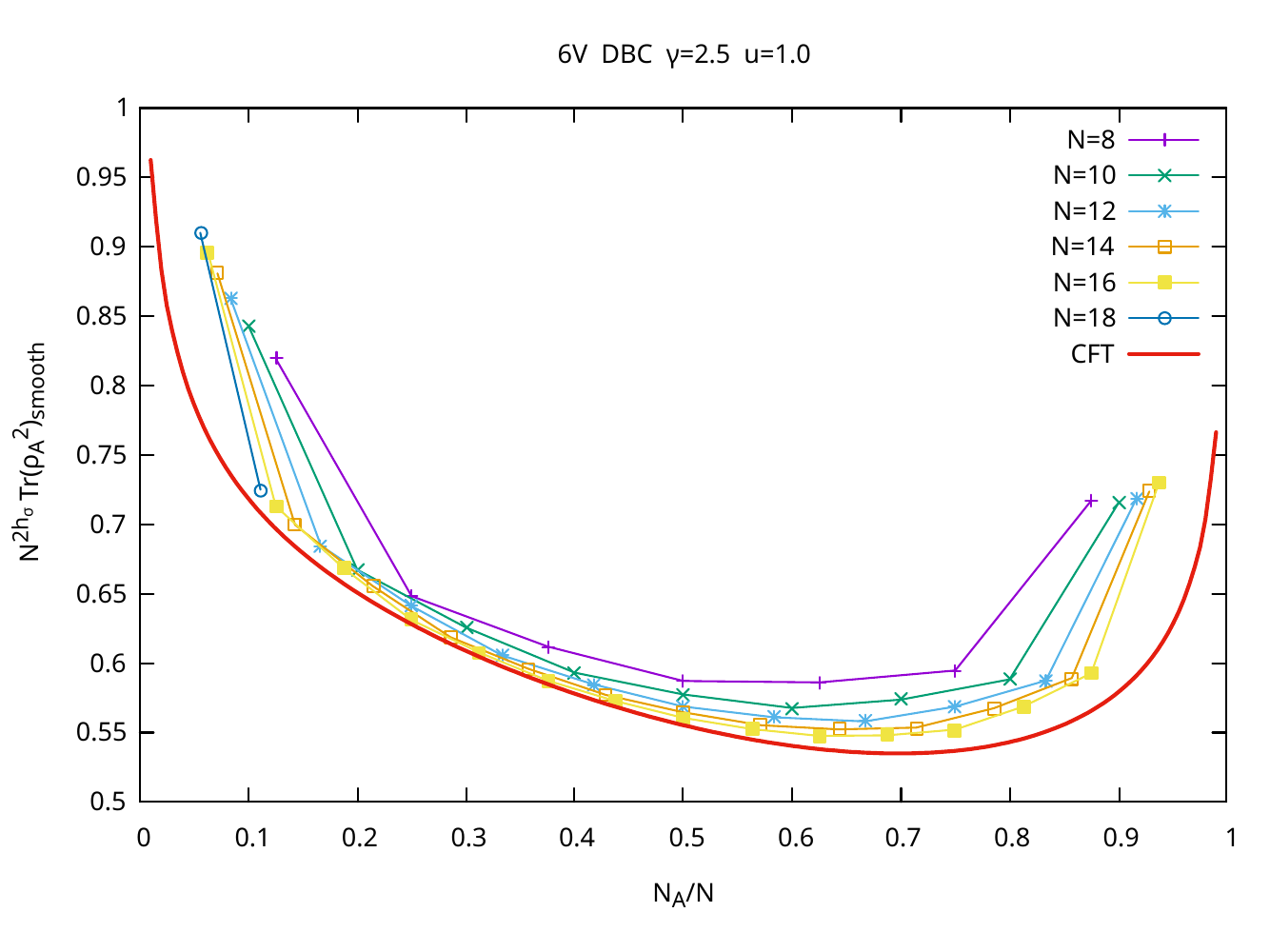}
  \caption{The second moment of $\rho_A$ at finite temperature, with open boundary conditions, in the sector $S^z=0$ at $\gamma=2.5$.}
  \label{fig:s-dbc-temp}
\end{figure}

\begin{figure}
  \centering
  \includegraphics[scale=0.6]{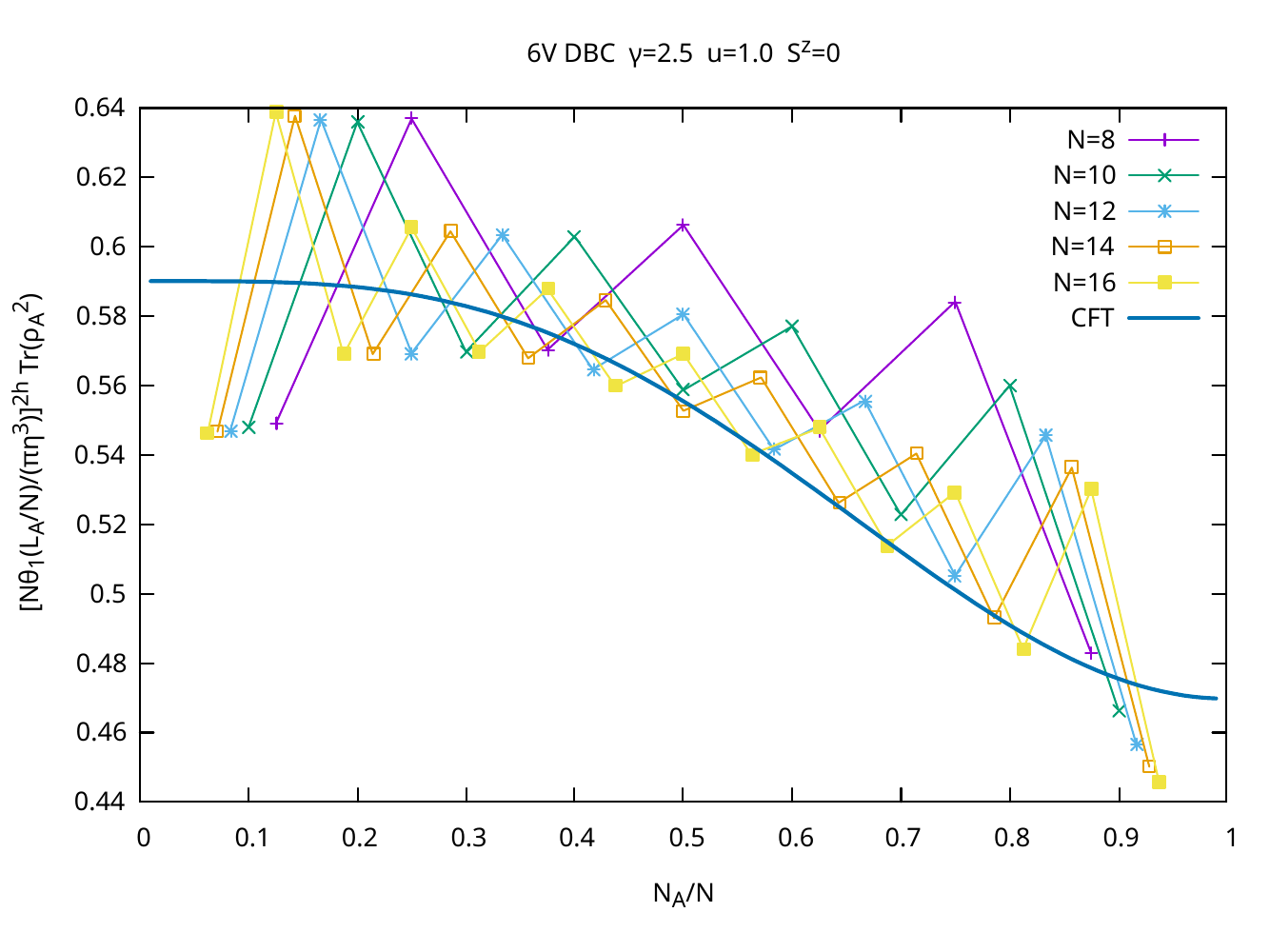}
  \caption{Rescaled second moment of $\rho_A$ at finite temperature, with open boundary conditions, in the sector $S^z=0$ at $\gamma=2.5$.}
  \label{fig:s-dbc-temp-scal}
\end{figure}

\paragraph{Moments of $\rho_A$ at finite temperature.}
Using the doubling trick, we have found
\begin{equation}
  \aver{\sigma(x,\xb)}_{\Abb}^D
  = \left[\frac{\vtheta_1(x+\xb)}{2\pi\eta^3}\right]^{-2h_\sigma} \F_n^D(\tau,x) \,,
  \qquad \F_n^D(\tau,x) = \frac{\Theta(R^2 \Omega(x))}
  {\theta_3(R^2\tau)^n} \, \prod_{k=1}^{n-1} \sqrt{R/A_k(x)}\,,
\end{equation}
where the period matrix $\Omega(x)$ and period integrals $A_k(x)$ are those of the torus
$$\Tbb = \Cbb/(\Zbb+\tau\Zbb) \,.$$
If we restrict to any sector with fixed magnetisation, the scaling function simply reads
\begin{equation}
  \F_n^D(\tau,x) = \prod_{k=1}^{n-1} \sqrt{R/A_k(x)} \,.
\end{equation}
Thus, after rescaling by a factor $2L=2Na$, we obtain
\begin{equation} \label{eq:Tr.annulus}
  \Tr \rho_A^n \sim C \, A_\sigma
  \, \frac{\left[\frac{N\vtheta_1(2x)}{\pi\eta^3}\right]^{-2h_\sigma}}
  {\prod_{k=1}^{n-1} \sqrt{A_k(x)}} \,.
\end{equation}
In Figs.~\ref{fig:s-dbc-temp}--\ref{fig:s-dbc-temp-scal} we plot $\Tr \rho_A^n$ and $[\vtheta_1(2x)/\pi\eta^3]^{2h_\sigma}\Tr \rho_A^n$, and compare these results with the CFT prediction \eqref{eq:Tr.annulus}.

\section{Conclusion}
\label{sc:Conclusion}

In this paper, we have computed the R\'enyi entropies of an interval adjacent to the boundary in a critical one-dimensional system belonging to the
Luttinger liquid universality class, with  the same Dirichlet or Neumann boundary condition at both ends. We considered a system at finite temperature, both in the canonical and the grand-canonical ensembles.

Our result passes several independent consistency tests. In the appropriate limits, it reproduces the known zero-temperature and semi-infinite results, and when the interval fills the system, it reduces to the thermal R\'enyi entropy of the full system. The results for Neumann and Dirichlet boundary conditions are exchanged under $R\to 2/R$, as required by $T$-duality. We have also compared our prediction with numerical computations for the spin-$\tfrac12$ XXZ chain at finite temperature. The agreement is quantitative once the subleading oscillating contributions of the lattice twist operator are taken into account.

Several extensions are within reach of the same method. The companion paper \cite{EIR_PartII} treats mixed boundary conditions, with Dirichlet at one end and Neumann at the other. Other natural generalizations are an interval detached from the boundary, several intervals, and charged moments of the reduced density matrix, which would give access to symmetry-resolved entanglement.  The analytic continuation to $n\to1$, which would give the von Neumann entropy, remains open. In the canonical ensemble the $n$-dependence of $\mathcal F_n$ is carried by a product of single integrals, and it would be interesting to see whether this structure allows a continuation. It would also be interesting to compare with perturbative results for generic CFTs at finite temperature in the presence of boundaries.

\section*{Acknowledgments}
We thank J\'er\^ome Dubail for insightful discussions from which this work originated.  A large language model was used for typo checking and presentation improvements; all content was reviewed by the authors.

\section*{Appendix}
\begin{appendix}

\section{Jacobi and Siegel elliptic theta functions}
\label{app:elliptic}

\paragraph{Dedekind eta function.} The Dedekind $\eta$ function is defined as
\begin{equation}
  \eta(\tau) = q^{\frac{1}{24}} \prod_{n=1}^\infty \left( 1 - q^{n} \right) \,,
  \qquad q = e^{2 \pi i \tau} \,.
\end{equation}
If $\tau$ is on the positive imaginary axis, then $\eta(\tau)$ is real and positive.
The modular transformations act on $\eta$ as
\begin{equation}
  \eta(\tau + 1) = e^{\frac{i\pi}{12}} \, \eta(\tau)\,,
  \qquad \eta(-1/\tau) = \sqrt{-i\tau}\,  \eta(\tau) \,.
\end{equation}

\paragraph{Jacobi elliptic theta functions.}
Definition as power series:
\begin{alignat}{1}
    & \theta_1(z|\tau)
    = -i\sum_{r \in \Zbb+\tfrac{1}{2}} (-1)^{r-\tfrac{1}{2}}
    \, e^{i\pi(\tau r^2+ 2 r z)}
    = 2 \sum_{r \in \mathbb{N}+\tfrac{1}{2}} (-1)^{r-\tfrac{1}{2}}
    \, e^{i\pi\tau r^2} \, \sin 2\pi r z  \,, \\
    & \theta_2(z|\tau)
    = \sum_{r \in \Zbb+\tfrac{1}{2}} e^{i\pi(\tau r^2+ 2 r z)} = 2 \sum_{r \in \mathbb{N}+\tfrac{1}{2}} e^{i\pi\tau r^2} \, \cos 2\pi r z \,, \\
    & \theta_3(z|\tau)
    = \sum_{r \in \Zbb} e^{i\pi(\tau r^2+ 2 r z)} = 1 +  2 \sum_{r =1}^{\infty} e^{i\pi\tau r^2} \, \cos 2\pi r z \,, \\
    & \theta_4(z|\tau)
    = \sum_{r \in \Zbb} (-1)^r e^{i\pi(\tau r^2+ 2 r z)} 
    = 1 + 2 \sum_{r =1}^{\infty} (-1)^r e^{i\pi\tau r^2} \, \cos 2\pi r z \,.
\end{alignat}
Short-hand notations:
\begin{equation}
    \theta_i(\tau)=\theta_i(0|\tau) \,,
    \qquad \vtheta_i(z) = \theta_i(z|\tau) \,.
\end{equation}
Quasi-periodicity:
\begin{equation}
    \vtheta_1(z+1) = -\vtheta_1(z) \,,
    \qquad \vtheta_1(z+\tau) = -e^{-i\pi(\tau+2z)} \, \vtheta_1(z) \,.
\end{equation}
Modular properties
\begin{alignat}{1} \label{eq:elliptic_inv}
  & \theta_1(z|\tau) = \frac{-ie^{-i\pi z^2/\tau}}{\sqrt{-i\tau}} \theta_1(-z/\tau|-1/\tau) \,, \\
  & \theta_3(z|\tau) = \frac{e^{-i\pi z^2/\tau}}{\sqrt{-i\tau}} \theta_3(-z/\tau|-1/\tau)\,.
\end{alignat}
Shifted functions:
\begin{equation}
  \vtheta_2(z) = \vtheta_1 \left(z+\frac{1}{2} \right) \,,
  \quad \vtheta_3(z) = e^{i\pi(z+\tau/4)}\vtheta_1\left(z+\frac{1+\tau}{2} \right)\,,
  \quad \vtheta_4(z) = -ie^{i\pi(z+\tau/4)}\vtheta_1\left(z+\frac{\tau}{2} \right) \,.
\end{equation}
Derivative at zero:
\begin{equation}
  \vartheta_1^\prime(0) = 2\pi \eta^3(\tau)
\end{equation}

\paragraph{A useful identity.} 
The elliptic theta functions satisfy various product identities,  such as 
\begin{equation}
  \label{eq_theta_product}
  \prod_{k=1}^{n-1} \theta_1\left( \left. \frac{k}{n} \right| \tau \right)
  =  n \, \eta(\tau)^{n-3} \, \eta(n\tau)^2 \,.
\end{equation}
This can be proven starting from the product representation 
\begin{alignat*}{1}
  \theta_1\left( \left. z \right| \tau \right)
  & = i  y^{-1/2}(1-y) q^{1/8}\prod_{m=1}^{\infty}(1-q^m)(1-yq^{m})(1-y^{-1}q^m) \\
  & = 2q^{1/8} \sin( \pi z) \, \prod_{m=1}^{\infty}(1-q^m)(1-yq^{m})(1-y^{-1}q^m)
\end{alignat*}
where $y = e^{2i\pi z}$ and $q = e^{2i\pi \tau}$. This implies
\begin{align*}
  \prod_{k=1}^{n-1} \theta_1\left( \left. \frac{k}{n} \right| \tau \right)  & = q^{(n-1)/8} \left( \prod_{k=1}^{n-1} 2 \sin  \frac{\pi k}{n} \right) \prod_{m=1}^{\infty}(1-q^m)^{n-1} \prod_{k=1}^{n-1}(1-\omega^k q^{m})(1-\omega^{-k}q^{m}) \\
\end{align*}
where $\omega=e^{2\pi i/n}$ is a root of unity.   Now as long as $x \neq 1$ 
\begin{align*}
  \prod_{k=1}^{n-1}(1-\omega^k x) =  \frac{1-x^n}{1-x}
\end{align*}
while 
\begin{align*}
  \prod_{k=1}^{n-1} 2 \sin  \frac{\pi k}{n} = \prod_{k=1}^{n-1} (1-\omega^k)  =  n
\end{align*}
It follows : 
\begin{align*}
  \prod_{k=1}^{n-1} \theta_1\left( \left. \frac{k}{n} \right| \tau \right)  & =  n q^{(n-1)/8}\prod_{m=1}^{\infty}(1-q^m)^{n-1} \left(   \frac{(1- q^{n m})}{1-q^{m}} \right)^2 \,,
\end{align*}
which yields \eqref{eq_theta_product}.

\paragraph{Siegel theta functions.} Let $\Omega$ be a $g \times g$ matrix with positive definite imaginary part and $\boldsymbol{z}$ a $g$-dimensional complex vector. One defines
\begin{equation}\label{eq:SiegelTheta_def}
    \Theta(\boldsymbol{z}|\Omega) = \sum_{\boldsymbol{m} \in \Zbb^g} \exp(i\pi \,\boldsymbol{m}^t \cdot \Omega \cdot \boldsymbol{m} + 2 \pi i \, \boldsymbol{m}^t \cdot \boldsymbol{z}) \,.
\end{equation}
For $\boldsymbol{z}=0$, we use the shorthand
\begin{equation}
  \Theta(\Omega):=\Theta(0|\Omega).
\end{equation}
The Siegel theta function obeys the inversion property
\begin{equation}\label{eq:Siegel_inv}
  \Theta(\Omega^{-1} \boldsymbol{z} | -\Omega^{-1}) =
  \sqrt{\det(-i\Omega)} \, \exp ( \pi i \boldsymbol{z}^t \cdot \Omega^{-1} \cdot \boldsymbol{z} ) \, \Theta(\boldsymbol{z} | \Omega) \,.
\end{equation}
More generally, the Siegel theta function with characteristics
$\boldsymbol{a},\boldsymbol{b}\in\mathbb{R}^g$ is defined by
\begin{equation} \label{eq:SiegelTheta_char_def}
  \Theta \bmat{\boldsymbol{a}}{\boldsymbol{b}} (\boldsymbol{z}|\Omega)
  = \sum_{\boldsymbol{m}\in\Zbb^g+\boldsymbol{a}}
  \exp\left[
    i\pi \boldsymbol{m}^t \cdot\Omega\cdot \boldsymbol{m}
    + 2\pi i \boldsymbol{m}^t \cdot (\boldsymbol{z}+\boldsymbol{b})
    \right].
\end{equation}
In particular, if $\boldsymbol{a}=0$ or $\boldsymbol{b}=0$, one has
    \begin{equation}
    \Theta \bmat{0}{\boldsymbol{b}} (\boldsymbol{z}|\Omega)
    = \Theta(\boldsymbol{z}+\boldsymbol{b}|\Omega) \,,
    \qquad \Theta \bmat{\boldsymbol{a}}{0} (\boldsymbol{z}|\Omega)
    = e^{i\pi \boldsymbol{a}^t\Omega \boldsymbol{a}}\,  e^{2i\pi \boldsymbol{a}^t \boldsymbol{z}}\Theta\big(\boldsymbol{z}+ \Omega \boldsymbol{a}\big|\Omega \big) \,.
  \end{equation}
For half-integer characteristics, one has
$\boldsymbol{a},\boldsymbol{b}
\in\{0,\frac12\}^g$ modulo $\Zbb^g$. A half-integer characteristic is
called \emph{even} or \emph{odd} according to the parity of
$4\,\boldsymbol{a}^t\cdot\boldsymbol{b}$. 
For an odd characteristic $\boldsymbol{\delta}=\bmat{\boldsymbol{a}}{\boldsymbol{b}}$, the corresponding theta
function is odd under $\boldsymbol{z}\mapsto-\boldsymbol{z}$ and, in particular,
vanishes at the origin:
\begin{equation}
  \Theta[\boldsymbol{\delta}](0|\Omega)=0.
\end{equation}
The inversion relation reads
\begin{equation} \label{eq:Siegel_inv_char}
  \Theta \bmat{\boldsymbol{a}}{\boldsymbol{b}}
  (\Omega^{-1}\boldsymbol z\,|\,-\Omega^{-1})
  =
  \sqrt{\det(-i\Omega)}\,
  e^{\pi i\,\boldsymbol z^t\Omega^{-1}\boldsymbol z}\,
  e^{2\pi i\,\boldsymbol a^t\boldsymbol b}\,
  \Theta \bmat{-\boldsymbol{b}}{\boldsymbol{a}}
  (\boldsymbol z\,|\,\Omega).
\end{equation}

\section{The periods $A_k$ and $B_k$}
\label{app:periods}

\subsection{Explicit integrals}

In this appendix we consider the periods $A_k$ and $B_k$ of the one-forms
\begin{equation}
  \eta_{k} = \frac{\vartheta_1\left( z - \zeta_k \right)}{\vartheta_1(z-x)^{k/n} \vartheta_1(z+\Bar{x})^{(n-k)/n}} dz,
  \qquad \zeta_k = \frac{kx-(n-k)\xb}{n}
\end{equation}
for $k = 1,\dots,n-1$. These forms are doubly-periodic, and their periods only depend on $x+ \bar{x}$, so without loss of generality we assume that $x$ is real, with $0 < x < \tfrac12$.
The fractional powers require a choice of branch. We choose the branch so that the integrand is real and positive at $z = \tfrac12$ on the reference sheet, where the integration contours defining \(A_k\) and \(B_k\) are evaluated. This convention fixes the phases of all periods unambiguously.
\medskip

As shown in the main text, the mirror and dihedral symmetry requires the following :
\begin{itemize}
\item $A_k = A_{n-k}$ and $B_k = B_{n-k}$,
\item $A_k$ is real,
\item $B_k$ is pure imaginary.
\end{itemize}

For their evaluation, a possible choice of contour for $A_k$ is $z(t)= t + i y$, with $0 \leq t \leq 1$ and fixed $y$, $0< y < \textrm{Im}(\tau)$. The result does not depend on $y$. 
\begin{equation}
  A_k =   \int_{0}^{1} \frac{\vartheta_1\left( t + i y - \zeta_k \right)}
  {\vartheta_1(t+ i y - x)^{k/n} \vartheta_1(t+i y + x)^{(n-k)/n}}  dt   
\end{equation}
For $k \neq 0$, a more useful representation follows from
\begin{equation} \label{eq:vanishing_integral}
  \int_{-x}^x \eta_{k} = 0
\end{equation}
which is a consequence of the vanishing of the contour integral around the branch cut, since $\eta_k$ is doubly periodic.  Thus we can also compute $A_k$ as 
\begin{equation} \label{eq:real_axis_representation_Ak}
  \boxed{    A_k = \int_{x}^{1-x}  \frac{\vartheta_1\left( t - \zeta_k \right)}{\vartheta_1(t- x)^{k/n} \vartheta_1(1- t- x )^{(n-k)/n}}  dt \,.  }
\end{equation}
In this form, $A_k$ is manifestly real (recall that $\tau$ is pure imaginary), and  the change of variables $t\mapsto 1-t$ immediately yields $A_k=A_{n-k}$. 
As for $B_k$, we parametrize the integration contour by
\begin{equation*}
  z(t)=\frac{1}{2}+it,\qquad -\frac{b}{2}\le t\le \frac{b}{2},
\end{equation*}
so that
\begin{equation}
  \boxed{B_k =   \int_{-b/2}^{b/2} \frac{\vartheta_1\left( it +1/2 - \zeta_k \right)}
    {\vartheta_1(1/2 -x + i t)^{k/n} \vartheta_1(1/2-x - it )^{(n-k)/n}}  d(it)   }
\end{equation}
From this representation, it is immediate that $\overline{B}_k=-B_k$, and the change of variables $t\mapsto -t$ shows that $B_k=B_{n-k}$. 

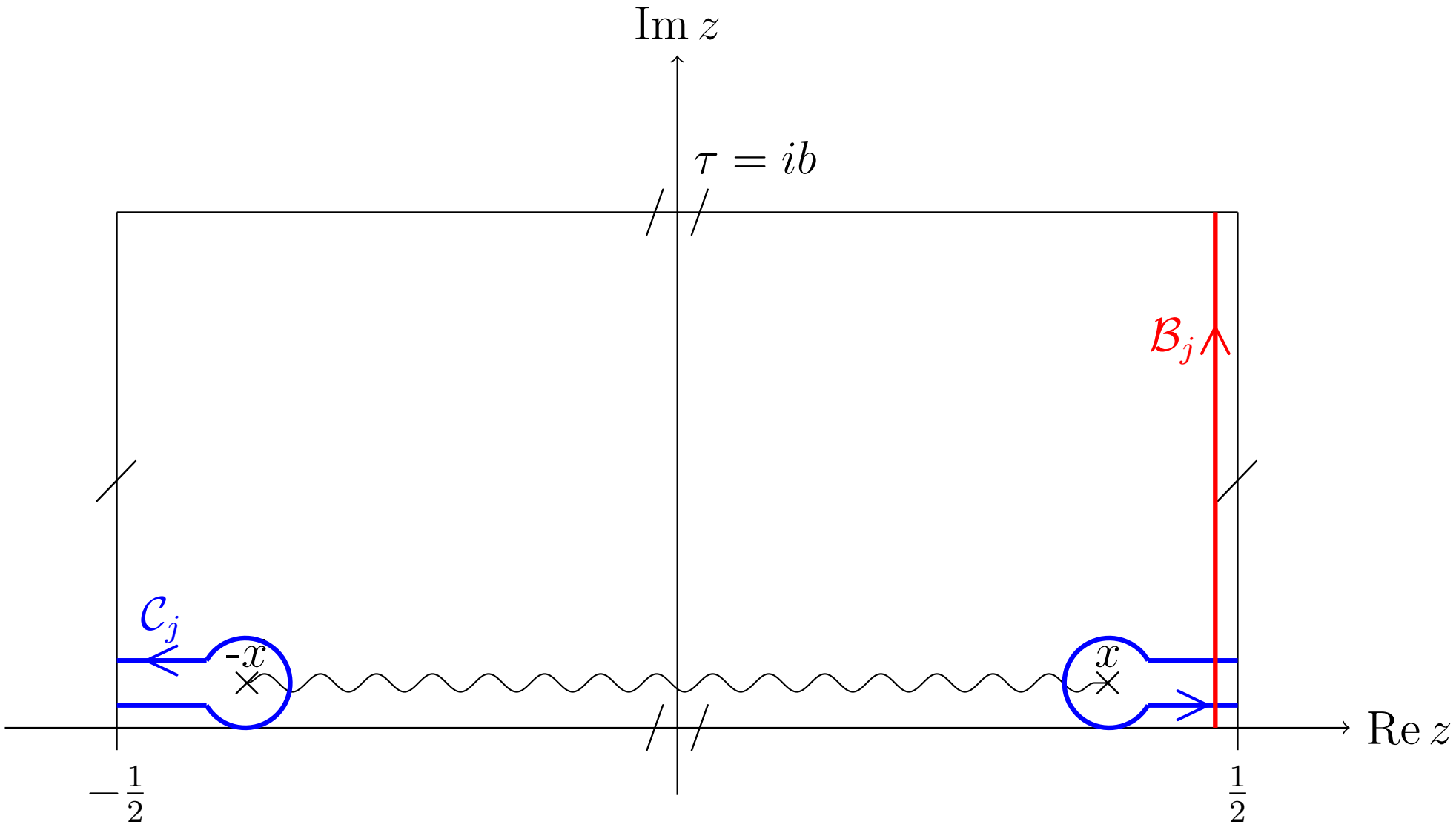
\begin{figure}[h!]
    \centering
        \begin{tikzpicture}[scale = 2]
        \draw [->] (-3,0) -- (3,0) ;
        \draw (3,0) node[right]{$\Re z$};
        \draw [->] (0,-0.3) -- (0,3) ;
        \draw (0,3) node[above]{$\Im z$};

        \draw (2.5,-0.1) -- (2.5,2.3) node[midway] {$\diagup$};
        \draw (2.5,-0.1) node[below]{$\frac{1}{2}$};
        \draw (-2.5,-0.1) -- (-2.5,2.3) node[midway] {$\diagup$};
        \draw (-2.5,-0.1) node[below]{$-\frac{1}{2}$};

        \draw (-2.5,2.3) -- (2.5, 2.3) ;
        \draw (-0.1,2.3) node {$/$};
        \draw (0.1,2.3) node {$/$};
        \draw (-0.1,0) node {$/$};
        \draw (0.1,0) node {$/$};

        \draw (0,2.4) node[above right]{$\tau = i b$};

        \draw[
            decorate,
            decoration={
                snake,
                amplitude=0.8mm,
                segment length=5mm
            }
        ]
        (-1.92,0.2) -- (1.92,0.2);

        \draw (1.92,0.2) node {$\times$};
        \draw (1.92,0.2) node[above] {$x$};

        \draw (-1.92,0.2) node {$\times$};
        \draw (-1.92,0.2) node[above] {-$\Bar{x}$};

        \draw [very thick, blue] (-2.5,0.1) -- (-2.1,0.1);
        \draw [very thick, blue] (2.1,0.1) -- (2.5,0.1) node[midway] {$\boldsymbol{>}$};

        \draw [very thick, blue] (-2.5,0.3) -- (-2.1,0.3) node[midway, above]{$\mathcal{C}_j$} node[midway] {$\boldsymbol{<}$};
        \draw [very thick, blue] (2.1,0.3) -- (2.5,0.3) ;

        \draw [very thick, red] (2.4,0) -- (2.4,2.3) node[near end, left]{$\mathcal{B}_j$} node[near end] {$\boldsymbol{\wedge}$};

        \draw [very thick, blue] (2.1,0.3) arc[
                start angle = 30,
                end angle = 330,
                radius = 0.2
            ];

        \draw [very thick, blue] (-2.1,0.3) arc[
                start angle = 150,
                end angle = -150,
                radius = 0.2
            ];
        
    \end{tikzpicture}
    \caption{The two cycles taken in the $x\to 1/2$ limit. The $\mathcal{C}_j$ cycle is equal to  
  $\mathcal{A}_j - \mathcal{A}_{j-1}$ of Fig.(\ref{fig:Cycles}).}
    \label{fig:Cyclesx->1/2}
\end{figure}

For the analysis of certain limits, it is useful to represent $A_k$ as a contour integral  along the cycle 
 $\mathcal{C}_j = \mathcal{A}_j -  \mathcal{A}_{j-1} $ depicted in Fig.~\ref{fig:Cyclesx->1/2}: 
\begin{equation}
 A_k = i \frac{e^{i \frac{\pi k}{n}}}{2 \sin \frac{\pi k }{n}} \oint_{\mathcal{C}_1} \eta_k \,. 
\end{equation}

\subsection{Asymptotic behavior for $\tau \to + i \infty$ (zero temperature limit)}
\label{app:zero_temperature_asymptotic}

The integrals $A_k$ and $B_k$ become particularly simple in this regime. Indeed, 
\begin{align}
\boxed{
A_k \to 1,
\qquad
B_k\sim\tau .
}
\end{align}
To prove this, it is convenient to shift the integration contours vertically by $b/2$, which yields 
 \begin{align}
A_k & =  \int_0^1  \frac{\vartheta_4\left( t - \zeta_k \right)}{\vartheta_4(t-x)^{k/n} \vartheta_4(t+\Bar{x})^{(n-k)/n}} dt, \\
B_k & = i\int_0^b \frac{\vartheta_3\left(it-\zeta_k\right)} {\vartheta_3\left(it-x\right)^{k/n} \vartheta_3\left(it+\bar{x}\right)^{(n-k)/n}} \,dt
\end{align}
The behavior of $A_k$ is straightforward as for $\tau \to + i \infty$, $q = e^{i 2\pi \tau} \to 0$ and 
 \begin{align}
\vartheta_4\left( z  \right) = 1 + O(\sqrt{q})
\end{align}
uniformly on any horizontal strip $\textrm{Im}(z) \leq M$. Therefore
 \begin{align}
\boxed{A_k =1 + O(\sqrt{q}), \qquad   q = e^{2i\pi \tau} \to 0 }
\end{align}
The case of $B_k$ requires a little more care since the argument of the theta functions can be of order $\tau$. Introducing the rescaled variable $t=bs$, one obtains
 \begin{align}
\frac{B_k}{\tau}  = \int_{-\frac{1}{2}}^{\frac{1}{2}}  \frac{\vartheta_3\left(  s \tau - \zeta_k \right)}{\vartheta_3(  s \tau -x)^{k/n} \vartheta_3(s  \tau +\Bar{x})^{(n-k)/n}} ds.
\end{align}
Using the product representation
\begin{equation}
  \vartheta_3(z)
  =
  \prod_{m=1}^{\infty}(1-q^{m})
  \bigl(1+q^{m-1/2}e^{2\pi iz}\bigr)
  \bigl(1+q^{m-1/2}e^{-2\pi iz}\bigr),
\end{equation}
one gets
\begin{align}
  \frac{\vartheta_3\left(  s \tau - \zeta_k \right)}{\vartheta_3(  s \tau -x)^{k/n} \vartheta_3(s  \tau +\Bar{x})^{(n-k)/n}}  = \prod_{m=1}^{\infty} g^+_m(s) g^-_m(s)
\end{align}
with 
\begin{align}
g^{\pm}_m(s) = \frac{\bigl(1+q^{m-1/2 \pm s}e^{ \mp 2\pi i \zeta_k}\bigr)}{ \bigl(1+q^{m-1/2 \pm s}e^{\mp 2\pi i x}\bigr)^{k/n}  \bigl(1+q^{m-1/2\pm s}e^{ \pm 2\pi i \bar{x}}\bigr)^{(n-k)/n}}
\end{align}
The factors $m \geq 2 $ are harmless at leading order :
\begin{align}
 \prod_{m=2}^{\infty} g^+_m(s) g^-_m(s) = 1+ O(q)
\end{align}
with the error estimate holding uniformly for $s \in [-1/2,1/2]$. Therefore
 \begin{align}
\frac{B_k}{\tau}  \sim  \int_{-\frac{1}{2}}^{\frac{1}{2}}  g^+_1(s) g^-_1(s) ds.
\end{align}
The remaining $m=1$ factor requires a separate treatment near the two endpoints of the integration interval, and we split the integral : 
 \begin{align}
  \int_{-\frac{1}{2}}^{\frac{1}{2}}  g^+_1(s) g^-_1(s) ds =   \int_{-\frac{1}{2}}^{0}  g^+_1(s) g^-_1(s) ds \, +   \int_{0}^{\frac{1}{2}}  g^+_1(s) g^-_1(s) ds.
\end{align}
On the first interval  
\begin{align*}
g_1^-(s)=1+O(\sqrt q),
\end{align*}
with the error estimate holding uniformly, and likewise
\begin{align*}
g_1^+(s)=1+O(\sqrt q)
\end{align*}
uniformly on the second interval. Thus
 \begin{align}
  \int_{-\frac{1}{2}}^{\frac{1}{2}}  g^+_1(s) g^-_1(s) ds  \sim  \int_{-\frac{1}{2}}^{0}  g^+_1(s) ds \, +   \int_{0}^{\frac{1}{2}}  g^-_1(s) ds.
\end{align}
Changing variable to $ u = q^{1/2 +s}$ :
 \begin{align}
\int_{-\frac{1}{2}}^0  g^+_1(s) ds =  \frac{-1}{\log q} \int_{\sqrt{q}}^{1} F^+(u)\, \frac{du}{u }
\end{align}
where 
 \begin{align}
F^+(u) =   \frac{\bigl(1+ u e^{ - 2\pi i \zeta_k}\bigr)}{ \bigl(1+ u e^{- 2\pi i x}\bigr)^{k/n}   \bigl(1+u e^{  2\pi i \bar{x}}\bigr)^{(n-k)/n} } 
\end{align}
and we get
\begin{align}
  \int_{-\frac{1}{2}}^0  g^+_1(s) ds  & =  \frac{-1}{\log q} \int_{\sqrt{q}}^{1}  \frac{du}{u } + \frac{-1}{\log q} \int_{\sqrt{q}}^{1}  \frac{F^+(u)-1}{u} \, du \nonumber \\
  & = \frac{1}{2} -  \frac{1}{\log q} \int_{0}^{1}  \frac{F^+(u)-1}{u} \, du + O\left( \frac{\sqrt{q}}{|\log q|} \right) \,.
\end{align}
A similar analysis holds for the integral of $g^-_1$, leading to  the following asymptotic behavior for $B_k$ : 
\begin{align}
  \boxed{\frac{B_k}{\tau} =1 + O \left(\frac{1}{|\tau|} \right), \qquad  \tau \to +i \infty  }
\end{align}

This analysis can be generalized to arbitrary positions of the two branch points. We denote them by $x_1$ and $x_2$ and define
\begin{equation}
\zeta_k=\frac{k x_1 +(n-k) x_2}{n} \,.
\end{equation}
The periods are then
\begin{equation}
  \begin{aligned}
    A_k &=
    \int_0^1
    \frac{\vartheta_4\left(t-\zeta_k\right)}
         {\vartheta_4\left(t-x_1\right)^{k/n}\vartheta_4\left(t-x_2\right)^{(n-k)/n}}
         \,dt , \\
    B_k &=
    i\int_0^b
    \frac{\vartheta_3\left(it-\zeta_k\right)}
         {\vartheta_3\left(it-x_1\right)^{k/n}
           \vartheta_3\left(it-x_2\right)^{(n-k)/n}}
         \,dt .
  \end{aligned}
\end{equation}
and the asymptotics are unchanged, provided the branch-point positions remain fixed as $\tau\to+i\infty$.

\subsection{Asymptotic behavior for $b\to0^+$ (semi-infinite system)}
\label{app:semi_infinite_asymptotic}

We now consider the limit in which the spatial size of the system becomes
infinite while the interval length and the temperature are kept fixed. With
the variables of Sec.~\ref{sc:main_result},
\begin{equation}
  b=\frac{1}{2L\,T}\longrightarrow0^+,
  \qquad
  x=\frac{\ell}{2L}=vb,
  \qquad
  v=\ell \, T\ \text{fixed}.
\end{equation}
Since the periods depend on $x$ only through $x+\bar x$, we take $x$ real.
The two branch points are then $x_1=x=vb$ and $x_2=-\bar x=-vb$.

The appropriate tool in this regime is the modular transformation of the theta functions. It is convenient to formulate the transformation for arbitrary branch points $x_1$ and $x_2$. We introduce 
\begin{equation}
  \eta_k = \frac{\vartheta_1\left( z - \zeta_k \right)}{\vartheta_1(z-x_1)^{k/n} \vartheta_1(z-x_2)^{(n-k)/n}} dz,
  \qquad \zeta_k=\frac{k x_1 + (n-k)x_2}{n}
\end{equation}
and denote its $A$- and $B$-periods by $A_k(x_1,x_2 | \tau)$ and $B_k(x_1,x_2 | \tau)$. The modular behavior reads
\begin{equation}
  \begin{aligned}
    A_k(x_1,x_2|\tau) &= -\tau\, e^{\frac{i\pi}{\tau} \frac{k(n-k)}{n^2}(x_1-x_2)^2} B_k\left( \frac{x_1}{\tau},\frac{x_2}{\tau}\Big|-\frac1\tau \right),
    \\
    B_k(x_1,x_2|\tau) &= \tau\, e^{\frac{i\pi}{\tau} \frac{k(n-k)}{n^2}(x_1-x_2)^2} A_k\left( \frac{x_1}{\tau}, \frac{x_2}{\tau} \Big| -\frac1\tau \right).
  \end{aligned}
\end{equation}
The low-temperature analysis of Sec.~\ref{app:zero_temperature_asymptotic} extends directly to arbitrary fixed positions of the two branch points :
\begin{equation}
A_k(x_1,x_2|\tau)\to 1,
\qquad
B_k(x_1,x_2|\tau)\sim\tau,
\qquad
\tau\to+i\infty .
\end{equation}
We can therefore apply these results to the modularly transformed branch points in the $b\to0^+$ limit. For the original choice $x_1=vb$, $x_2=-vb$, with $\tau=ib$, one has
\begin{equation}
\frac{x_1}{\tau}=-iv,
\qquad
\frac{x_2}{\tau}=iv,
\qquad
-\frac1\tau=\frac{i}{b}.
\end{equation}
Consequently,
\begin{align}
A_k( v b, - v b| ib)
&=
 - i b\,
e^{4\pi v^2 b \frac{k(n-k)}{n^2}}
B_k\left( -i v ,
 iv 
\Big|
\frac{i}{b}
\right)  \to 1 ,
\\[1ex]
B_k( v b, - v b| i b)
&=
ib \,
e^{4\pi v^2 b
\frac{k(n-k)}{n^2}}
A_k\left(
-i v, iv
\Big|
\frac{i}{b}
\right) \sim ib .
\end{align}
Thus, in the semi-infinite limit, we again obtain
\begin{equation}
\boxed{
A_k\longrightarrow1,
\qquad
B_k\sim\tau,
\qquad
b\to0^+,\quad \tau=ib .
}
\end{equation}

\subsection{Asymptotic behavior for $x\to \frac{1}{2}$}
\label{app:x_1/2_asymptotic}

The behavior of these periods when $x \to 1/2$ has been analysed in  \cite{ChenWu2015}. 
As $x\to\frac12$, the branch points $x$ and $-\bar x\equiv 1-\bar x$ collide at $z=\frac12$. No branch point remains, and $\eta_k$ acquires a simple pole at $z=\frac12$:
\begin{equation}
 \eta_k \to  e^{i \pi \frac{n-k}{n}}\frac{\vartheta_1(z- k/n+1/2)}{\vartheta_1(z-1/2)} dz
\end{equation}
where we used 
\begin{equation}
\vartheta_1(z+1)^{a} = e^{-i \pi a} \vartheta_1(z)^{a} 
\end{equation}
Using the residue theorem : 
\begin{equation}
\oint_{\mathcal{C}_1}\eta_k \to 2\pi i\,e^{i\pi\frac{n-k}{n}}\frac{\vartheta_1(k/n)}{\vartheta_1'(0)},\qquad \left(x \to \frac12\right)\,,
\end{equation}
 together with $A_k=\frac{i\,e^{i\pi k/n}}{2\sin(\pi k/n)}\oint_{\mathcal C_1}\eta_k$, we get
\begin{equation}
 \boxed{A_k \to    \frac{ \pi }{\sin  \frac{\pi k}{n}}  \frac{\vartheta_1(k/n)}{ \vartheta_1'(0)}   = \frac{\vartheta_1(k/n)}{2\eta^3(\tau) \sin  \frac{\pi k}{n}} , \qquad \left( x \to \frac{1}{2} \right).}
\end{equation}
This result can also be obtained directly from the real-axis representation \eqref{eq:real_axis_representation_Ak}. Letting $\epsilon=\frac12-x$ and changing variable to $t=\frac12+\epsilon s$ with $s\in(-1,1)$, we get 
\begin{equation}
 A_k =  \epsilon \int_{-1}^{1}  \frac{\vartheta_1\left( \frac{k}{n}+ \epsilon \left( \frac{n-2k}{n}  - s \right)\right)}{\vartheta_1( \epsilon(1+s))^{k/n} \vartheta_1( \epsilon(1-s) )^{(n-k)/n}} \, ds 
\end{equation}
At leading order in $\epsilon$  :
\begin{equation}
 A_k\;\to\;\frac{\vartheta_1(k/n)}{\vartheta_1'(0)}\int_{-1}^{1}(1+s)^{-\frac kn}(1-s)^{-\frac{n-k}{n}}\,ds
 =\frac{\vartheta_1(k/n)}{\vartheta_1'(0)}\,B\!\Big(1-\tfrac kn,\tfrac kn\Big)
 =\frac{\pi}{\sin\frac{\pi k}{n}}\,\frac{\vartheta_1(k/n)}{\vartheta_1'(0)} .
\end{equation}

The period $B_k$, on the other hand, diverges as $x\to 1/2$, since the branch points at $x$ and $1-\bar{x}$ approach the integration contour
\begin{equation}
\mathcal B_0:\qquad z(t)=\frac{1}{2}+it ,
\end{equation}
as illustrated in Fig.~\ref{fig:Cyclesx->1/2}. The divergence is determined by the local behavior near the colliding branch points. Setting
\[
\epsilon=\frac{1}{2}-x,
\]
the dominant contribution is
\begin{align}
B_k =  \oint_{\mathcal{B}_0} \eta_k & =   \int_{-b/2}^{b/2} \frac{\vartheta_1\left( it +1/2 - \zeta_k \right)}{\vartheta_1(1/2 -x + i t)^{k/n} \vartheta_1(1/2-x - it )^{(n-k)/n}}  d(it)   \\
  & \sim   \frac{ \vartheta_1(k/n) }{\vartheta'_1(0)}  \int_{-b/2}^{b/2} \frac{1}{( \epsilon + it )^{k/n} (\epsilon - i t)^{(n-k)/n}}  d(it) \\
  & \sim  \frac{ \vartheta_1(k/n) }{\vartheta'_1(0)}  \int_{-b/2\epsilon}^{b/2\epsilon} \frac{1}{(1+iu)^{k/n} (1 -i u )^{(n-k)/n}}  d(iu) 
\end{align}
where $\epsilon = 1/2-x$. At small $\epsilon$ we get a log divergence since the integrand decays as $u^{-1}$ at large $u$ : 
\begin{align*}
\begin{cases}
\displaystyle
\frac{d(i u)}{(1+iu)^{k/n}(1-iu)^{(n-k)/n}}
\sim
e^{i\pi\frac{n-k}{n}}\frac{du}{u},
& u>0,
\\[3mm]
\displaystyle
\frac{d(iu)}{(1+iu)^{k/n}(1-iu)^{(n-k)/n}}
\sim
e^{-i\pi\frac{n-k}{n}}\frac{du}{u},
& u<0.
\end{cases}
\end{align*}
and we get 
\begin{align}
\boxed{ B_k  \sim   - 2  i \sin \pi \frac{k}{n}  \,  \frac{ \vartheta_1(k/n) }{\vartheta'_1(0)} \log \left( \frac{1}{2} - x \right)}
\end{align}
This implies that the eigenvalues with $k \neq 0$ of the period matrix diverge logarithmically:
\begin{equation}
    \boxed{\frac{B_{k}}{A_{k}} \sim - \frac{2i}{\pi} \sin^2 \left( \pi \frac{k}{n} \right) \, \log \left( 1 - \left( x + \Bar{x} \right) \right) , \qquad  \left( \textrm{Re}(x) \to \frac{1}{2} \right)}
\end{equation}
for $k = 1,\dots, n-1$. In contrast, the remaining eigenvalue is equal to $\tau$, independently of $x$.

\section{Shift-charge generating function and ensembles}
\label{app:Neumann_ensembles}

We describe the implementation of the shift-charge ensemble in the case of Neumann boundary conditions. The grand-canonical and canonical ensembles are obtained as special cases of a more general generating function with replica-dependent charge twists, namely
\begin{align}
  \Tr\left(\prod_{j=0}^{n-1}\rho_A(\theta_j)\right)  = \Zp(\boldsymbol{\theta}),
\end{align}
where $\boldsymbol{\theta} = (\theta_0,\cdots, \theta_{n-1})$ and $\rho_A(\theta_j)$ stands for the unnormalized twisted reduced density matrix 
\begin{align}
  \rho_A(\theta_j) = \mathrm{Tr}_B \left(e^{-H/T}e^{-i\theta_jQ}\right),
\end{align}
and $Q$ is the Noether charge associated to shifts $\phi \to \phi +a$. 
Each sheet is twisted by its own imaginary chemical potential, and the canonical projection onto a fixed charge $Q=M$ is obtained by a
Fourier transform on each replica,
\begin{equation}
    \Zp_n(M) =  \int\prod_{j}\frac{\dd \theta_j}{2\pi}\,  e^{i M \sum_j\theta_j} \Zp(\boldsymbol{\theta}).
\end{equation}
Conversely, the grand-canonical ensemble is obtained by taking equal twists,
\begin{equation}
   \boldsymbol{\theta}= \left( i\frac{\mu}{T} , \cdots, i\frac{\mu}{T} \right) .
\end{equation}
The Euclidean representation of the  generating function $ \Zp(\boldsymbol{\theta})$ follows from the Hamiltonian path integral. Since the shift charge is the canonical momentum, the insertion $ e^{-i\theta Q}$ is implemented by coupling the boson to a background gauge field. For a single sheet this amounts to
\[
A =i\mu \,dt,
\]
or equivalently
\begin{equation}
    \partial_t\phi   \longrightarrow   \partial_t\phi-i\mu R .
\end{equation}
The resulting Euclidean action is
\begin{equation}
\label{eq_chemical_potential_Neumann}
    S_\mu   =  \frac{1}{8\pi}  \int   \left[    (\partial_t\phi-i\mu R)^2   +  (\partial_x\phi)^2  \right]d^2x .
\end{equation}
For replica-dependent twists, the background field is no longer constant. Instead one introduces a harmonic one-form $A$ on the replicated surface $\mathbb A_n$  satisfying Neumann boundary conditions (\emph{i.e.} with no normal component on the boundary), and characterized by the periods
\begin{equation}
    \oint_{\mathcal B_j}A=\theta_j ,
    \qquad j=0,\ldots,n-1 .
\end{equation}
By the Riemann bilinear relations, this gives
\begin{equation}
\frac{R}{4\pi}\int_{\mathbb A_n}A\wedge *\,d\phi
= - i\sum_{j}\theta_j Q_j ,
\qquad
Q_j=  \frac{iR}{4\pi}\int_{\mathcal A_j^+} \partial_t \phi \, \dd x   = - \frac{iR}{4\pi}\int_{\mathcal A_j^+}\ast\dd\phi ,
\end{equation}
When all twists are equal, $\theta_j=i\mu/T$, this reduces to the constant background \(A=i\mu\,dt\), recovering the usual chemical potential coupling \eqref{eq_chemical_potential_Neumann}. The generating function is then represented by the Euclidean path integral
\begin{equation}
    \Zp (\boldsymbol{\theta})   =  \int[D\phi]\,   e^{-S[A]},
\end{equation}
with
\begin{equation}
    S[A]  =  \frac{1}{8\pi} \int_{\mathbb A_n}   (d\phi-RA)\wedge *(d\phi-RA).
\end{equation}
Since harmonic forms are orthogonal to exact fluctuations, $A$ couples only to the harmonic part of $d\phi$, i.e. the classical winding sector. The quantum part of the path integral is therefore independent of $A$, and all dependence on the twists $\theta_j$ is contained in the classical contribution. The classical sectors are labelled by
\begin{equation}
\oint_{\mathcal B_j}d\phi_{\mathrm{cl}}
=
2\pi R\,m_j,
\qquad m_j\in\mathbb Z .
\end{equation}
The background field shifts the gauge-covariant periods,
\begin{align}
\oint_{\mathcal B_j}(d\phi_{\mathrm{cl}}- RA)
&=
2\pi Rm_j- R\theta_j
\nonumber\\
&=
2\pi R
\left(m_j-\frac{\theta_j}{2\pi}\right).
\end{align}
Thus the effect of the twists is obtained by the analytic continuation
\begin{equation}
  \boldsymbol{m} \longrightarrow \boldsymbol{m}-\frac{\boldsymbol\theta}{2\pi}
\end{equation}
inside the classical theta function. The integer lattice itself is
unchanged; only the gauge-covariant periods entering the action are shifted.
The classical action becomes
\begin{equation}
  S_{\mathrm{cl}}[A] =
  i\frac{\pi R^2}{4}
  \left(\boldsymbol{m}-\frac{\boldsymbol\theta}{2\pi}\right)^t
  \Omega^{-1}
  \left(\boldsymbol{m}-\frac{\boldsymbol\theta}{2\pi}\right).
\end{equation}
and the classical part of the partition function is 
\begin{align}
  \boxed{
    \Zp_{\mathrm{cl}} (\boldsymbol\theta) = \sum_{\boldsymbol{m} \in \mathbb{Z}^n-\frac{\boldsymbol\theta}{2\pi}}
    e^{-i\frac{\pi R^2}{4} \boldsymbol{m}^t \Omega^{-1} \boldsymbol{m}} =
    \Theta \bmat{-\frac{\boldsymbol\theta}{2\pi }}{0}
    \left( -\frac{R^2}{4} \Omega^{-1} \right) \,.
  }
\end{align}

The classical grand-canonical partition function follows directly from the twisted result by setting $\theta_j=i\mu/T$ :
\begin{equation}
\boxed{\Zp^{(N)}_{cl} (\mu) =   \Theta 
  \begin{bmatrix}
 \frac{1}{2\pi i } \frac{\mu}{T} \mathbf{1} \\
0
\end{bmatrix}
 \left(  -\frac{R^2}{4} \Omega^{-1} \right)\,.}
\end{equation}
In the grand-canonical case the result can also be checked directly, without replica-dependent twists. Using App.~\ref{app_classical_action}, the (Euclidean) shift charge of a classical configuration on sheet $j$ is
\begin{equation}
Q_j=-\frac{iR}{4\pi}\int_{\mathcal A_j^+}\ast\dd\phi_{\mathrm{cl}}
=-\frac{iR}{8\pi}\oint_{\mathcal A_j}\ast\dd\phi_{\mathrm{cl}}
=-\frac{R^2}{4}\sum_k\Omega^{-1}_{jk}m_k .
\end{equation}
Weighting each sector by $e^{\frac{\mu}{T}\sum_jQ_j}$, and including the constant $e^{\frac{n\mu^2R^2L}{8\pi T}}$ produced by the quadratic term in \eqref{eq_chemical_potential_Neumann}, gives
\begin{equation}
\Zp^{(N)}_{\mathrm{cl}}(\mu)
=e^{\frac{n\mu^2R^2L}{8\pi T}}\sum_{\mathbf m\in\Zbb^n}e^{-i\frac{\pi R^2}{4}\mathbf m^t\Omega^{-1}\mathbf m-\frac{\mu}{T}\frac{R^2}{4}\mathbf 1^t\Omega^{-1}\mathbf m}
=\Theta\bmat{\frac{1}{2\pi i}\frac{\mu}{T}\mathbf 1}{0}\left(-\frac{R^2}{4}\Omega^{-1}\right),
\end{equation}
since completing the square produces $e^{-\frac{i}{16\pi}\left(\frac{\mu R}{T}\right)^2\mathbf 1^t\Omega^{-1}\mathbf 1}=e^{-\frac{n\mu^2R^2L}{8\pi T}}$, where we used $\Omega\mathbf 1=\tau\mathbf 1$ and $\tau=i/(2LT)$. The quadratic term in $\mu$ is thus precisely what is needed for the result to be a theta function with characteristic.

The canonical partition function is obtained by Fourier transforming with respect to the twists, which is most conveniently done after using the modular transformation of the theta function :
\begin{align}
 \Zp_{\mathrm{cl}}^{(N)}(M)  & =  \sqrt{\det\left(-i\frac{4}{R^2}\Omega\right)}  \int\prod_{j}\frac{\dd \theta_j}{2\pi}\,   \Theta 
  \begin{bmatrix} 0 \\ 
- \frac{\boldsymbol\theta}{2\pi }  
\end{bmatrix}
 \left(  \frac{4}{R^2} \Omega \right) \, e^{i M \sum_j\theta_j}  \\
 & = \sqrt{\det\left(-i\frac{4}{R^2}\Omega\right)}    \exp\left( i\frac{4\pi M^2}{R^2}  \mathbf{1}^t \Omega  \mathbf{1} \right)
\end{align}
Since $\Omega \cdot \mathbf{1}  = \tau\, \mathbf{1}$, we get : 
\begin{equation}
\boxed{ \Zp_{\mathrm{cl}}^{(N)}(M) = \sqrt{\det\left(-\frac{4i\Omega}{R^2}\right)} \exp\left( \frac{4i\pi M^2  n \tau}{R^2} \right) }
\end{equation}

\section{Computation of the classical action}
\label{app_classical_action}

In this appendix, we briefly review the computation of the classical action on the double $\mathscr D[\mathbb A_n]$. This is a standard result dating back to \cite{alvarez1986theta}. This derivation is completely general and applies to any compact Riemann surface without boundary. The only geometry-specific input enters through the period matrix. The first step is to rewrite the surface integral in terms of contour integrals using the Riemann bilinear relation :
\begin{equation}\label{eq:def_action_complexe}
S_{\mathscr D[\mathbb A_n]}[\phi_{cl}] = \frac{i}{4\pi} \int_{\mathscr D(\mathbb A_n(x))} \partial \phi_{cl} \wedge \overline{\partial} \phi_{cl} = \frac{i}{4\pi} \sum_{j} \left( \oint_{\mathcal{A}_j}  \partial \phi_{cl}
\oint_{\mathcal{B}_j}  \overline{\partial} \phi_{cl} - \oint_{\mathcal{B}_j}  \partial \phi_{cl} 
\oint_{\mathcal{A}_j}  \overline{\partial} \phi_{cl} \right)
\end{equation}
Since $\phi_{cl}$ is harmonic, $\partial \phi_{cl}$ is a holomorphic one-form and can therefore be expanded in the basis \eqref{eq_normalized_holomorphic_diff} of normalized holomorphic differentials:
\begin{equation}
\partial \phi_{cl} =\sum_{j=0}^{n-1} c_j\, \omega_j .
\end{equation}
Using the normalization of the holomorphic differentials, one obtains
\begin{equation}
S_{\mathscr D[\mathbb A_n]}[\phi_{cl}] = \frac{1}{2\pi}\,c^\dagger \,\mathrm{Im}(\Omega)\, c .
\end{equation}
The coefficients $c_j$ are fixed by the $\mathcal A$- and $\mathcal B$-periods of $\mathrm d\phi_{cl}$. In the present case, the computation simplifies further since the period matrix is purely imaginary, and one finds
\begin{equation}
\oint_{\mathcal{A}_i} \dd \phi_{cl} = c_i + \bar{c}_i , \qquad  \oint_{\mathcal{B}_i} \dd \phi_{cl} = \sum_j \Omega_{ij}(c_j -\Bar{c}_j)
\end{equation}
This allows one to express $c_j$ in terms of the periods:
\begin{equation}
 c_j = \frac{1}{2} \oint_{\mathcal{A}_j} \dd \phi_{cl}  - \frac{i}{2}  \sum_k \textrm{Im}(\Omega)^{-1}_{jk}  \oint_{\mathcal{B}_k} \dd \phi_{cl}
\end{equation}
For a configuration with winding numbers
\begin{equation}
\oint_{\mathcal{A}_j}  \dd \phi_{cl} = 2\pi R a_j, \qquad \oint_{\mathcal{B}_j} \dd \phi_{cl} = 2\pi R b_j
\end{equation}
the classical action becomes
\begin{equation}
\boxed{S_{\mathscr D[\mathbb A_n]}[\phi_{cl}]   = \frac{\pi R^2}{2}  \left(  a^{t} \textrm{Im}(\Omega)  a +  b^{t} \textrm{Im}(\Omega)^{-1}  b \right) = -i  \frac{\pi R^2}{2}  \left(  a^{t}  \Omega a - b^{t} \Omega^{-1}  b \right). }
\end{equation}
For the evaluation of the Noether charge associated with the shift symmetry, it is also useful to compute the periods of $\ast \dd \phi_{cl}$. Since the Hodge star acts diagonally on holomorphic and anti-holomorphic one-forms,
\begin{align}
\ast \omega_j =  -i \omega_j, \qquad \ast \Bar{\omega}_j =  i \Bar{\omega}_j,
\end{align}
it follows that
\begin{equation}
\oint_{\mathcal{A}_j }  \ast \dd \phi_{cl} =  -i (c_j  - \Bar{c}_j ) , \qquad
\oint_{\mathcal{B}_j} \ast \dd \phi_{cl} = -i \sum_k \Omega_{jk}(c_k +\Bar{c}_k).
\end{equation}
Using the expressions for the coefficients $c_j$ obtained above, these can be rewritten as
\begin{equation}
\boxed{ \oint_{\mathcal{A}_j }  \ast \dd \phi_{cl}
=  -i \sum_k \Omega^{-1}_{jk}  \oint_{\mathcal{B}_k} \dd \phi_{cl},
\qquad
\oint_{\mathcal{B}_j} \ast \dd \phi_{cl}
= -i \sum_k \Omega_{jk}\oint_{\mathcal{A}_k }  \dd \phi_{cl}.}
\end{equation}

\section{Quantum contribution to the partition function}
\label{app:quantum}

In this appendix we compute the one-point function of the $\mathbb{Z}_n$ twist field on the annulus
 \begin{equation}
\langle \mathcal{T}_{k/n}(x) \rangle_{\mathbb{A}}^{(\alpha)},
\end{equation}
where $\alpha$ specifies the boundary condition, either Dirichlet or Neumann. Up to an overall normalisation, this one-point function is equivalent to the partition function of a non-compact complex scalar field 
\begin{equation}
\Phi = \phi_1 + i \phi_2, \qquad \Phi^* = \phi_1- i \phi_2
\end{equation}
defined on the annulus, in the presence of a branch cut extending from the left boundary to the insertion point $x$. As the field $\Phi$ crosses the branch cut, it acquires the phase $e^{2\pi i k/n}$. Rather than evaluating the resulting partition function directly, we determine its dependence on the branch-point position $x$. Once this dependence is known, the one-point function follows by integration, up to an $x$-independent normalization. Following the method of \cite{ATICK1987}, adapted to surfaces with boundaries in \cite{Estienne2024}, we therefore compute
\begin{equation}
\partial_x
\log
\langle\mathcal T_{k/n}(x)\rangle_{\mathbb A}^{(\alpha)}.
\end{equation}
This logarithmic derivative is fixed by the conformal Ward identity,
\begin{equation}
\label{eq:SET_twist_OPE}
T(z)\mathcal T_{k/n}(x)
=
\frac{h_k}{(z-x)^2}\mathcal T_{k/n}(x)
+
\frac{1}{z-x}\partial_x\mathcal T_{k/n}(x)
+\mathrm{regular},
\end{equation}
where $T$ is the stress-tensor and $h_k = \frac{k(n-k)}{2n^2}$ is the conformal dimension of the twist field $\mathcal T_{k/n}$. This gives
\begin{equation} 
\label{eq:twist_residue}
\partial_x
\log
\langle\mathcal T_{k/n}(x)\rangle_{\mathbb A}^{(\alpha)}
=
\operatorname*{Res}_{z=x}
\frac{
\langle T(z)\mathcal T_{k/n}(x)\rangle_{\mathbb A}^{(\alpha)}
}{
\langle\mathcal T_{k/n}(x)\rangle_{\mathbb A}^{(\alpha)}
}.
\end{equation}
Since the stress-energy tensor of the complex scalar field can be obtained as 
\begin{align}
\label{eq:T_point_splitting}
T(z) =  \frac12 \lim_{w \to z} \left[ J^*(z) \, J(w)   - \frac{2}{(z-w)^2} \right]\,,
\end{align}
where $J = i \partial_z \Phi$ and $J^* = i \partial \Phi^*$ denote the U$(1)$ currents, we compute the following Green's functions : 
\begin{align}
    G^{(\alpha)}_{k}(z,w) = \frac{\aver{J^*(z) J(w)  \,  \mathcal T_{k/n}(x)}_{\Abb}^{(\alpha)}} {\aver{\mathcal T_{k/n}(x)}_{\Abb}^{(\alpha)}} \,, \qquad H^{(\alpha)}_{k}(z,w) = \frac{\aver{\overline{J^*}(z) J(w) \, \mathcal T_{k/n}(x)}_{\Abb}^{(\alpha)}} {\aver{\mathcal T_{k/n}(x)}_{\Abb}^{(\alpha)}} \,.
\end{align}

\subsection{Analytic continuation to the double}
\label{app_analytic_continuation_Green}

The boundary conditions are most conveniently implemented using the doubling trick.
This amounts to analytically continuing the above Green's functions to the doubled surface. The continuation is given by
\begin{equation}
    G^{(\alpha)}_k(z,w) = \pm H^{(\alpha)}_k(-\bar{z},w),
\end{equation}
where the plus (minus) sign corresponds to Dirichlet (Neumann) boundary conditions. This construction allows one to replace the pair of Green's functions on the annulus by a single holomorphic Green's function on the torus. The boundary conditions also translate into constraints on the periods of the field. For Dirichlet boundary conditions,
\[
\int_{\mathcal{A}_j^+} \dd \Phi =0, \qquad \oint_{\mathcal{B}_j} \dd \Phi =0.
\]
This implies 
\[
\int_{\mathcal{A}_j^+} G^{(D)}_k(z,w)\,dz+H^{(D)}_k(z,w)\,d\bar z =0, \qquad \oint_{\mathcal{B}_j} G^{(D)}_k(z,w)\,dz+H^{(D)}_k(z,w)\,d\bar z =0
\]
Using the doubling relation and mapping the second term to the mirror cycle, this becomes
\[
\int_\gamma G^{(D)}_k(z,w)\,dz - \int_{\iota(\gamma)}G^{(D)}_k(z,w)\,dz=0 .
\]
For $\gamma=\mathcal{B}_j$, the mirror leaves the cycle invariant,
$\iota(\mathcal{B}_j)=\mathcal{B}_j$, so the condition is identically satisfied.
For $\gamma=\mathcal{A}_j^+$, on the other hand,
$\mathcal{A}_j^+-\iota(\mathcal{A}_j^+)=\mathcal{A}_j$, yielding
\[
\boxed{\int_{\mathcal{A}_j} G^{(D)}_k(z,w)\,dz=0 .}
\]
while the corresponding $\mathcal{B}$-cycle condition is automatically satisfied.  
In the case of Neumann boundary conditions on the other hand we only have 
\[
 \oint_{\mathcal{B}_j} \dd \Phi =0
\]
and upon doubling this becomes 
\[
\boxed{\int_{\mathcal{B}_j} G^{(N)}_k(z,w)\,dz=0 .}
\]
By the symmetry
\[
G_k^{(\alpha)}(z,w)=G_{n-k}^{(\alpha)}(w,z),
\]
the corresponding period conditions also hold when integrating with respect to $w$.

\subsection{Analytic structure of $G_k(z,w)$}

$G^{(\alpha)}_k(z,w)$ is uniquely characterized by its elliptic periodicity on the doubled surface, together with the boundary-condition-dependent vanishing periods above and its prescribed singular behaviour.  In particular, it has a double pole at $z=w$,
\begin{equation}
\label{eq_Green_double_pole}
  G^{(\alpha)}_k(z,w)
    =
    \frac{2}{(z-w)^2}
    +O(1),
    \qquad (z\to w) .
\end{equation}
The twist fields impose fractional monodromies around the branch points,
\begin{align}
\label{eq:G_periodicities}
 (z-x)^{\frac{k}{n}}   G^{(\alpha)}_k(z,w) = O(1) &\qquad (z\to x), \\
  (z+ \bar{x})^{\frac{n-k}{n}}  G^{(\alpha)}_k(z,w)  = O(1) &\qquad (z\to -\bar{x}).
\end{align}
The corresponding behaviour in the $w$ variable is obtained by the exchange
\[
k\longrightarrow n-k .
\]
The functions \(G(z,w)\) satisfying \eqref{eq_Green_double_pole} and
\eqref{eq:G_periodicities} were characterized in \cite{ATICK1987}; for completeness, we recall the derivation in Appendix~\ref{app_technicalities}. Their general form is
\begin{equation}
G(z,w) dz \otimes dw= G_s(z,w)dz \otimes dw + C  \eta_k(z) \otimes \eta_{n-k}(w), \qquad C \in \mathbb{C}
\end{equation}
where $G_s$ is given by 
  \begin{align}
G_s(z,w)  = \gamma_{k}(z) \gamma_{n-k}(w) \left( \frac{\vartheta_1'(0)}{\vartheta_1(z-w)} \right)^2 Q_s(z,w)
 \end{align}
where $\gamma_{k}(z)$ denote the following function : 
\begin{equation}
    \gamma_{k}(z,x) = \vartheta_1(z-x)^{-k/n} \vartheta_1(z+\Bar{x})^{-(n-k)/n}
\qquad k=1,\ldots,n-1.
\end{equation}
and $Q_s(z,w)$ is given in \eqref{eq_Qs}. The constant $C$ depends on the boundary conditions, and is fixed by imposing the corresponding vanishing periods. For Dirichlet the constant $C$ is fixed by the requirement 
  \begin{align}
\oint_{z\in \mathcal{A}_j} G_s(z,w) dz \otimes dw  +  C \left( \oint_{\mathcal{A}_j} \eta_k   \right) \eta_{n-k}(w) =0 \,. 
 \end{align}
The above constraint must hold for all cycles $\mathcal{A}_j$ and all $w$. Taking $j=0$ and $w=x$ yields
   \begin{align}
\oint_{z\in \mathcal{A}_0}  \gamma_k (z)  \left( \frac{\vartheta_1'(0)}{\vartheta_1(z-x)} \right)^2 Q_s(z,x)  dz    = -   CA_k \, \vartheta_1(x - \zeta_{n-k}) \,. 
 \end{align}
The next simplification follows from the identity
\begin{align}
  \left. \frac{1}{\vartheta_1(z-\zeta_k)} \left( \frac{\vartheta_1'(0)}{\vartheta_1(z-w)} \right)^2 Q_s(z,w) \right|_{w=x} = \frac{2\vartheta_1'(0) \vartheta_1(x+\bar{x})}{\vartheta_1\left( \frac{n-k}{n} (x+\bar{x}) \right)}  \partial_x \log \frac{\vartheta_1\left( z - \zeta_k \right)}{\vartheta_1(z-x)^{k/n} \vartheta_1(z+\Bar{x})^{(n-k)/n}}
\end{align}
which follows because both sides are elliptic functions of $z$ with simple poles at $z=\zeta_k$ and $z=x$, and with identical residues. Moreover, comparing the next term in the local expansion around either pole shows that no additional constant term is allowed. 
Consequently,
   \begin{align}
\oint_{z\in \mathcal{A}_0}  \gamma_k (z)  \left( \frac{\vartheta_1'(0)}{\vartheta_1(z-x)} \right)^2 Q_s(z,x)  dz    & =  \frac{2\vartheta_1'(0) \vartheta_1(x+\bar{x})}{\vartheta_1\left( \frac{n-k}{n} (x+\bar{x}) \right)}  \partial_x \oint_{z\in \mathcal{A}_0}  \eta_k \\ 
& = -   CA_k \, \vartheta_1(x - \zeta_{n-k}) \,. 
 \end{align} 
 that is 
    \begin{align}
\boxed{C =  -   \frac{2\vartheta_1'(0) \vartheta_1(x+\bar{x})}{\vartheta_1\left( \frac{n-k}{n} (x+\bar{x}) \right)\vartheta_1\left( \frac{k}{n} (x+\bar{x}) \right)}  \partial_x \log A_k  }
 \end{align} 
 while the constant for Neumann is obtained by changing $A_k$ to $B_k$.

\subsection{Point splitting} 

We now compute the point-splitting limit:
\begin{align}
  & \lim_{z\to w}  \left( G_s(z,w) - \frac{2}{(z-w)^2} \right) \nonumber \\
  & \qquad =\frac{\gamma''_k(w)}{\gamma_k(w)} - 2\left(\frac{\gamma'_k(w)}{\gamma_k(w)} \right)^2  - \frac{2}{3} \frac{\vartheta_1'''(0)}{\vartheta_1'(0)} + \frac{1}{2}\gamma_k(w) \gamma_{n-k}(w) \left.\partial^2_z Q_s(z,w) \right|_{z=w} \nonumber \\
  & \qquad =  \frac{\gamma''_k(w)}{\gamma_k(w)} -  2\left(\frac{\gamma'_k(w)}{\gamma_k(w)} \right)^2 - \frac{2}{3} \frac{\vartheta_1'''(0)}{\vartheta_1'(0)} + \frac{\left.\partial^2_z Q_s(z,w) \right|_{z=w} }{2\vartheta_1(w-x) \vartheta_1(w+\bar x)}  
\end{align}
Now let's look at the various terms. 
First 
\begin{align}
  \frac{\gamma''_k(w)}{\gamma_k(w)} -  2\left(\frac{\gamma'_k(w)}{\gamma_k(w)} \right)^2  & =  \left(  \partial^2_w \log \gamma_k(w) -    \left(  \partial_w \log \gamma_k(w) \right)^2 \right) 
\end{align}
and  as $w \to x$ we have
     \begin{align}
\frac{\gamma''_k(w)}{\gamma_k(w)} -  2\left(\frac{\gamma'_k(w)}{\gamma_k(w)} \right)^2   & \sim  \frac{k(n-k)}{n^2} \frac{1}{(w-x)^2} - \frac{2 k(n-k)}{n^2} \frac{1}{w-x} \frac{\vartheta'_1(x+\bar{x})}{\vartheta_1(x+\bar{x})} + O(1), \qquad (w \to x)
  \end{align}
On the other hand the term
    \begin{align}
\frac{\left.\partial^2_z Q_s(z,w) \right|_{z=w} }{2\vartheta_1(w-x) \vartheta_1(w+\bar x)} & =  \frac{1}{2} \gamma_k(w) \gamma_{n-k}(w) \left.\partial^2_z Q_s(z,w) \right|_{z=w} \\
 & =  \frac{n-k}{n}\frac{ \vartheta''_1(w+\bar x)}{ \vartheta_1(w+\bar x)} +  \frac{k}{n}\frac{\vartheta''_1(w-x)}{\vartheta_1(w-x) }  +  \left( \frac{n-k}{n} F_k''(0)  + \frac{k}{n}F_{n-k}''(0)\right) 
 \end{align}
does not contribute as it has no pole at $w=x$. 
We can now compute $\partial_x\log\langle\mathcal T_{k/n}\rangle$ using  \eqref{eq:twist_residue}  and \eqref{eq:T_point_splitting}:
    \begin{align}
\partial_x\log\langle\mathcal T_{k/n}(x)\rangle
 & = \frac12\operatorname*{Res}_{w=x}\lim_{z\to w}\Big(G(z,w)-\frac{2}{(z-w)^2}\Big) \\
  & =  \frac12\operatorname*{Res}_{w=x}\lim_{z\to w}\Big(G_s(z,w) -\frac{2}{(z-w)^2}\Big)+  \frac12\operatorname*{Res}_{w=x} C \eta_k(w)\eta_{n-k}(w) .
 \end{align}
The $G_s$ part contributes $-\frac{2k(n-k)}{n^2}\frac{\vartheta_1'(x+\bar x)}{\vartheta_1(x+\bar x)}$. For the $C$ part,
$\eta_k(w)\eta_{n-k}(w)=\frac{\vartheta_1(w-\zeta_k)\vartheta_1(w-\zeta_{n-k})}{\vartheta_1(w-x)\vartheta_1(w+\bar x)}$, so
    \begin{align}
\operatorname*{Res}_{w=x} C\,\eta_k\eta_{n-k}
 = \frac{C\,\vartheta_1\!\big(\tfrac{n-k}{n}(x+\bar x)\big)\vartheta_1\!\big(\tfrac{k}{n}(x+\bar x)\big)}{\vartheta_1'(0)\,\vartheta_1(x+\bar x)}
 = -2\,\partial_x\log C_k .
 \end{align}
This means 
    \begin{align}
\partial_x \log \langle  \mathcal T_{k/n}(x) \rangle = - \frac{k(n-k)}{n^2}  \frac{\vartheta'_1(x+\bar{x})}{\vartheta_1(x+\bar{x})}  - \partial_x \log C_k
 \end{align}
 where $C_k = A_k$ for Dirichlet boundary conditions, and $C_k = B_k$ for Neumann. That is 
     \begin{align}
\boxed{\partial_x \log\langle  \mathcal T_{k/n}(x) \rangle = \partial_x  \log \left( \vartheta_1(x+\bar{x})^{- \frac{k(n-k)}{n^2} } \right)  - \partial_x \log C_k.}
 \end{align}

\section{Technicalities}
\label{app_technicalities}

 Let $P_k^{(\alpha)}(z,w)$ be the function defined via 
  \begin{align}
G_k^{(\alpha)}(z,w)  = \gamma_{k}(z) \gamma_{n-k}(w) \left( \frac{\vartheta_1'(0)}{\vartheta_1(z-w)} \right)^2 P_k^{(\alpha)}(z,w)
 \end{align}
where $\gamma_{k}(z)$ denote the following function : 
\begin{equation}
    \gamma_{k}(z,x) = \vartheta_1(z-x)^{-k/n} \vartheta_1(z+\Bar{x})^{-(n-k)/n}
\qquad k=1,\ldots,n-1.
\end{equation}
The function $P(z,w) = P_k^{(\alpha)}(z,w)$ has no singularity (and in particular no branch cuts) at $x$ and $-\bar{x}$, nor at $z=w$. But it is no longer doubly-periodic on the torus :  
\begin{equation}\label{eq:P_periodicities}
\begin{aligned}
    & P(z+1,w) = - P(z,w) \\
    & P(z+\tau,w) = - q^{-3/2} e^{-6\pi i z} e^{2\pi i \left( 2 w +  \frac{k}{n}  x -\frac{n-k}{n} \bar{x} \right)} P(z,w)
\end{aligned}
\end{equation}
and likewise for $w$ (with $k$ changed into $n-k$ and $w$ into $z$).   Moreover to ensure \eqref{eq_Green_double_pole} we have
 \begin{align}
  \label{eq_constraint_P_at_z=w}
P(z,w)  \sim  \frac{2}{\gamma_{k}(w) \gamma_{n-k}(w)}\left( 1 -  (z-w)\frac{\gamma'_{k}(w)}{\gamma_{k}(w)} + O\left((z-w)^2 \right)\right), \qquad (z \to w)
\end{align}
The functions \(P(z,w)\) satisfying \eqref{eq:P_periodicities} and
\eqref{eq_constraint_P_at_z=w} were characterized in \cite{ATICK1987}. Their solution
space is an affine space of complex dimension one. Indeed, let \(P(z,w)\) be a holomorphic solution of
\eqref{eq:P_periodicities}. For fixed
\(w\), the function \(P\) has exactly three zeros (counted with
multiplicity), since
\begin{equation}
\frac{1}{2\pi i}
\oint_{\partial\mathcal F}
\frac{\partial_zP(z,w)}{P(z,w)}\,dz
=3,
\end{equation}
where \(\mathcal F\) is a fundamental domain of the torus. Their positions satisfy the sum rule
\begin{equation}
z_1+z_2+z_3
=
\frac{1}{2\pi i}
\oint_{\partial\mathcal F}
z\,
\frac{\partial_zP(z,w)}{P(z,w)}\,dz
=
2w+\frac{k}{n}x-\frac{n-k}{n}\bar x
\quad
\bmod \Lambda,
\end{equation}
where \(\Lambda=\mathbb Z+\tau\mathbb Z\). Now let \(P\) and \(P'\) be two solutions. Their difference is holomorphic
and obeys the same quasi-periodicity conditions. Moreover,
\eqref{eq_constraint_P_at_z=w} implies that \(P-P'\) has a double zero at \(z=w\). The
remaining zero is therefore fixed by the sum rule to be 
\begin{equation}
\zeta_k=
\frac{k}{n}x-\frac{n-k}{n}\bar x
\quad
\bmod \Lambda.
\end{equation}
Hence
\begin{equation}
P(z,w)-P'(z,w)
=
A(w)\,
\vartheta_1(z-w)^2
\vartheta_1\!\left(
z-\zeta_k
\right),
\end{equation}
for some function \(A(w)\). Applying the same argument in the variable
\(w\) shows that
\begin{equation}
\label{eq_P1_P2}
P(z,w)-P'(z,w)
=
C\,
\vartheta_1(z-w)^2
\vartheta_1\!\left(
z- \zeta_k
\right)
\vartheta_1\!\left(
w- \zeta_{n-k}
\right),
\end{equation}
where \(C\in\mathbb C\). Consequently, every solution is of the form
\begin{equation}
\boxed{P (z,w) = Q_s(z,w) + C\, \vartheta_1(z-w)^2 \vartheta_1\!\left(z- \zeta_k\right) \vartheta_1\!\left(w- \zeta_{n-k}\right),}
\end{equation}
where \(Q_s\) is any particular solution. A convenient choice for the particular solution is
\begin{align}
\label{eq_Qs}
\frac{1}{2}Q_s(z,w) &= \frac{n-k}{n} F_k(z-w)\vartheta_1(w-x) \vartheta_1(z+\bar x) + \frac{k}{n} F_{n-k}(w-z) \vartheta_1(z-x) \vartheta_1(w+\bar x),
\end{align}
where
\begin{align}
\label{eq_Fs}
F_k(z-w) =\frac{\vartheta_1(z-w-u_k)}{\vartheta_1(-u_k)} \frac{ \vartheta_1\!\left( z-w+u_k-\frac{k}{n}(x+\bar x) \right)}{\vartheta_1\!\left(u_k-\frac{k}{n}(x+\bar x)\right)},
\end{align}
and the parameter $u_k$ will be fixed below. By construction the $F_k$ function enjoys the following reflection symmetry 
\begin{align}
F_k\left( \frac{k}{n}(x+\bar{x}) -  t \right) = F_k(t) .
\end{align}
This ansatz has the required quasi-periodicity. Expanding around \(z=w\),
one finds
\begin{align}
Q_s(w,w) & = \frac{2}{\gamma_k(w)\gamma_{n-k}(w)} \\
\left.\partial_z Q_s(z,w) \right|_{z=w} & = \frac{2}{\gamma_k(w)\gamma_{n-k}(w)}  \left( \frac{n-k}{n}F'_k(0) - \frac{k}{n}F_{n-k}'(0) - \frac{\gamma_k'(w)}{\gamma_k(w)} \right) 
\end{align}
The prescribed short-distance behaviour therefore requires
\begin{equation}
(n-k)\, F_k'(0) =  k \, F_{n-k}'(0)
\end{equation}
In fact, one may impose the stronger conditions
\[
F_k'(0) =0
\]
by choosing \(u_k\) such that
\begin{align}
\frac{\vartheta_1'(-u_k)}{\vartheta_1(-u_k)}
+
\frac{
\vartheta_1'\!\left(
u_k-\frac{k}{n}(x+\bar x)
\right)}
{
\vartheta_1\!\left(
u_k-\frac{k}{n}(x+\bar x)
\right)}
&=0.
\end{align}

\end{appendix}

\bibliographystyle{unsrt}
\bibliography{reference}

\end{document}